\documentclass[a4paper,reprint,floatfix,superscriptaddress,amsmath,amssymb,nofootinbib,longbibliography]{revtex4-2}
\usepackage{amsthm,booktabs,tikz,graphicx}
\usepackage{microtype}
\usepackage[breaklinks=true]{hyperref}
\hypersetup{
    colorlinks,
    linkcolor={red!80!black},
    citecolor={green!80!black},
    urlcolor={blue!80!black},
    pdftitle={Depth-Optimal Circuits for Coined Quantum Walks on Arbitrary Graphs},
    pdfauthor={Jonas Stein, Mark V. Seebode, David Bucher, Claudia Linnhoff-Popien}
}
\colorlet{ink}{blue!80!black}
\colorlet{sea}{green!50!black}
\colorlet{rust}{red!80!black}
\newtheorem{theorem}{Theorem}

\newtheorem{lemma}[theorem]{Lemma}
\newtheorem{prop}[theorem]{Proposition}
\newcommand{\ket}[1]{\lvert #1\rangle}
\newcommand{\bra}[1]{\langle #1\rvert}
\newcommand{\proj}[1]{\ket{#1}\!\bra{#1}}
\newcommand{\norm}[1]{\lVert #1\rVert}
\newcommand{\eps}{\varepsilon}
\newcommand{\id}{I}
\newcommand{\C}{\mathbb C}
\newcommand{\lmu}{LMU Munich, Department of Computer Science, Munich, Germany}
\newcommand{\paperdoi}[2]{\href{https://doi.org/#1}{#2}}
\newcommand{\arx}[1]{\href{https://arxiv.org/abs/#1}{arXiv:#1}}
\newcommand{\HH}{\mathcal H}
\newcommand{\e}{\mathrm e}
\renewcommand{\bibliography}[1]{}
\newcommand{\proofcommit}{01740b0692dbbe05df9fd26b7a17d3266a8d4691}
\newcommand{\cert}[1]{\csname proof@#1\endcsname}
\newcommand{\sourceproof}[2]{\href{https://github.com/jonas-stein/Coined-Quantum-Walks/blob/\proofcommit/#1}{\mbox{\normalfont\scriptsize\sffamily[Lean\ #2]}}}
\expandafter\def\csname proof@cone\endcsname{\sourceproof{ShiftSupport.lean\#L70}{cone}}
\expandafter\def\csname proof@stepLo\endcsname{\sourceproof{ShiftSupport.lean\#L149}{lower}}
\expandafter\def\csname proof@stepHi\endcsname{\sourceproof{SupportUpper.lean\#L99}{upper}}
\expandafter\def\csname proof@bias\endcsname{\sourceproof{Tight.lean\#L11}{bounds}}
\expandafter\def\csname proof@biasHi\endcsname{\sourceproof{EndToEnd.lean\#L54}{construction}}
\expandafter\def\csname proof@space\endcsname{\sourceproof{GraphResult.lean\#L26}{bounds}}
\expandafter\def\csname proof@timeLo\endcsname{\sourceproof{TimedComplete.lean\#L27}{lower}}
\expandafter\def\csname proof@timeHi\endcsname{\sourceproof{BridgeWalk.lean\#L113}{composition}}
\expandafter\def\csname proof@trade\endcsname{\sourceproof{GraphResult.lean\#L11}{trade}}
\expandafter\def\csname proof@progLo\endcsname{\sourceproof{ParamWorst.lean\#L53}{lower}}
\expandafter\def\csname proof@progHi\endcsname{\sourceproof{ParamWorst.lean\#L37}{upper}}
\expandafter\def\csname proof@mid\endcsname{\sourceproof{TreeCompileMidpoint.lean\#L190}{midpoint}}
\expandafter\def\csname proof@exact\endcsname{\sourceproof{TreeCompileMidpoint.lean\#L216}{power\_optimal}}
\expandafter\def\csname proof@singleHi\endcsname{\sourceproof{EndToEnd.lean\#L15}{upper}}
\expandafter\def\csname proof@singleLo\endcsname{\sourceproof{PhysicalLower.lean\#L47}{weighted\_depth}}
\expandafter\def\csname proof@singleEx\endcsname{\sourceproof{PhysicalLower.lean\#L77}{sharp\_exact\_depth}}
\expandafter\def\csname proof@pair\endcsname{\sourceproof{Filter.lean\#L307}{filter}}
\expandafter\def\csname proof@balance\endcsname{\sourceproof{Balance.lean\#L534}{intervals}}
\expandafter\def\csname proof@prep\endcsname{\sourceproof{PreparationBound.lean\#L27}{preparation}}
\expandafter\def\csname proof@prepGeneral\endcsname{\sourceproof{Preparation.lean\#L16}{finite\_preparation}}
\expandafter\def\csname proof@net\endcsname{\sourceproof{ParamEntropy.lean\#L14}{approximate\_dimension}}
\expandafter\def\csname proof@netStatic\endcsname{\sourceproof{ParamRepeated.lean\#L36}{approximate\_static}}
\expandafter\def\csname proof@blocks\endcsname{\sourceproof{Blocks.lean\#L212}{circuit}}
\expandafter\def\csname proof@power\endcsname{\sourceproof{Power.lean\#L279}{lower}}
\expandafter\def\csname proof@budget\endcsname{\sourceproof{Budget.lean\#L66}{intermediate}}
\expandafter\def\csname proof@star\endcsname{\sourceproof{Star.lean\#L10}{sharp\_star}}
\expandafter\def\csname proof@starBase\endcsname{\sourceproof{StarSavings.lean\#L16}{circuit}}
\expandafter\def\csname proof@starRev\endcsname{\sourceproof{Horizon.lean\#L324}{star\_physical\_empty}}
\expandafter\def\csname proof@rate\endcsname{\sourceproof{Threshold.lean\#L23}{ancilla\_iff}}
\expandafter\def\csname proof@entr\endcsname{\sourceproof{Entropy.lean\#L54}{physical\_inverse\_rate}}
\expandafter\def\csname proof@hadamard\endcsname{\sourceproof{Interactions.lean\#L30}{hadamard}}
\expandafter\def\csname proof@phasepair\endcsname{\sourceproof{Interactions.lean\#L45}{phase\_pair}}
\expandafter\def\csname proof@railcz\endcsname{\sourceproof{Interactions.lean\#L53}{occupied\_cz}}
\expandafter\def\csname proof@full\endcsname{\sourceproof{Full.lean\#L173}{register}}
\expandafter\def\csname proof@cross\endcsname{\sourceproof{Crossover.lean\#L13}{crossover}}
\expandafter\def\csname proof@phases\endcsname{\sourceproof{ShortPhase.lean\#L55}{uniform\_error}}
\expandafter\def\csname proof@short\endcsname{\sourceproof{Combined.lean\#L73}{full\_error}}

\expandafter\def\csname proof@spaceHi\endcsname{\sourceproof{GraphResult.lean\#L15}{construction}}

\newcommand{\walkcode}[2]{\href{https://github.com/jonas-stein/Coined-Quantum-Walks/blob/\proofcommit/#1}{#2}}

\begin{document}
\title{Depth-Optimal Circuits for Coined Quantum Walks on Arbitrary Graphs}
\author{Jonas Stein}\email{jonas.stein@ifi.lmu.de}\affiliation{\lmu}
\author{Mark V. Seebode}\affiliation{\lmu}
\author{David Bucher}\affiliation{Aqarios GmbH, Munich, Germany}
\author{Claudia Linnhoff-Popien}\affiliation{\lmu}
\date{December 31, 2026}
\begin{abstract}
Quantum walks generalize classical random walks on graphs by allowing different paths to interfere. In a discrete-time coined walk, a coin at each vertex mixes the amplitudes for outgoing directions, and a shift carries them to neighboring vertices. Such walks support universal quantum computation and have yielded exponential speedups in the oracle model. On arbitrary graphs, assigning one qubit to each directed edge lets all coins act in parallel. For the standard Grover coin, the most efficient published circuit has depth linear in the maximum degree $\Delta$ because of its chosen decomposition of a multicontrolled phase. Here we prove that the optimal depth of one exact Grover step on every graph is $\Theta(\log(\Delta+1))$ when any pair of qubits can interact. We attain this depth without ancillas using known techniques for unary state preparation and reflection, and prove that even unlimited ancillas cannot improve the scaling. This yields an exponential reduction relative to that specific linear schedule, although other decompositions of the controlled phase also achieve logarithmic depth on the walk subspace. We extend the matching bounds to independently weighted reflections. For arbitrary unitary coins, we establish the optimal worst-case depth $\Theta\!\left(\log(\Delta+1)+\frac{\sum_v d_v^2}{2|E|+A}\right)$ for every graph and every ancilla budget $A$, where $d_v$ is the degree of vertex $v$ and $|E|$ is the number of edges. On regular graphs, arbitrary coins can therefore require linear depth in $\Delta$ without ancillas.
\end{abstract}
\maketitle
\setlength{\textfloatsep}{9pt plus 2pt minus 2pt}
\setlength{\dbltextfloatsep}{9pt plus 2pt minus 2pt}
\setlength{\abovedisplayskip}{5pt plus 1.5pt minus 1.5pt}
\setlength{\belowdisplayskip}{\abovedisplayskip}
\setlength{\abovedisplayshortskip}{\abovedisplayskip}
\setlength{\belowdisplayshortskip}{\abovedisplayskip}
\makeatletter
\renewcommand{\subsection}{\@startsection{subsection}{2}{\z@}%
  {9pt plus 2pt minus 2pt}{5pt}{\normalfont\small\bfseries\centering}}
\makeatother
\lefthyphenmin=2\relax
\righthyphenmin=3\relax
\setlength{\intextsep}{8pt plus 2pt minus 2pt}
\setlength{\jot}{2pt}
\linespread{0.98}\selectfont
\section{Introduction}

A classical random walk on a graph chooses its next move according to a probability distribution over neighboring vertices. A quantum walk assigns complex amplitudes to these moves, so paths that reach the same state can reinforce or cancel one another~\cite{Kempe}. By choosing the graph and its local dynamics, one can implement any quantum circuit with either a continuous-time or a discrete-time walk~\cite{ChildsUniversal,Lovett,lin}. For the welded-tree problem, Childs \textit{et al.}~\cite{welded} showed that a continuous-time walk can find the exit from the entrance with exponentially fewer queries to a neighbor oracle than any classical algorithm. Li, Li, and Luo~\cite{LiWelded} obtained the same separation with a discrete-time walk using the Grover coin.

Counting steps or oracle queries~\cite{MNRS,apers} leaves open how many layers of gates it takes to perform one step. In a discrete-time coined walk, a local unitary called the \emph{coin} mixes amplitudes among the $d_v$ directions leading from vertex $v$ to its neighbors. A shift then carries each amplitude along its edge, leaving the walker at the other end facing back. The Grover coin reflects the amplitudes about their local mean. At a vertex with two neighbors it simply exchanges two amplitudes. At a hub with two hundred neighbors every outgoing amplitude depends on all two hundred inputs.

The encoding determines how much of this mixing can happen in parallel. Some circuits exploit the structure of particular graphs, including stars and Cayley trees~\cite{Douglas,Loke}. Others use a compact position register to control the coin~\cite{Nzongani,NzDepth,SS,Sato}. In the welded-tree algorithm, compact labels let the walker explore an exponentially large graph with few qubits. When the graph is given explicitly, one can instead dedicate more qubits to the walker to reduce circuit depth.

Dubovitskii \textit{et al.}~\cite{Dub} showed how to make this trade on arbitrary graphs. They assign one qubit to each directed edge. A single excitation, shared across these qubits, encodes the walker's position and direction~\cite{Costa,Roget,Dub}. The qubits for directions leaving a vertex are its \emph{ports}. Because different vertices have disjoint ports, all coins can run in parallel, followed by one layer of swaps for the shift. With $2|E|$ data qubits and no ancillas, their Grover step has depth linear in the maximum degree $\Delta$, independent of graph size at fixed $\Delta$. This leaves open how much depth is necessary \emph{within} a high-degree vertex and whether extra qubits can reduce it.

We keep this encoding and allow single-qubit gates and gates between any pair of qubits. We show constructively that the optimal depth of one exact Grover step on every graph is $\Theta(\log(\Delta+1))$. Our circuit needs no ancillas, and the lower bound holds even with unlimited ancillas. For $\Delta=2^k$ the improvement is exponential in $k$ relative to the specific linear schedule of Ref.~\cite{Dub}. Recompiling the controlled phase on the walk subspace can also yield logarithmic depth~\cite{Silva}.

A Grover coin preserves one particular superposition and changes the sign of every direction orthogonal to it. A balanced tree of rotations~\cite{Johri,Tudor,Cruz,KP} lets us represent that superposition by an excitation on a single qubit. Following Giurgica-Tiron \textit{et al.}~\cite{Tudor}, we can then apply the required phases with single-qubit gates and combine adjacent rotations. The circuit leaves each empty register unchanged, so all vertices can use this construction at once.

By changing the rotations we can reflect about a different weighted superposition at each vertex~\cite{Wong,Portugal,Ortega}. If at most $r$ directions per vertex have nonzero weight and some vertex attains $r\ge3$, our circuit needs at most $2\lceil\log_2r\rceil$ layers including the shift. We prove that every circuit for this particular step needs at least $\lceil\log_2(r+1)\rceil$ layers (Theorems~\ref{thm:stepHi} and~\ref{thm:step}). At fixed positive error, we can approximate the uniform reflection in depth independent of degree, although some nonuniform weights still force logarithmic depth (Theorems~\ref{thm:biasHi} and~\ref{cor:bias}).

Extra qubits become useful when we allow arbitrary unitary coins. A reflection is specified by one vector, whereas a general coin at $v$ has $d_v^2$ independent real parameters. For a single vertex, interferometer meshes give linear depth in its degree~\cite{clements}, and unitary synthesis methods trade space for depth~\cite{neh,yuan,sun}. By temporarily switching to a binary encoding, we can apply the result of Yuan, Zi, and Zhang~\cite{yuan} to implement a $d$-port coin in logarithmic depth using $\mathcal{O}(d^2/\log d)$ qubits. On an irregular graph, the difficulty is to share a single budget among vertices of different degrees.

We show that a hub can temporarily borrow qubits from other vertices even when every qubit carries data. By scheduling these operations across the graph, we match the lower bounds from information propagation and parameter counting. For every fixed graph and every ancilla budget $A$, the worst-case depth of an exact step is
\[
  \Theta\!\left(\log(\Delta+1)+\frac{\sum_v d_v^2}{2|E|+A}\right).
\]
One choice of coins forces this scaling for every budget, assignment of ports to qubits and permutation of the ports (Theorems~\ref{thm:spaceHi} and~\ref{thm:space}). Even trees of the same size and maximum degree can have different costs. With no ancillas, a family with a single hub has worst-case depth $\Theta(\log\Delta)$, while a family with $\Delta$ such hubs requires $\Theta(\Delta)$ (Fig.~\ref{fig:degree}).

An optimal circuit for one step need not be optimal when repeated. Each shift delivers the amplitudes that the next coin mixes, so successive steps cannot simply run in parallel. If the walker is accessed only after $T$ steps, however, any circuit that implements their product on every input preserves the final interference, even for inputs entangled with another register. We assume throughout that the compiler knows the graph, coins and shift. It may form the product classically, a potentially expensive operation whose cost we separate from quantum depth.

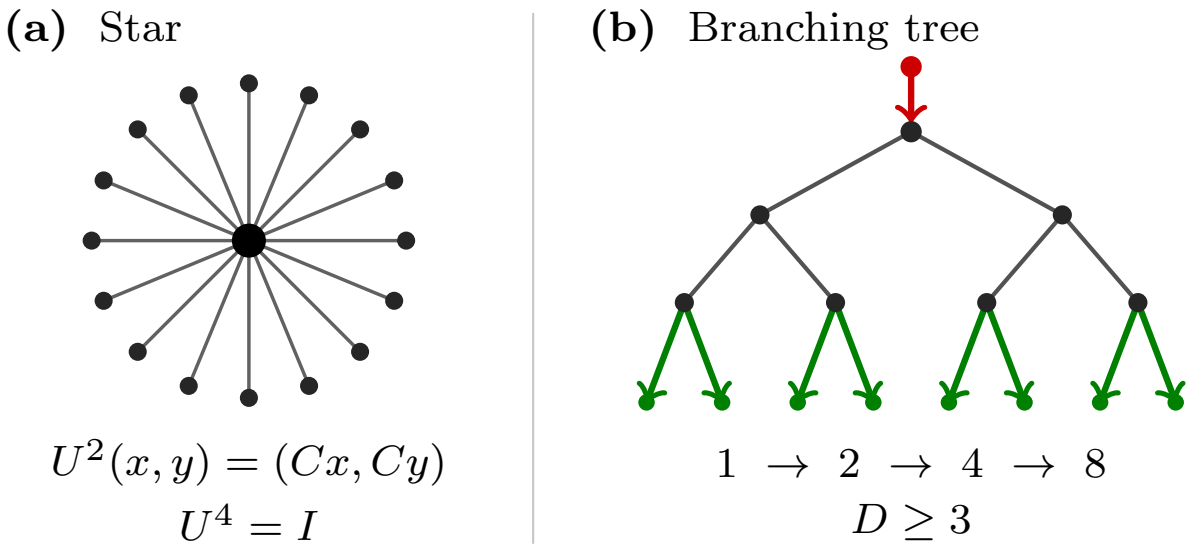
\begin{figure}[t]
\centering
\begin{tikzpicture}[x=1cm,y=1cm,font=\footnotesize,line cap=round]
\node[anchor=west] at (-.1,3.37) {\textbf{(a)}\ \ Star};
\node[anchor=west] at (3.77,3.37) {\textbf{(b)}\ \ Branching tree};
\draw[black!22] (3.52,-.02) -- (3.52,3.48);
\begin{scope}[shift={(1.64,1.98)}]
\foreach \j in {0,...,15}{
 \draw[black!62,line width=.65pt] (0,0)--(\j*22.5:1.04);
 \fill[black!85] (\j*22.5:1.04) circle(1.7pt);}
\fill[black] (0,0) circle(3.2pt);
\node at (0,-1.47) {$U^2(x,y)=(Cx,Cy)$};
\node at (0,-1.86) {$U^4=I$};
\end{scope}
\begin{scope}[shift={(6.02,2.7)}]
\draw[rust,->,very thick] (0,.43)--(0,.06);
\fill[rust] (0,.43) circle(2pt);
\foreach \x in {-1,1}{
 \draw[black!68,thick] (0,0)--(\x,-.55);
 \foreach \y in {-.5,.5}{
 \draw[black!68,thick] (\x,-.55)--(\x+\y,-1.13);
 \foreach \z in {-.25,.25}{
 \draw[sea,very thick,->] (\x+\y,-1.13)--(\x+\y+\z,-1.79);
 \fill[sea] (\x+\y+\z,-1.79) circle(1.55pt);}
 \fill[black!85] (\x+\y,-1.13) circle(1.8pt);}
 \fill[black!85] (\x,-.55) circle(1.8pt);}
\fill[black!85] (0,0) circle(2pt);
\node at (0,-2.19) {$1\ \to\ 2\ \to\ 4\ \to\ 8$};
\node at (0,-2.58) {$D\ge 3$};
\end{scope}
\end{tikzpicture}
\caption{Two effects of composing steps. (a) On a star, two steps apply the same coin $C$ independently to the two sets of directions. Four steps give the identity for a reflection coin. (b) On a binary tree, one output amplitude after three steps depends equally in magnitude on all eight marked inputs.}
\label{fig:opening}
\end{figure}

Razzoli \textit{et al.}~\cite{Razzoli} shortened walks on cycles by canceling adjacent Fourier transforms and their inverses. A star provides a simple example of a different saving. Two steps of the unmarked Grover walk apply the same coin independently to the center ports and the leaf ports~\cite{LeeStar}, and four steps give the identity~\cite{Yoshie}. The one-step bounds let us compare two ways to implement the first two steps [Lemma~\ref{lem:star} and Fig.~\ref{fig:opening}(a)]. With sixteen leaves, both coins run in parallel in seven layers without ancillas. Any exact circuit that produces the walk state in its original encoding and resets all ancillas after each step needs at least ten.

On a branching tree the dependence on many inputs can grow with every step. With $b$ children per internal vertex, one output amplitude can be an equally weighted sum of $b^T$ input amplitudes after $T$ steps [Fig.~\ref{fig:opening}(b)]. The same argument that limits mixing at one hub now bounds how much a compiler can shorten the entire walk. We obtain matching worst-case bounds at each prescribed time over graphs subject to size and degree limits (Table~\ref{tab:results}). With sufficient workspace, a weighted tree whose coins stay fixed throughout the walk attains the worst-case order (Theorems~\ref{thm:timeHi} and~\ref{thm:time}). Without ancillas we obtain a tight bound for arbitrary coins chosen independently at each vertex and time (Theorems~\ref{thm:programHi} and~\ref{thm:program}). Following the star example, we split the final transformation into independent parts and compile them in parallel. This improved on the best of four baseline schedules for 291 of 768 walk products in our numerical tests (Sec.~\ref{sec:empirical}).

\begin{table*}[t]
\caption{Matching depth bounds for walks with edge reversal. The first row concerns a given step. The next three maximize over coins on each fixed graph. The last two also maximize over graphs at each prescribed $T\ge1$. The first three constructions use no ancillas and their lower bounds hold for every $A$. Here $n=2|E|$, $W=n+A$, $S_2=\sum_v d_v^2$, and $s_\Delta=1+\lceil\log_2(\Delta+1)\rceil$.}
\label{tab:results}
\centering\small\setlength{\tabcolsep}{3pt}
\begin{tabular*}{\textwidth}{@{\extracolsep{\fill}}lllllll@{}}
\toprule
& & & & & \multicolumn{2}{c}{Source of bound}\\
\cmidrule(l){6-7}
Target & Coins & Error & Workspace & Optimal depth & Upper & Lower\\
\midrule
Given step & Reflections, largest support $r$ & Exact & Any $A$ & $\Theta(1+\log r)$ & Thm.~\ref{thm:stepHi} & Thm.~\ref{thm:step}\\
Fixed graph & Reflections, bias cap $\kappa$ & $0<\eps\le1/4$ & Any $A$ & $\Theta(1+\log\min\{\Delta,\kappa/\eps^2\})$ & Thm.~\ref{thm:biasHi} & Thm.~\ref{cor:bias}\\
Fixed graph & All weighted reflections & $0\le\eps\le1/4$ & Any $A$ & $\Theta(s_\Delta)$ & Thm.~\ref{thm:stepHi} & Thm.~\ref{cor:bias}\\
Fixed graph & All unitaries & Exact & $W\ge n$ & $\Theta(s_\Delta+S_2/W)$ & Thm.~\ref{thm:spaceHi} & Thm.~\ref{thm:space}\\
\midrule
$T$ steps & Either class, static or varying & $0\le\eps\le1/4$ & $\mathcal{O}(M^2/\log M)$ suffices & $\Theta(\min\{T\log\Delta,\log M\})$ & Thm.~\ref{thm:timeHi} & Thm.~\ref{thm:time}\\
$T$ steps & Programmable unitaries & Exact & $A=0$ & $\Theta(\min\{T\Delta,M\})$ & Thm.~\ref{thm:programHi} & Thm.~\ref{thm:program}\\
\bottomrule
\end{tabular*}
\par\smallskip
\begin{minipage}{\textwidth}\footnotesize\raggedright
Appendix~\ref{sec:tree} covers $r\le2$. On a fixed graph, $\Delta$ is the maximum degree and $1\le\kappa\le\Delta$ bounds $d_v$ times the largest axis probability at each vertex. At zero error, uniform axes ($\kappa=1$) already require depth $\Theta(s_\Delta)$ by the first row. For unrestricted weights, apply Theorem~\ref{cor:bias} with $\kappa=\Delta$ and $\eps=1/4$. The same lower bound holds at every smaller error.

For $T$ steps the graph has at most $M$ edges and maximum degree at most $\Delta$. The penultimate row assumes $M\ge8$ and $3\le\Delta\le M$. Its upper bound covers all unitary coins, and its lower bound holds even for static weighted reflections with unlimited workspace. The last row allows independent coins at each vertex and time and assumes $2\le\Delta\le M$.
\end{minipage}
\end{table*}

\section{Background and circuit model}\label{sec:model}

\subsection{Discrete-time coined quantum walks}

A coined quantum walk keeps track of a position and a direction on a graph. Let $G=(V,E)$ be a finite simple undirected graph with $m=|E|\ge1$ edges. Write $\Gamma(v)$ for the neighbors of $v$, $d_v=|\Gamma(v)|$ for its degree and $\Delta=\max_v d_v$ for the maximum degree.

Each edge $\{v,u\}$ gives two directed edges, or \emph{arcs}. The basis state $\ket{v,u}$ describes a walker at $v$ facing $u$. In a general state
\[
 \ket{\psi}=\sum_{v\in V}\sum_{u\in\Gamma(v)}\alpha_{v,u}\ket{v,u},
\]
the amplitudes have unit norm. Measuring the position gives $v$ with probability $\sum_{u\in\Gamma(v)}|\alpha_{v,u}|^2$.

One step consists of a coin and a shift. At each vertex $v$, a unitary matrix $C_v\in U(d_v)$ mixes the amplitudes of the outgoing directions. The shift carries each amplitude along its edge, leaving the walker at the other end facing back. With this \emph{flip-flop shift}, the coin $C$, shift $S$ and step $U$ are
\begin{equation}
 C=\bigoplus_v C_v,\qquad S\ket{v,u}=\ket{u,v},\qquad U=SC .
 \label{eq:walk}
\end{equation}
The direct sum groups directions by vertex. Isolated vertices contribute no arcs.

For coins that vary with time, $U_t=SC_t$ and the evolution over $T\ge1$ steps is $B=U_{T-1}\cdots U_0$. Fixed coins give a \emph{static walk} with $B=U^T$. Some results allow any prescribed permutation of the arcs as the shift.

\subsection{Circuit implementation on arbitrary graphs}

Binary registers can store the position and direction of the walker using relatively few qubits~\cite{Nzongani,NzDepth,SS,Sato}. On an irregular graph the circuit must then use the vertex label to select the appropriate coin and identify the neighbors.

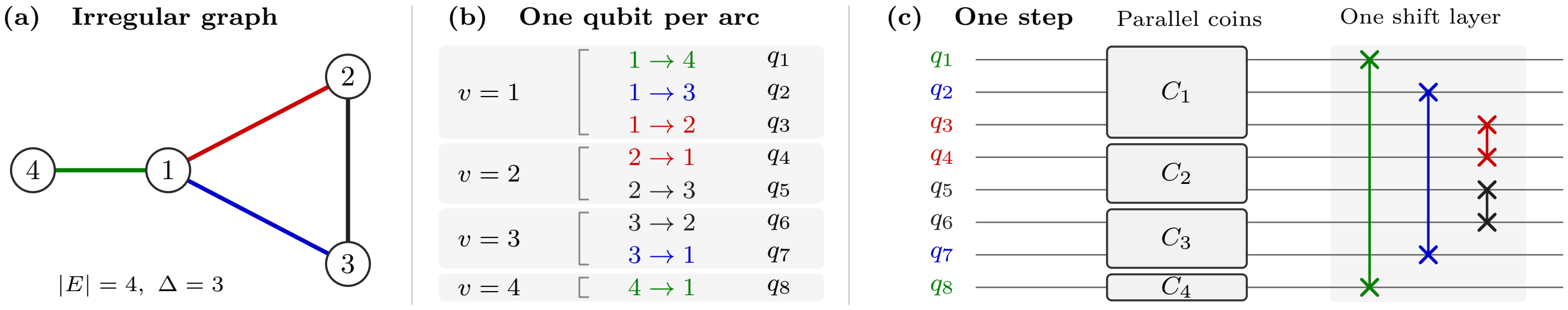
\begin{figure*}[t]
\centering
\begin{tikzpicture}[x=1cm,y=-.365cm,font=\footnotesize,
  line join=round,line cap=round,
  vertex/.style={draw=black!83,fill=white,circle,minimum size=14pt,
    inner sep=0pt,line width=.7pt,font=\small},
  head/.style={anchor=west,font=\footnotesize\bfseries},
  lab/.style={font=\scriptsize}]
\draw[black!22] (4.72,-.65)--(4.72,8.52);
\draw[black!22] (9.63,-.65)--(9.63,8.52);
\node[head] at (0,-.27) {(a)\quad Irregular graph};
\node[head] at (5.00,-.27) {(b)\quad One qubit per arc};
\node[head] at (9.93,-.27) {(c)\quad One step};
\node[lab,anchor=west] at (12.52,-.27) {Parallel coins};
\node[lab,anchor=west] at (15.03,-.27) {One shift layer};
\coordinate (n4) at (.46,4.4);
\coordinate (n1) at (1.98,4.4);
\coordinate (n2) at (4.00,1.52);
\coordinate (n3) at (4.00,7.28);
\draw[sea,line width=1.35pt] (n1)--(n4);
\draw[rust,line width=1.35pt] (n1)--(n2);
\draw[ink,line width=1.35pt] (n1)--(n3);
\draw[black!87,line width=1.35pt] (n2)--(n3);
\foreach \v in {1,2,3,4}{\node[vertex] at (n\v) {$\v$};}
\node[lab] at (1.67,7.94) {$|E|=4,\ \Delta=3$};
\foreach \v/\first/\last in {1/1/3,2/4/5,3/6/7,4/8/8}{
  \pgfmathsetmacro{\midrow}{(\first+\last)/2}
  \fill[black!4,rounded corners=2pt] (5.02,{\first-.43}) rectangle (9.35,{\last+.43});
  \draw[black!47,line width=.55pt] (6.70,{\first-.30})--(6.6,{\first-.30})
    -- (6.6,{\last+.30})--(6.70,{\last+.30});
  \node[anchor=west] at (5.12,\midrow) {$v=\v$};
  \fill[black!5,rounded corners=1.5pt] (12.53,{\first-.4}) rectangle (14.1,{\last+.4});
}
\fill[black!4,rounded corners=1.5pt] (15.04,.55) rectangle (17.24,8.45);
\foreach \k/\v/\u/\col in {1/1/4/sea,2/1/3/ink,3/1/2/rust,4/2/1/rust,
  5/2/3/black!87,6/3/2/black!87,7/3/1/ink,8/4/1/sea}{
  \node[text=\col] at (7.53,\k) {$\v\to\u$};
  \node at (8.85,\k) {$q_{\k}$};
  \node[text=\col] at (10.68,\k) {$q_{\k}$};
  \draw[black!61,line width=.45pt] (11.06,\k)--(12.53,\k)
    (14.1,\k)--(17.65,\k);
}
\foreach \v/\first/\last in {1/1/3,2/4/5,3/6/7,4/8/8}{
  \draw[black!80,line width=.65pt,rounded corners=1.5pt] (12.53,{\first-.4}) rectangle (14.1,{\last+.4});
  \node at (13.315,{(\first+\last)/2}) {$C_{\v}$};
}
\foreach \x/\top/\bot/\col in {15.48/1/8/sea,16.14/2/7/ink,16.8/3/4/rust,16.8/5/6/black!87}{
  \draw[\col,line width=.8pt] (\x,\top)--(\x,\bot);
  \foreach \y in {\top,\bot}{
    \draw[\col,line width=1pt] ({\x-.09},{\y-.245})--({\x+.09},{\y+.245})
      ({\x-.09},{\y+.245})--({\x+.09},{\y-.245});
  }
}
\end{tikzpicture}
\caption{From an irregular graph to a circuit. (a) Four edges give eight arcs. (b) Grouping the arc qubits by starting vertex gives four registers of sizes $3,2,2,1$. (c) The four coins run in parallel. The shift exchanges opposite arcs, for example $q_3$ and $q_4$ for the edge $\{1,2\}$. The four SWAPs are offset for clarity and run in one layer. Each coin box represents a local circuit.}
\label{fig:encoding}
\end{figure*}

Hines and Stamp~\cite{Hines} encoded walk vertices by the location of a single excitation. Geller \textit{et al.}~\cite{Geller} used the same subspace for quantum simulation. In the coined walk of Dubovitskii \textit{et al.}~\cite{Dub}, each qubit represents a directed edge, giving $n=2m$ data qubits. In the state $\ket{v,u}$ only the qubit for $v\to u$ is $1$. This \emph{one-hot encoding}, also called unary encoding in Ref.~\cite{Tudor}, allows the single excitation to be in a superposition across arcs [Fig.~\ref{fig:encoding}(a),(b)].

The $d_v$ qubits for arcs leaving $v$ form its local register. We call them the \emph{ports} or \emph{modes} of $v$. Each coin leaves the all-zero state, or \emph{vacuum}, unchanged. When the walker is at $v$, all other registers therefore stay empty. By linearity this works for any superposition of positions.

All coins can run in parallel on their disjoint registers. The shift swaps the arc qubits of each edge. These pairs are also disjoint, so with unrestricted connectivity the shift takes one layer [Fig.~\ref{fig:encoding}(c)]. For local circuits of depths $D(C_v)$, this gives
\[
 D_{\rm step}\le\max_v D(C_v)+1.
\]
At fixed maximum degree this bound is independent of graph size. We use full edge reversal after the coin. The experiments of Ref.~\cite{Dub} use a partial swap before the coin, which we retain in the comparisons in Appendices~\ref{app:hardware}--\ref{app:empirical}.

\subsection{Implementing the Grover coin}

The Grover coin treats all neighbors symmetrically. At a vertex of degree $d=d_v$ it reflects about the uniform superposition of outgoing directions,
\[
 \ket{s_v}=\frac{1}{\sqrt d}\sum_{u\in\Gamma(v)}\ket{v,u},
 \qquad C_v=2\proj{s_v}-I_d .
\]
It preserves $\ket{s_v}$ and negates every orthogonal component.

Take a circuit $P_v$ that prepares $\ket{s_v}$ from $\ket{0^d}$. Undo the preparation, reflect about $\ket{0^d}$ and restore the original basis. On the local single-excitation subspace this gives
\[
 C_v=P_v\bigl(2\proj{0^d}-I\bigr)P_v^\dagger .
\]
Appendix~\ref{app:hardware} explains how to fix the phase on the vacuum.

The uniform single-excitation state is also called a $W$ state. A balanced tree of two-qubit rotations prepares it in logarithmic depth without ancillas~\cite{Johri,Tudor,Cruz,KP}. For large $d$, Dubovitskii \textit{et al.}~\cite{Dub} use such a preparation and implement the central reflection with a multicontrolled gate. Their decomposition adds a term linear in $d$ to the depth of the two changes of basis. Appendix~\ref{app:hardware} gives the reported entangling depths.

\subsection{Computational model}

We count layers of arbitrary one- and two-qubit gates. Gates on disjoint qubits can run in parallel, and any pair may interact. A SWAP counts as one logical layer. We report entangling depths separately.

Each result specifies an ancilla budget $A$. In the \emph{ancilla-free} case ($A=0$), the circuit uses only the $n=2|E|$ data qubits. For $A>0$ it may use at most $A$ additional qubits, giving a total budget $W=n+A$. A lower bound valid for every $A$ holds even with unlimited ancillas.

Any ancillas start in $\ket{0}$ and must return to $\ket{0}$ for an exact implementation. Let $J$ encode the walker on the data wires and append the initialized ancillas, if any. We define $D_A(B,\eps)$ as the minimum depth of a unitary circuit $V$ satisfying
\begin{equation}
 \norm{VJ-JB}_{\rm op}\le\eps .
 \label{eq:error}
\end{equation}
This bounds the state-vector error on every unit input, including any final leakage or failure to reset ancillas. It also covers inputs entangled with another register. Intermediate states may leave the encoding.

The compiler knows the graph, coins and shift. We exclude state initialization, measurement, hardware routing and conversion to a finite gate set unless stated otherwise. Logarithms are base two.

\section{Optimal depth of a single step}\label{sec:step}

In the circuit of Sec.~\ref{sec:model}, the coins at different vertices run in parallel, and a single layer of swaps moves the walker along the edges. How much depth is needed to mix the amplitudes at a single vertex? For the Grover coin at a vertex of degree $d\ge3$, every output amplitude depends on all $d$ inputs.

We first adapt a known unary reflection circuit~\cite{Johri,Tudor} to the walk and prove a matching lower bound. We then consider approximation and arbitrary unitary coins.

\subsection{From the Grover coin to weighted reflections}\label{sec:exactstep}

Recall that the Grover coin at a vertex $v$ is a reflection about the uniform superposition of its outgoing directions,
\[
 C_v=2\proj{s_v}-I,\qquad
 \ket{s_v}=\frac{1}{\sqrt{d_v}}\sum_{u\in\Gamma(v)}\ket{v,u}.
\]
The graph determines $\ket{s_v}$, while the walker may arrive in an arbitrary superposition $\ket{\psi_v}$ of these directions. Decomposing this input into a component parallel to $\ket{s_v}$ and a component orthogonal to it gives
\begin{equation}
 \begin{aligned}
 \ket{\psi_v}&=\alpha\ket{s_v}+\ket{\psi_v^\perp},\\
 C_v\ket{\psi_v}&=\alpha\ket{s_v}-\ket{\psi_v^\perp},
 \end{aligned}
 \label{eq:decompose}
\end{equation}
where $\alpha=\langle s_v|\psi_v\rangle$. Implementing the Grover coin thus amounts to changing the relative phase between these two components.

Dubovitskii \textit{et al.}~\cite{Dub} accomplish this at high-degree vertices by mapping $\ket{s_v}$ to the all-zero state, applying a multicontrolled phase operation and reversing the transformation. While their change of basis already admits a logarithmic-depth implementation~\cite{Cruz}, the decomposition of the multicontrolled operation introduces a contribution linear in the vertex degree.

We can avoid this contribution by exploiting the one-hot encoding of the walker. Let $\ket{e_j}$ denote the computational basis state in which only the $j$th port of vertex $v$ is occupied. Consider a state-preparation circuit $B_v$ that preserves excitation number, fixes the vacuum and satisfies
\[
 B_v\ket{e_1}=\ket{s_v}.
\]
Johri \textit{et al.}~\cite{Johri} construct such a circuit using a balanced tree of two-qubit rotations. In each layer the rotations split amplitudes on disjoint pairs, doubling the number of available branches until all ports are reached. The preparation therefore takes only logarithmic depth.

The states $B_v\ket{e_j}$ form an orthonormal basis whose first vector is $\ket{s_v}$. Applying $B_v^\dagger$ expresses the input in this basis on the same physical ports,
\[
 B_v^\dagger\ket{\psi_v}=\alpha\ket{e_1}+
 \sum_{j=2}^{d_v}\beta_j\ket{e_j}.
\]
The first port now carries precisely the amplitude of the parallel component, while the remaining ports jointly represent the orthogonal component.

Giurgica-Tiron \textit{et al.}~\cite{Tudor} showed that each reflection in their unary Grover iterate reduces to a single Pauli $Z$ gate. We adapt this identity to the signs of the walk coin. Each $Z_j$ negates the amplitude on port $j$ and leaves the other amplitudes unchanged. Applying these gates simultaneously to all ports except the first and restoring the original basis yields
\begin{equation}
 C_v=B_v\left(\prod_{j=2}^{d_v} Z_j\right)B_v^\dagger .
 \label{eq:localexample}
\end{equation}
A single $Z$ on the first port would instead implement $-C_v$ on the occupied register. We use the complementary signs to implement $C_v$ exactly while leaving empty vertex registers unchanged. Both phase patterns take at most one layer.

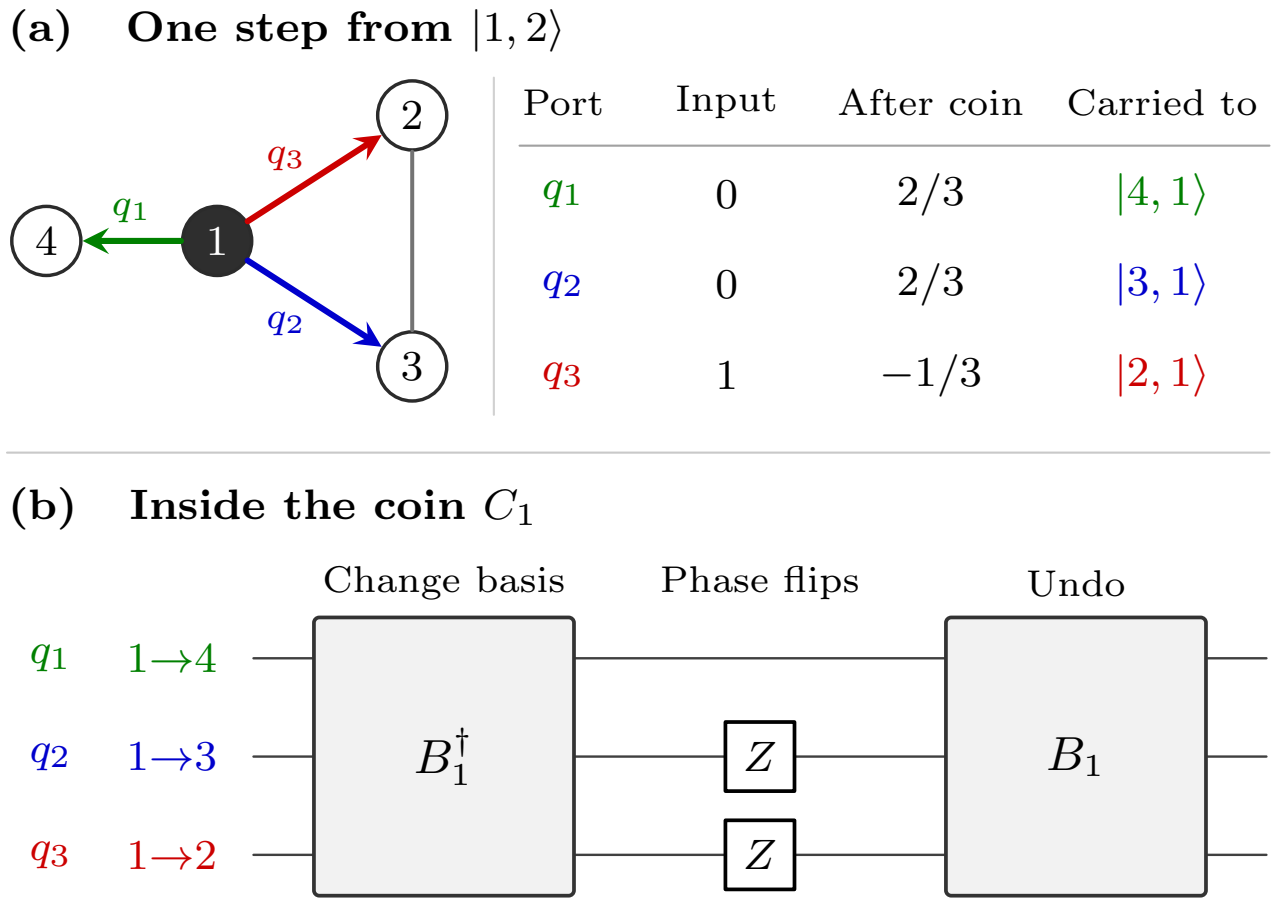
\begin{figure}[!hbp]
\centering
\begin{tikzpicture}[x=1cm,y=-1cm,font=\footnotesize,line cap=round,line join=round,
 v/.style={draw=black!83,fill=white,circle,minimum size=13pt,inner sep=.3pt,line width=.65pt},
 hd/.style={anchor=west,inner sep=0pt,font=\footnotesize\bfseries},
 smalllab/.style={font=\scriptsize,inner sep=1pt},
 blk/.style={line width=.7pt,draw=black!80,fill=black!5,rounded corners=1pt}]
 \node[hd] at (0,0) {(a)\quad One step from $\ket{1,2}$};
 \node[v] (n4) at (.26,1.39) {$4$};
 \node[v,fill=black!82,text=white] (n1) at (1.39,1.39) {$1$};
 \node[v] (n2) at (2.68,.56) {$2$};
 \node[v] (n3) at (2.68,2.22) {$3$};
 \draw[black!55,line width=.75pt] (n2)--(n3);
 \draw[sea,->,>=stealth,line width=1.15pt] (n1)--(n4) node[midway,above=2pt,smalllab] {$q_1$};
 \draw[ink,->,>=stealth,line width=1.15pt] (n1)--(n3) node[midway,below left=0pt,smalllab] {$q_2$};
 \draw[rust,->,>=stealth,line width=1.15pt] (n1)--(n2) node[midway,above left=0pt,smalllab] {$q_3$};
 \draw[black!18] (3.22,.31)--(3.22,2.54);
 \foreach \x/\lab in {3.68/Port,4.76/Input,6.11/After coin,7.64/Carried to}
   \node[smalllab] at (\x,.47){\lab};
 \draw[black!37] (3.39,.76)--(8.35,.76);
 \foreach \y/\c/\p/\start/\finish/\u in {1.08/sea/1/0/{2/3}/4,1.68/ink/2/0/{2/3}/3,2.28/rust/3/1/{-1/3}/2}{
  \node[text=\c] at (3.68,\y) {$q_\p$};
  \node at (4.76,\y){$\start$};
  \node at (6.11,\y){$\finish$};
  \node[text=\c] at (7.64,\y) {$\ket{\u,1}$};}
 \draw[black!21] (0,2.79)--(8.35,2.79);
 \node[hd] at (0,3.16) {(b)\quad Inside the coin $C_1$};
 \foreach \y/\c/\p/\u in {4.15/sea/1/4,4.8/ink/2/3,5.45/rust/3/2}{
  \node[text=\c] at (.29,\y) {$q_\p$};
  \node[text=\c] at (1.09,\y) {$1{\to}\u$};
  \draw[black!75,line width=.45pt] (1.63,\y)--(8.33,\y);}
 \foreach \x/\bname/\btitle in {2.89/{B_1^\dagger}/{Change basis},7.07/{B_1}/{Undo}}{
  \node[smalllab] at (\x,3.65) {\btitle};
  \draw[blk] ({\x-.86},3.88) rectangle ({\x+.86},5.72);
  \node[font=\small] at (\x,4.80){$\bname$};}
 \node[smalllab] at (4.98,3.65) {Phase flips};
 \foreach \y in {4.8,5.45}
   \node[draw=black,text=black,fill=white,minimum size=13pt,inner sep=1pt,line width=.7pt] at (4.98,\y) {$Z$};
\end{tikzpicture}
\caption{Grover coin at vertex 1 of Fig.~\ref{fig:encoding}. (a) For input $\ket{1,2}$, the coin redistributes the amplitude among the three outgoing directions before the shift carries them to the neighbors. (b) For any input, $B_1^\dagger$ places the overlap with $\ket{s_1}$ on $q_1$. Two parallel $Z$ gates negate the orthogonal component, after which $B_1$ restores the original basis. We show the circuit before combining adjacent gates.}
\label{fig:exact}
\end{figure}

Figure~\ref{fig:exact} illustrates this construction for the degree-three vertex of the graph introduced in Sec.~\ref{sec:model}.

The construction applies equally to reflections about arbitrary weighted superpositions~\cite{Wong,Portugal,Ortega},
\[
 \ket{s_v}=\sum_{u\in\Gamma(v)}
 \e^{i\phi_{vu}}\sqrt{p_{vu}}\ket{v,u},\qquad \sum_u p_{vu}=1,
\]
where $p_{vu}\ge0$. We choose a port of positive weight as the first port and adjust the rotation angles and phases of $B_v$ accordingly. Since ports of zero weight need only a phase flip, the depth depends on the maximum number of positive weights at any vertex,
\[
 r=\max_{v\in V}|\{u\in\Gamma(v):p_{vu}>0\}|.
\]
For the Grover coin, $r=\Delta$.

\begin{theorem}[Exact implementation of reflection coins]\label{thm:stepHi}\,\cert{stepHi}
On any graph, a quantum walk step with independently chosen reflection coins and edge reversal can be implemented exactly without ancillary qubits using $\mathcal{O}(|E|)$ gates and depth
\[
 D_0(U,0)\le2\lceil\log_2r\rceil\qquad(r\ge2).
\]
For $r=1$, at most two layers suffice.
\end{theorem}

\emph{Proof idea (Appendix~\ref{app:exact}).}
Each of the two basis transformations in Eq.~\eqref{eq:localexample} requires at most $\lceil\log_2r\rceil$ layers. The two rotations immediately preceding and following the phase operation act on the same pair of qubits and can be combined with the intervening phase into a single two-qubit gate~\cite{Tudor}. All remaining phase gates run in parallel with this gate. The coin circuit therefore has depth at most
\[
 D_{\rm coin}\le 2\lceil\log_2r\rceil-1.
\]
Applying all coins in parallel and adding one layer for the shift proves the claim.

\emph{Comparison with Dubovitskii \textit{et al.}}
Dubovitskii \textit{et al.}~\cite{Dub} report entangling depths for individual coins. Table~\ref{tab:coincomparison} reconstructs their large-degree schedule in our logical gate model, including the shift. The linear term comes from their choice of decomposition~\cite{ZB}. Even if we retain the controls, the phase on the walk subspace can be implemented by a controlled special unitary (Appendix~\ref{app:hardware}). Corollary~2 of Ref.~\cite{ClaudonMC} and Theorem~3 of Ref.~\cite{Silva} then give the alternatives in Table~\ref{tab:coincomparison}.

\begin{table}[!htbp]
\caption{Logical layers for one exact Grover step on a $\Delta$-regular graph or a star with $\Delta$ leaves ($\Delta\ge7$). All budgets include edge reversal and use no ancillas. The lower panel evaluates the explicit formulas.}
\label{tab:coincomparison}
\centering\small
\begin{tabular*}{\columnwidth}{@{\extracolsep{\fill}}lr@{}}
\toprule
Implementation & Step depth\\
\midrule
Linear schedule~\cite{Dub,ZB} & $2\lceil\log_2\Delta\rceil+8\Delta-15$\\
Controls via Claudon \textit{et al.}~\cite{ClaudonMC} & $\mathcal{O}(\log^3\Delta)$\\
Controls via Silva and da Silva~\cite{Silva} & $\mathcal{O}(\log\Delta)$\\
Unary reflection~\cite{Johri,Tudor} (Thm.~\ref{thm:stepHi}) & $2\lceil\log_2\Delta\rceil$\\
\bottomrule
\end{tabular*}
\par\smallskip
\begin{tabular*}{\columnwidth}{@{\extracolsep{\fill}}lrrrrr@{}}
Degree $\Delta$ & 8 & 16 & 64 & 256 & $1\,024$\\
\midrule
Ref.~\cite{Dub}, reconstructed & 55 & 121 & 509 & $2\,049$ & $8\,197$\\
Theorem~\ref{thm:stepHi} & 6 & 8 & 12 & 16 & 20\\
\bottomrule
\end{tabular*}
\end{table}

The exponential reduction applies to the linear schedule in the first row. The unary construction avoids the controls entirely. We now show that no circuit can improve its asymptotic depth, even with unlimited ancillas.

\begin{theorem}[Lower bound for exact reflection coins]\label{thm:step}\,\cert{stepLo}
Every step satisfying the assumptions of Theorem~\ref{thm:stepHi} with $r\ge3$ requires, for any ancilla budget $A\ge0$,
\begin{equation}
 D_A(U,0)\ge\lceil\log_2(r+1)\rceil .
 \label{eq:reflectionstep}
\end{equation}
\end{theorem}

\emph{Proof idea (Appendix~\ref{app:exact}).}
At a vertex with $r\ge3$ positive weights, at least one such weight $p$ differs from $1/2$. The corresponding row of the coin has diagonal entry $2p-1\ne0$, so its outgoing amplitude depends on all $r$ supported inputs. After the shift, this amplitude is stored on a qubit belonging to a neighboring vertex.

Tracing the dependencies of this output backwards therefore identifies at least $r+1$ wires, including the output wire itself. Each layer of two-qubit gates can at most double the number of wires reached~\cite{fang}, so establishing these dependencies takes at least $\lceil\log_2(r+1)\rceil$ layers.

For $r\ge3$, our ancilla-free construction is within a factor of two of the optimal depth even when competing circuits have unlimited ancillas. In particular, for a Grover step on any graph,
\[
 D_A(U,0)=\Theta(\log_2(\Delta+1)).
\]

\subsection{Approximating a reflection step}\label{sec:finite}

If we allow a small implementation error, we may be able to simplify the two basis transformations that account for most of the depth in Sec.~\ref{sec:exactstep}.

A natural first approach is to approximate the uniform superposition at a vertex of degree $d$ by retaining only $k$ outgoing directions. After renormalization, the overlap with the original superposition is $\sqrt{k/d}$, and the two reflections differ in operator norm by
\[
 2\sqrt{1-k/d}.
\]
Even an error of $\eps=1/4$ would require retaining at least $63/64$ of the original directions. Truncating the superposition in this manner therefore offers little improvement.

Instead, consider stopping the balanced tree before it has combined all amplitudes of the prescribed superposition into a single port. If we divide the ports into equally weighted groups and combine the amplitudes within each group separately, the desired superposition becomes uniform over the remaining representative ports.

Every permutation of these representatives preserves the uniform superposition, whereas suitable combinations of permutations can distinguish it from all orthogonal states. Building on techniques for approximate reflections~\cite{MNRS,Chowdhury,Claudon}, we exploit this distinction to implement the required phase changes without completing the preparation tree.

For weighted reflections, the work required to form equally weighted groups depends on how concentrated the original weights are. We quantify this concentration by imposing the bound
\[
 p_{vu}\le\frac{\kappa}{d_v},\qquad 1\le\kappa\le\Delta.
\]
Here $\kappa=1$ corresponds to uniform weights, while $\kappa=\Delta$ allows arbitrary weights.

\begin{theorem}[Approximate implementation of reflection coins]\label{thm:biasHi}\,\cert{biasHi}
On any graph, a quantum walk step with reflection coins satisfying $p_{vu}\le\kappa/d_v$ can be implemented without ancillary qubits to operator-norm error $0<\eps\le1/4$ in depth
\begin{equation}
 D_0(U,\eps)=\mathcal{O}\!\left(1+\log_2\min\left\{\Delta,\frac{\kappa}{\eps^2}\right\}\right).
 \label{eq:biasstep}
\end{equation}
\end{theorem}

\emph{Proof idea (Appendix~\ref{sec:approx}).}
We first redistribute the prescribed weights among groups of approximately equal size. Within each group, a shallow tree of rotations concentrates the corresponding component of the reflection state onto a representative port.

We choose permutations whose average preserves the uniform superposition and contracts every orthogonal component~\cite{HLW}. A unitary circuit realizes this average on the representatives by temporarily transferring amplitude to other data ports. Repeated mixing and suitable phase rotations approximate the reflection to the desired accuracy. Whenever the exact construction is shallower, we use Theorem~\ref{thm:stepHi} instead.

Since the coins act on mutually orthogonal subspaces of the walker's state space, their errors do not accumulate across vertices,
\begin{equation}
 \|\widetilde U-U\|_{\rm op}=\max_v\|\widetilde C_v-C_v\|_{\rm op}.
 \label{eq:maximum}
\end{equation}

To determine whether the dependence on accuracy and weight concentration can be improved, we extend the lower-bound argument of Theorem~\ref{thm:step} to approximate implementations.

\begin{theorem}[Lower bound for approximate reflection coins]\label{cor:bias}\,\cert{bias}
For every graph, every $1\le\kappa\le\Delta$ and every $0<\eps\le1/4$, there exist reflection coins satisfying $p_{vu}\le\kappa/d_v$ for which any implementation requires, for all $A\ge0$,
\[
 D_A(U,\eps)=\Omega\!\left(1+\log_2\min\left\{\Delta,\frac{\kappa}{\eps^2}\right\}\right).
\]
\end{theorem}

\emph{Proof idea (Appendix~\ref{app:bias}).}
An exact circuit must reproduce even an arbitrarily small dependence of one output amplitude on a particular input. An approximate circuit may neglect sufficiently small contributions. We therefore consider several output ports simultaneously and construct two input superpositions that a sufficiently shallow circuit cannot distinguish on these ports. The prescribed reflection produces a difference exceeding the allowed error.

For the Grover coin, Theorems~\ref{thm:biasHi} and~\ref{cor:bias} yield
\[
 D_A(U,\eps)=\Theta\!\left(1+\log_2\min\left\{\Delta,\frac{1}{\eps^2}\right\}\right).
\]
Thus, for any fixed positive error tolerance, the Grover step admits an implementation whose depth is independent of graph size and maximum degree.

The constants remain substantial. Even the improved implementation of Appendix~\ref{app:short} first outperforms the exact reflection tree at $2^{39}+1$ ports for $\eps=1/4$ and $\kappa\le2$. We therefore use the exact construction in our numerical evaluations.

\subsection{Arbitrary unitary coins at fixed workspace}

A reflection is completely specified by a single quantum state. An arbitrary unitary coin specifies the transformation of an entire orthonormal basis and can contain $d_v^2$ independent real parameters.

A general $d_v$-dimensional unitary can be implemented using a mesh of pairwise rotations in depth linear in $d_v$~\cite{clements}. Alternatively, techniques for unitary synthesis allow us to reduce the depth by introducing additional qubits~\cite{neh,yuan,sun}.

For quantum walks, the one-hot encoding provides an additional opportunity. Even without ancillary qubits, a vertex may temporarily use qubits belonging to other vertices as workspace. Consider any three idle data qubits. Since the entire walk contains only one excitation, these qubits can occupy only four computational basis states,
\[
 \ket{000},\quad\ket{100},\quad\ket{010},\quad\ket{001}.
\]
Their quantum information can therefore be stored reversibly on two qubits, temporarily freeing the third for computation. After implementing the desired operation, we restore the original encoding.

\begin{theorem}[Exact implementation of arbitrary unitary coins]\label{thm:spaceHi}\,\cert{spaceHi}
On any graph, a quantum walk step with arbitrary unitary coins can be implemented exactly using at most $A\ge0$ ancillary qubits in depth
\begin{equation}
 D_A(U,0)=\mathcal{O}\!\left(\log_2(\Delta+1)+
 \frac{\sum_{v\in V}d_v^2}{2|E|+A}\right).
 \label{eq:space}
\end{equation}
\end{theorem}

\emph{Proof idea (Appendix~\ref{app:space}).}
We divide each coin into smaller unitary operations whose dimensions are chosen according to the available workspace. Vertices are grouped into batches so that all operations within a batch can be implemented simultaneously. By adapting the size of the operations to the available qubit budget, we ensure that a bounded number of batches suffices and restore all borrowed qubits between batches.

The logarithmic term in Eq.~\eqref{eq:space} describes the depth required to propagate information across a high-degree vertex, while the second term accounts for the number of independent parameters that must be implemented using the available qubits. Both contributions are necessary in the worst case.

\begin{theorem}[Lower bound for arbitrary unitary coins]\label{thm:space}\,\cert{space}
For every graph, there exists a choice of unitary coins for which any exact implementation of a quantum walk step requires
\[
 D_A(U,0)=\Omega\!\left(\log_2(\Delta+1)+
 \frac{\sum_{v\in V}d_v^2}{2|E|+A}\right).
\]
The same choice establishes this bound simultaneously for every ancilla budget, every assignment of ports to physical qubits and every permutation of the arcs.
\end{theorem}

\emph{Proof idea (Appendix~\ref{app:space}).}
Following the parameter-counting approach of Shende \textit{et al.}~\cite{Shende} and the algebraic method of Jia and Wolf~\cite{JiaWolf}, we choose coins whose matrix entries encode $\sum_v d_v^2$ independent real parameters and for which at least one output depends on all $\Delta$ inputs of a maximum-degree vertex. The latter property implies a logarithmic depth requirement by the information-propagation argument of Theorem~\ref{thm:step}. A layer of one- and two-qubit gates on $2|E|+A$ qubits can introduce only $\mathcal{O}(2|E|+A)$ independent parameters. Implementing all coin parameters therefore requires
\[
 D_A(U,0)=\Omega\!\left(\frac{\sum_v d_v^2}{2|E|+A}\right).
\]
Combining the two lower bounds proves the theorem.

Theorems~\ref{thm:spaceHi} and~\ref{thm:space} establish the optimal worst-case depth of an exact step with arbitrary unitary coins for every fixed graph and ancilla budget.

\subsection{How many qubits are required for logarithmic depth?}

For reflection coins, the maximum degree determines the worst-case depth of an exact step. For arbitrary unitary coins, the distribution of vertex degrees across the graph also becomes relevant.

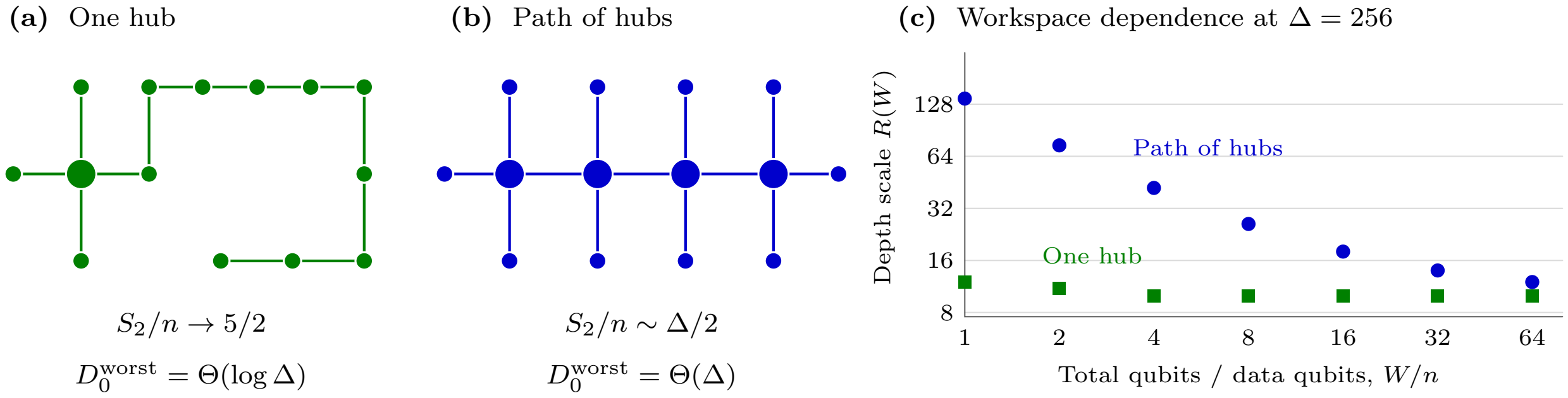
\begin{figure*}[t]
\centering
\begin{tikzpicture}[x=1cm,y=1cm,font=\footnotesize,line cap=round]
\begin{scope}[shift={(0,0)}]
\node[anchor=west] at (0,3.8) {\textbf{(a)}\ \ One hub};
\draw[sea,thick] (.17,2.18)--(.88,2.18)--(1.59,2.18)--(1.59,3.09)--(3.84,3.09)--(3.84,1.27)--(2.34,1.27);
\draw[sea,thick] (.88,3.09)--(.88,1.27);
\foreach \x/\y in {.17/2.18,.88/3.09,.88/1.27,1.59/2.18,1.59/3.09,2.15/3.09,2.72/3.09,3.28/3.09,3.84/3.09,3.84/2.18,3.84/1.27,3.09/1.27,2.34/1.27}
 \filldraw[fill=sea,draw=white,line width=.6pt] (\x,\y) circle(2.6pt);
\filldraw[fill=sea,draw=white,line width=.55pt] (.88,2.18) circle(4.5pt);
\node at (2.03,.6) {$S_2/n\to 5/2$};
\node at (2.03,.06) {$D_0^{\rm worst}=\Theta(\log\Delta)$};
\end{scope}
\begin{scope}[shift={(4.62,0)}]
\node[anchor=west] at (0,3.8) {\textbf{(b)}\ \ Path of hubs};
\draw[ink,thick] (.06,2.18)--(4.18,2.18);
\foreach \x in {.06,4.18}\filldraw[fill=ink,draw=white,line width=.6pt] (\x,2.18) circle(2.6pt);
\foreach \x in {.74,1.66,2.58,3.50}{
\draw[ink,thick] (\x,1.27)--(\x,3.09);
\foreach \y in {1.27,3.09}\filldraw[fill=ink,draw=white,line width=.6pt] (\x,\y) circle(2.6pt);
\filldraw[fill=ink,draw=white,line width=.55pt] (\x,2.18) circle(4.5pt);}
\node at (2.12,.6) {$S_2/n\sim\Delta/2$};
\node at (2.12,.06) {$D_0^{\rm worst}=\Theta(\Delta)$};
\end{scope}
\begin{scope}[shift={(10.12,.73)},x=.989cm,y=.545cm,font=\scriptsize]
\node[anchor=west,font=\footnotesize] at (-.83,5.63) {\textbf{(c)}\ \ Workspace dependence at $\Delta=256$};
\foreach \j/\lab in {0/8,1/16,2/32,3/64,4/128}{
 \draw[black!14] (0,\j)--(6.32,\j);
 \node[anchor=east] at (0,\j) {\lab};}
\draw[black!60] (0,4.99)--(0,-.08)--(6.32,-.08);
\foreach \x/\v/\hi/\lo in {0/1/138/12,1/2/74/11,2/4/42/10,3/8/26/10,4/16/18/10,5/32/14/10,6/64/12/10}{
 \node[anchor=north] at (\x,-.12) {\v};
 \pgfmathsetmacro{\h}{ln(\hi/8)/ln(2)}
 \pgfmathsetmacro{\low}{ln(\lo/8)/ln(2)}
 \fill[ink] (\x,\h) circle(2.1pt);
 \node[fill=sea,inner sep=0pt,minimum size=3.9pt] at (\x,\low) {};}
\node[anchor=west,text=ink] at (1.66,3.18) {Path of hubs};
\node[anchor=west,text=sea] at (.7,1.1) {One hub};
\node[rotate=90] at (-.85,2.6) {Depth scale $R(W)$};
\node at (3,-1.23) {Total qubits / data qubits, $W/n$};
\end{scope}
\end{tikzpicture}
\caption{Influence of the degree distribution on circuit depth. (a) A tree with a single hub. (b) A tree of equal size and maximum degree with multiple hubs. Both examples have $\Delta=4$. (c) Equation~\eqref{eq:rate} gives the worst-case depth up to constant factors at $\Delta=256$. The points show this scale for increasing qubit budgets. Here $n=2|E|$ and $S_2=\sum_v d_v^2$. Both axes are logarithmic.}
\label{fig:degree}
\end{figure*}

Consider the two families of trees in Fig.~\ref{fig:degree}. Both have maximum degree $\Delta$ and $|E|=\Delta^2-\Delta+1$ edges. In the first family, we extend a single arm of a star graph. In the second, we arrange $\Delta$ vertices of degree $\Delta$ along a path and attach the remaining vertices as leaves.

Although both families require the same number of data qubits, the second contains considerably more vertices at which a large unitary must be implemented. Without ancillary qubits, the second contribution to Eq.~\eqref{eq:space} becomes
\[
 \frac{\sum_v d_v^2}{2|E|}.
\]
If we choose a directed edge uniformly at random, this is the expected degree of the vertex from which it originates.

For the first graph family this expectation approaches $5/2$ as $\Delta$ increases. For the second, it grows asymptotically as $\Delta/2$. Consequently, the optimal worst-case depths without ancillas are
\[
 D_0^{(a)}=\Theta(\log_2\Delta),\qquad D_0^{(b)}=\Theta(\Delta).
\]
Increasing the budget $W=2|E|+A$ reduces the number of parameters per qubit but leaves the propagation bound unchanged. To compare these effects in Fig.~\ref{fig:degree}(c), we round the two terms in Eq.~\eqref{eq:space} to obtain a reference value for depth,
\begin{equation}
 R(W)=1+\lceil\log_2(\Delta+1)\rceil+
 \left\lfloor\frac{\sum_v d_v^2}{W}\right\rfloor.
 \label{eq:rate}
\end{equation}
Appendix~\ref{app:space} gives $R(W)/11\le D_A^{\rm worst}(0)\le cR(W)$ for a universal constant $c$. Thus $R(W)$ tracks the worst-case depth up to constant factors. The rounding changes the sum in Eq.~\eqref{eq:space} by less than two.

By Theorems~\ref{thm:spaceHi} and~\ref{thm:space}, logarithmic depth is guaranteed once the two terms are comparable or the logarithm dominates. The minimum total budget therefore scales as
\begin{equation}
 W_{\log}=\Theta\!\left(\max\left\{2|E|,\frac{\sum_vd_v^2}{\log_2(\Delta+1)}\right\}\right).
 \label{eq:threshold}
\end{equation}
On a $d$-regular graph, the optimal worst-case depth without ancillary qubits is linear in $d$. Reducing this depth to logarithmic in $d$ requires $\Theta(2|E|d/\log_2(d+1))$ total qubits.

\subsection{Approximating arbitrary unitary coins}

The lower bound of Theorem~\ref{thm:space} counts independent coin parameters. With a nonzero error tolerance, some of these parameters may be irrelevant.

For example, coins with $\norm{C_v-I}_{\rm op}\le\eps$ at every vertex can still attain the exact lower bound. Yet the shift alone approximates this step to error $\eps$ in one layer.

We therefore count the distinguishable coins that circuits of a given depth can approximate~\cite{knill}. For any fixed $c>0$ and $0<\eps\le\min\{1/4,(2|E|)^{-c}\}$, Appendix~\ref{app:localnet} recovers the exact worst-case scaling,
\[
 D_A^{\rm worst}(\eps)=\Theta\!\left(\log_2(\Delta+1)+
 \frac{\sum_v d_v^2}{2|E|+A}\right).
\]
For fixed $0<\eps\le1/4$ the bounds also match whenever sufficient workspace is available to achieve logarithmic depth. With fewer qubits, a gap remains. In particular, on a star without ancillary qubits our current bounds are
\[
 D_0^{\rm worst}(\eps)=\Omega\!\left(\frac{\Delta}{\log_2(\Delta+1)}\right),
 \quad D_0^{\rm worst}(\eps)=\mathcal{O}(\Delta).
\]
Whether approximation permits an asymptotic reduction in the worst-case depth in this regime remains open.

\section{Compiling the complete evolution}\label{sec:time}

Repeating an optimal one-step circuit need not give an optimal circuit for the entire walk. If we access the walker only after $T$ steps, it suffices to reproduce the final transformation on every input. Razzoli \textit{et al.}~\cite{Razzoli} exploited this freedom on cycles by canceling adjacent Fourier transforms and their inverses. On a star, two successive coins can run in parallel.

\subsection{Two steps on a star}

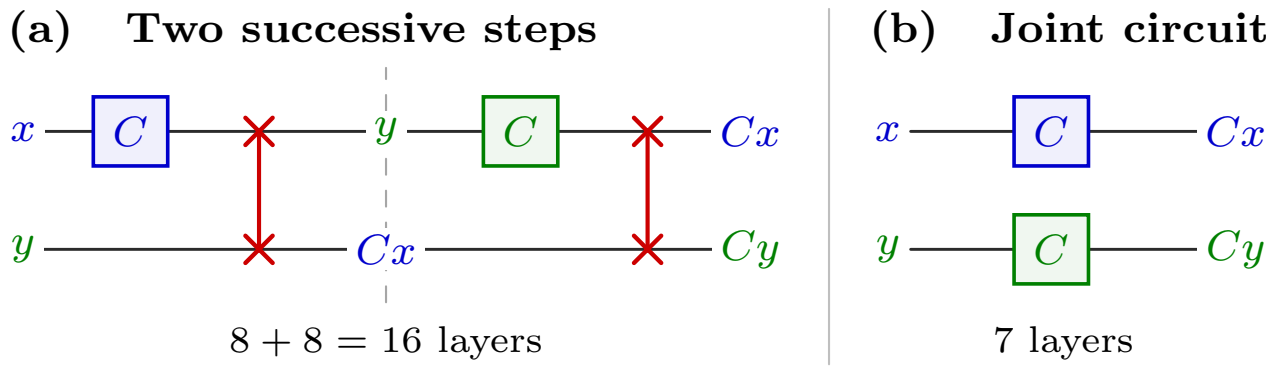
\begin{figure}[!htbp]
\centering
\begin{tikzpicture}[x=1cm,y=1cm,font=\footnotesize,line cap=round,
   amp/.style={fill=white,inner xsep=1.6pt,inner ysep=1.2pt},
   wire/.style={draw=black!83,line width=.55pt},
   coin/.style={draw=ink,fill=ink!6,text=ink,line width=.68pt,inner sep=0pt,minimum width=14pt,minimum height=13pt},
   ttl/.style={anchor=west,inner sep=0pt,font=\footnotesize\bfseries},
   desc/.style={inner sep=.5pt,font=\scriptsize}]
 \node[ttl] at (0,2.14) {(a)\quad Two successive steps};
 \node[ttl] at (5.70,2.14) {(b)\quad Joint circuit};
 \draw[black!25,thin] (5.44,-.06)--(5.44,2.29);
 \draw[black!35,dashed,thin] (2.51,.35)--(2.51,1.9);
 \foreach \Y/\X/\Out/\col in {1.48/x/Cx/ink,.70/y/Cy/sea}{
   \draw[wire] (.23,\Y)--(4.76,\Y);
   \draw[wire] (5.98,\Y)--(8.03,\Y);
   \foreach \xs in {.11,5.83}
      \node[amp,text=\col] at (\xs,\Y) {$\X$};
   \foreach \xe in {4.92,8.13}
      \node[amp,text=\col] at (\xe,\Y) {$\Out$};}
 \node[coin] at (.82,1.48) {$C$};
 \node[coin,draw=sea,text=sea,fill=sea!6] at (3.40,1.48) {$C$};
 \node[amp,text=sea] at (2.51,1.48) {$y$};
 \node[amp,text=ink] at (2.51,.70) {$Cx$};
 \foreach \x in {1.67,4.24}{
   \draw[rust,line width=.78pt] (\x,.70)--(\x,1.48);
   \foreach \y in {.70,1.48}{
     \draw[rust,line width=.83pt] (\x-.090,\y-.090)--(\x+.090,\y+.090)
        (\x-.090,\y+.090)--(\x+.090,\y-.090);}}
 \node[coin] at (6.91,1.48) {$C$};
 \node[coin,draw=sea,text=sea,fill=sea!6] at (6.91,.70) {$C$};
 \node[desc] at (2.51,.08) {$8+8=16$ layers};
 \node[desc] at (6.99,.08) {$7$ layers};
\end{tikzpicture}
\caption{Two Grover steps on a star with 16 leaves. Each line represents 16 arc qubits. (a) A seven-layer coin and a layer of parallel SWAPs implement each step. The dashed line marks the intermediate state. (b) The same two coins run simultaneously, giving the same output in seven layers.}
\label{fig:starcircuit}
\end{figure}

Lee, Lee, and Hillery~\cite{LeeStar} related two steps on a star to a Grover iteration. We take zero phases at the $d$ leaves [Fig.~\ref{fig:opening}(a)]. For any input $(x,y)$, let $x$ list amplitudes pointing away from the center and $y$ those pointing back, in the same leaf order. The center applies the Grover coin $C$ and the shift exchanges the registers, giving
\begin{equation}
 U(x,y)=(y,Cx),\qquad U^2(x,y)=(Cx,Cy).
 \label{eq:star}
\end{equation}
Both $x$ and $y$ are available at the input, so we can apply the two coins in parallel (Fig.~\ref{fig:starcircuit}).

A \emph{stepwise} circuit produces the correct state in the original encoding and resets all ancillas after each step.

\begin{lemma}[Two steps on a star]\label{lem:star}\,\cert{starBase}
For a Grover walk on a star with $d\ge3$ leaves, two steps admit an exact ancilla-free circuit of depth
\begin{equation}
 D_0(U^2,0)\le 2\lceil\log_2 d\rceil-1.
 \label{eq:starjoint}
\end{equation}
Every exact stepwise implementation requires at least $2\lceil\log_2(d+1)\rceil$ layers, even with unlimited ancillas.
\end{lemma}

\emph{Proof idea (Appendix~\ref{app:star}).}
Equation~\eqref{eq:star} allows the two coin circuits of Theorem~\ref{thm:stepHi} to share the same layers. A stepwise circuit must meet the lower bound of Theorem~\ref{thm:step} twice, since unitarity ensures that every input to the second step can occur.

For $d=16$ the joint circuit takes seven layers, repetition takes 16 and every exact stepwise circuit needs at least ten. Four steps give $U^4=I$~\cite{Yoshie}.

\subsection{Compiling the final transformation}

A \emph{static} walk reuses its coins, giving $B=U^T$. With \emph{programmable} coins, $B=U_{T-1}\cdots U_0$ can have independent parameters at each vertex and time.

We can compile each step or multiply the matrices classically and implement $B$ directly on $n=2|E|$ ports. With $W=n+A$ qubits, Theorem~\ref{thm:spaceHi} gives
\begin{equation}
 D_A(B,0)=\mathcal{O}\!\big(\min\{TR(W),\log_2 n+n^2/W\}\big),
 \label{eq:tworates}
\end{equation}
with $R(W)$ from Eq.~\eqref{eq:rate}. For reflections we may replace $R(W)$ by $\log_2(\Delta+1)$. The direct bound is independent of $T$, although computing $B$ can be costly.

To find independent blocks as on the star, form a bipartite graph joining input $i$ to output $j$ if $B_{ji}\ne0$.

\begin{lemma}[Independent blocks]\label{lem:blocks}\,\cert{blocks}
For unitary $B$, each component $i$ has the same number $b_i$ of inputs and outputs. On $W=n+A$ qubits,
\begin{equation}
 D_A(B,0)=\mathcal{O}\!\left(\log_2(1+\max_i b_i)+
                \frac{\sum_i b_i^2}{W}\right).
 \label{eq:split}
\end{equation}
\end{lemma}
\emph{Proof idea (Appendix~\ref{app:blocks}).}
Each block has orthonormal rows and columns, so it is square. Apply Theorem~\ref{thm:spaceHi} to the blocks and permute the outputs. For reflections use Theorem~\ref{thm:stepHi}.

\subsection{Matching bounds with sufficient workspace}

Fix $T\ge1$. Consider graphs with at most $M$ edges and maximum degree at most $\Delta$, where $M\ge8$ and $3\le\Delta\le M$.

\begin{theorem}[With sufficient workspace]\label{thm:timeHi}\,\cert{timeHi}
Every such walk with static or programmable unitary coins admits an exact circuit on $\mathcal{O}(M^2/\log_2 M)$ total qubits with depth
\begin{equation}
 D_A(B,0)=\mathcal{O}\!\left(\min\{T\log_2\Delta,\log_2 M\}\right).
 \label{eq:saturation}
\end{equation}
\end{theorem}

\emph{Proof idea (Appendix~\ref{app:space}).}
Since $\sum_vd_v^2\le2M\Delta$, this budget suffices for $\mathcal{O}(\log_2\Delta)$ layers per step or $\mathcal{O}(\log_2 M)$ layers for the entire product. We choose the shallower circuit in Eq.~\eqref{eq:tworates}.

Even static walks can require this depth. In Fig.~\ref{fig:opening}(b), one output depends equally on two inputs after one step, four after two and eight after three.

\begin{theorem}[Static walks at a prescribed time]\label{thm:time}\,\cert{timeLo}
For each such $M,\Delta,T$, there is a tree within these limits with positive undirected edge weights. For all $A\ge0$ and $0\le\eps\le1/4$, its static reflection walk satisfies
\begin{equation}
 D_A(U^T,\eps)\ge \tfrac18\min\{T\lfloor\log_2\Delta\rfloor,\lfloor\log_2 M\rfloor\}.
 \label{eq:finiteT}
\end{equation}
\end{theorem}

\emph{Proof idea (Appendix~\ref{app:transfer}).}
Take a tree with $b$ children per internal vertex and attach a leaf above the root. At each branching vertex, give the parent edge the same weight as all $b$ equally weighted child edges combined. The reflection exchanges the parent direction with the uniform superposition over the children. Tracing one output back through $t$ levels therefore reaches $b^t$ equal contributions. For $b$ a power of two, Lemma~\ref{lem:row} gives depth at least $t\log_2 b$ even at error $1/4$.

A finite tree may run out of levels before time $T$. Amplitudes can then return and interfere, so an earlier lower bound need not survive. By symmetry, we can represent each level by a single position on a path. Using spectral methods~\cite{vinet,guo}, we tune the weights so that evolving the selected output backwards for exactly $T$ steps produces a uniform superposition over arcs incident on the bottom leaves. The tree and weights may depend on $T$ but stay fixed during the walk.

Thus the worst-case depth grows as $T\log_2\Delta$ until it reaches order $\log_2 M$, even for static reflections.

\subsection{Exact evolution without ancillas}

We now set $A=0$ and allow $2\le\Delta\le M$, $T\ge1$.

\begin{theorem}[Ancilla-free compilation]\label{thm:programHi}\,\cert{progHi}
Every $T$-step walk within these graph limits admits an exact circuit of depth
\[
 D_0(B,0)\le4\min\{T\Delta,M\}.
\]
\end{theorem}

\emph{Proof idea (Appendix~\ref{app:sweep}).}
We apply the triangular decomposition of Reck \textit{et al.}~\cite{Reck} in the parallel order of Sameh and Kuck~\cite{Sameh}. This implements any $d$-port unitary in at most $2d-1$ layers. On a graph with $m\le M$ edges, we can apply this construction at every vertex followed by one shift layer per step, or once to the product on all $2m$ ports. Hence
\begin{equation}
 D_0(B,0)\le\min\{2T\Delta,4m-1\}.
 \label{eq:explicit}
\end{equation}

The lower bound counts parameters that remain independent in the product.

\begin{theorem}[Independently programmable coins]\label{thm:program}\,\cert{progLo}
For each such $M,\Delta,T$, some graph within these limits admits a choice of unitary coins for which
\begin{equation}
 D_0(B,0)\ge \frac{\min\{T\Delta,M\}}{384}.
 \label{eq:programmable}
\end{equation}
Only the coins may vary with time. The graph and edge reversal remain fixed.
\end{theorem}

\emph{Proof idea (Appendix~\ref{app:encounters}).}
Using permutation coins on a bipartite graph, we bring $\Omega(M\min\{T\Delta,M\})$ distinct pairs of inputs to common vertices. At each selected meeting we insert a rotation whose angle affects a distinct entry of the final matrix to first order. Since one layer can introduce only $\mathcal{O}(M)$ independent parameters, the worst-case depth is $\Theta(\min\{T\Delta,M\})$ by Theorem~\ref{thm:programHi} and Eq.~\eqref{eq:programmable}.

\subsection{What changes when the coins stay fixed?}

Static walks reuse their parameters, so the counting argument of Theorem~\ref{thm:program} no longer applies.

\begin{lemma}[One choice of coins for all times]\label{lem:powers}\,\cert{power}
On every graph with edge reversal, there are fixed unitary coins such that
\begin{equation}
 D_A(U^T,0)\ge R(W)/35\qquad(T\ge1,\ A\ge0).
 \label{eq:persistent}
\end{equation}
\end{lemma}
\emph{Proof idea (Appendix~\ref{app:persistent}).}
Orient the edges and track independent entries on the selected arcs through every power. On the same star where the Grover walk returns after four steps, a different fixed coin can force linear depth in the degree at \emph{every} positive time without ancillas.

For static reflections with $T\log_2\Delta\le\log_2 M$, Theorems~\ref{thm:stepHi} and~\ref{thm:time} show that repetition is worst-case optimal without ancillas, with depth $\Theta(T\log_2\Delta)$. Later times remain open in general (Table~\ref{tab:open}). Appendix~\ref{app:intermediate} treats intermediate budgets for programmable coins.

\begin{table*}[tbp]
\caption{Compilation of 24 static walks at 32 different times, giving 768 targets. The left columns give the first $T$ at which the direct mesh strategy beats its repeated counterpart. An asterisk marks a later tie or loss. The right columns count targets out of 96 per graph. \emph{Improved} counts strict savings over the best of four schedules. The final two columns count depths below $T L_{0.01}(U)$ before and after adding independent blocks (Appendix~\ref{app:numerics}).}
\label{tab:crossings}
\centering\small
\begin{tabular*}{\textwidth}{@{\extracolsep{\fill}}lcccccc@{}}
\toprule
&\multicolumn{3}{c}{First direct mesh win}&\multicolumn{1}{c}{Components}&\multicolumn{2}{c}{Below stepwise bound}\\
\cmidrule(lr){2-4}\cmidrule(lr){5-5}\cmidrule(l){6-7}
Graph & Uniform & Weighted & Haar & Improved & Baseline & With components\\
\midrule
Star, 16 leaves & 4 & 4 & 2 & 61 & 84 & 91\\
Cycle, 16 vertices & 2 & 17 & 12 & 50 & 62 & 76\\
Path, 16 vertices & 2 & 16 & 2 & 62 & 64 & 92\\
Complete graph $K_8$ & 10 & 10 & 7 & 0 & 41 & 41\\
Bipartite $K_{4,8}$ & $4^*$ & $6^*$ & $4^*$ & 42 & 62 & 77\\
Binary tree, 31 vertices & 16 & 16 & 13 & 76 & 6 & 51\\
Wheel, 12 vertices & 6 & 6 & 4 & 0 & 63 & 63\\
Cycle with six chords & 7 & 7 & 6 & 0 & 57 & 57\\
\midrule
Total (768 targets) & & & & 291 (37.9\%) & 439 (57.2\%) & 548 (71.4\%)\\
\bottomrule
\end{tabular*}
\end{table*}

\section{Savings from joint compilation}\label{sec:empirical}

On the star in Sec.~\ref{sec:time}, the walker returns to its initial state after four Grover steps. Even without such a return, parts of the evolution may run in parallel when only the final state is needed. We tested how often this helps on other graphs without ancillas.

\subsection{The same unitary under different schedules}

We constructed three static walks on each of eight graphs, using Grover coins, reflections about random complex directions and uniformly sampled (Haar) unitaries. For each random family we drew one set of coins per graph, sampling independently at each vertex. We compiled each of the 24 walks at $T=1,\ldots,32$, giving 768 targets.

We either repeated a one-step circuit or compiled $U^T$ directly. For each approach we arranged pairwise rotations by triangular elimination (QR)~\cite{Reck,Sameh} or in a rectangular mesh~\cite{clements}. Both repeated schedules used the tree for reflections. Both direct methods first checked whether a permutation sufficed. The smallest depth among these four schedules was our baseline for each target.

We then used Lemma~\ref{lem:blocks} to split $U^T$ into independent blocks and compiled them in parallel. Each block used a mesh unless it was a reflection with a shorter tree circuit. This \emph{component synthesis} includes the layers needed to restore the output order. On the Grover star it saves depth after just two steps (Lemma~\ref{lem:star}). The direct mesh strategy first beats repetition at four steps, when the walk returns to the identity.

\begin{figure}[tbp]
\centering
\begin{tikzpicture}[x=.225cm,y=.058cm,font=\scriptsize,line cap=round]
\foreach \z in {0,16,32,48,64}{
 \draw[black!14] (0,\z)--(32.4,\z);
 \node[anchor=east] at (0,\z) {\z};}
\draw[black!60] (0,67)--(0,0)--(32.4,0);
\foreach \z in {1,8,16,24,32}{
 \draw[black!60] (\z,0)--(\z,-1.2);
 \node[below] at (\z,-1.5) {\z};}
\node[rotate=90] at (-3.35,32) {Logical depth};
\node at (16,-11) {Steps $T$};
\definecolor{purple}{HTML}{754590}
\draw[rust,line width=.9pt] plot coordinates {(1,61) (2,59) (3,61) (4,59) (5,61) (6,59) (7,61) (8,59) (9,61) (10,59) (11,61) (12,59) (13,61) (14,59) (15,61) (16,59) (17,61) (18,59) (19,61) (20,59) (21,61) (22,59) (23,61) (24,59) (25,61) (26,59) (27,61) (28,59) (29,61) (30,59) (31,61) (32,59)};
\draw[sea,line width=.95pt] plot coordinates {(1,32) (2,33) (3,32) (4,33) (5,32) (6,33) (7,32) (8,33) (9,32) (10,33) (11,32) (12,33) (13,32) (14,33) (15,32) (16,33) (17,32) (18,33) (19,32) (20,33) (21,32) (22,33) (23,32) (24,33) (25,32) (26,33) (27,32) (28,33) (29,32) (30,33) (31,32) (32,33)};
\draw[black!75,line width=.82pt,densely dashed] plot coordinates {(1,2) (2,2) (3,3) (4,3) (5,4) (6,4) (7,4) (8,4) (9,5) (10,4) (11,5) (12,4) (13,5) (14,4) (15,5) (16,4) (17,5) (18,4) (19,5) (20,4) (21,5) (22,4) (23,5) (24,4) (25,5) (26,4) (27,5) (28,4) (29,5) (30,4) (31,5) (32,4)};
\draw[purple,line width=.92pt] plot coordinates {(1,2) (2,17) (3,18) (4,16) (5,17) (6,16) (7,18) (8,16) (9,18) (10,16) (11,18) (12,16) (13,18) (14,16) (15,18) (16,16) (17,18) (18,16) (19,18) (20,16) (21,18) (22,16) (23,18) (24,16) (25,18) (26,16) (27,18) (28,16) (29,18) (30,16) (31,18) (32,16)};
\draw[ink,line width=1.02pt] plot coordinates {(1,2) (2,4) (3,6) (4,8) (5,10) (6,12) (7,14) (8,16) (9,18) (10,20) (11,22) (12,24) (13,26) (14,28) (15,30) (16,32) (17,34) (18,36) (19,38) (20,40) (21,42) (22,44) (23,46) (24,48) (25,50) (26,52) (27,54) (28,56) (29,58) (30,60) (31,62) (32,64)};
\foreach \x/\y/\col in {10/16/purple,17/32/sea,30/59/rust}{
\draw[\col,densely dotted] (\x,0)--(\x,\y);
\fill[\col] (\x,\y) circle(1.9pt);}
\node[anchor=west,rust] at (.6,54) {Full QR};
\node[anchor=west,sea] at (.6,38) {Full mesh};
\node[anchor=west,purple] at (18.6,22) {Components};
\node[anchor=west,ink] at (18.1,51.25) {Repeat};
\node[anchor=west,black!75] at (18.7,10.5) {Bound on $U^T$};
\end{tikzpicture}
\caption{Weighted walk on a 16-cycle. Independent blocks first beat repetition at $T=10$, the full mesh at $T=17$ and full QR at $T=30$. The dashed curve bounds the depth of $U^T$ from below at $\eps=0.01$. See the \walkcode{figure6.py}{plot data script} and Appendix~\ref{app:reproduce}.}
\label{fig:cycle}
\end{figure}
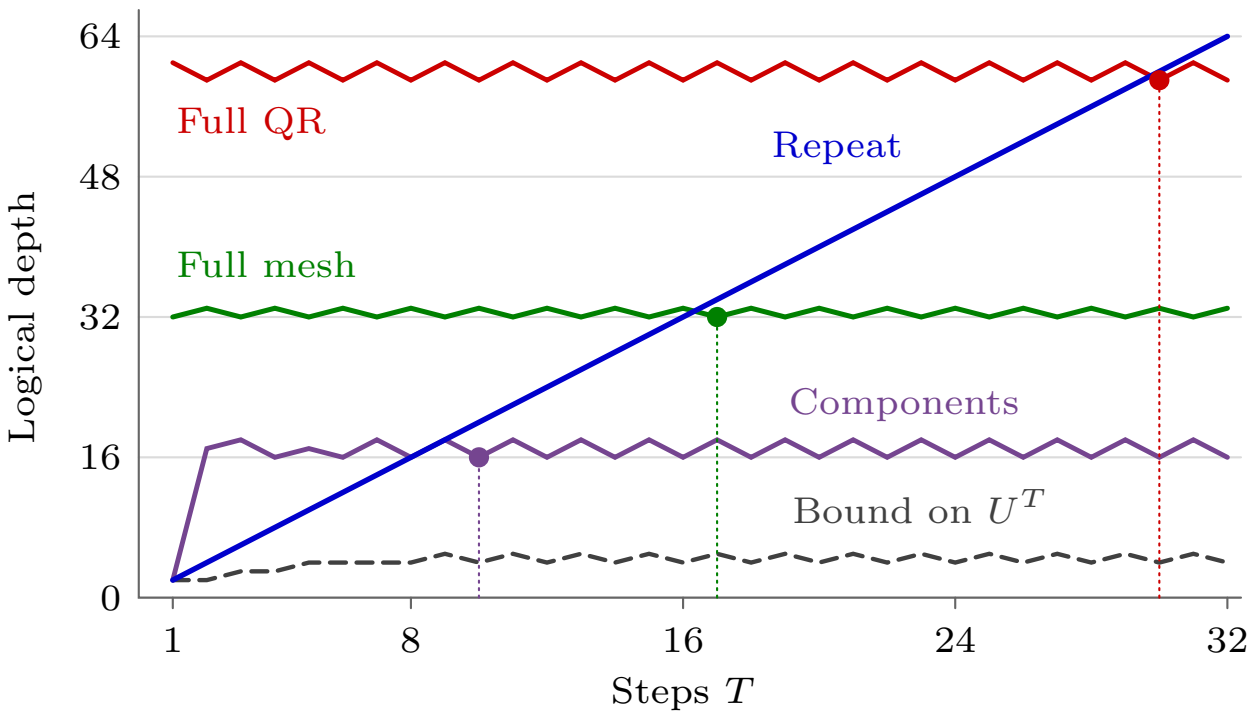

The weighted 16-cycle in Fig.~\ref{fig:cycle} shows how the graph alone can make a split possible. Color the vertices alternately black and white. Whatever the weights at each vertex, every step switches colors, so amplitudes starting on opposite colors never mix. After an even number of steps each group returns to its own color. After an odd number the groups exchange outputs.

At $T=10$ the two 16-port blocks run in parallel in 16 layers. Repetition takes 20 layers and a mesh for the entire matrix takes 33. At $T=17$, when the full mesh first beats repetition, the block circuit takes 18 layers and repetition takes 34.

The direct mesh strategy beat its repeated counterpart on 603 of 768 targets ($78.5\%$). Adding component synthesis improved on the best of all four schedules on 291 targets ($37.9\%$). The median saving among these improvements was $47.5\%$. All five bipartite graphs benefited, with savings across all three coin families. On the other three graphs, direct compilation still often beat repetition, but splitting the matrix gave no further savings.

\subsection{Comparison with the lower bounds}

A shorter circuit for a single step could make repetition more competitive. To account for this possibility, we compare with a lower bound that applies to \emph{every} exact stepwise circuit, even with unlimited ancillas. We evaluate the light-cone bound of Lemma~\ref{lem:row} at error $0.01$ to limit sensitivity to tiny matrix entries. Since an exact step meets this tolerance, repeating it $T$ times requires at least $T L_{0.01}(U)$ layers.

For the weighted cycle at $T=10$, this gives $10\times2=20$ layers. The block circuit takes only 16. Applying the same test to $U^{10}$ as a whole gives a lower bound of just four layers (Fig.~\ref{fig:cycle}).

Adding component synthesis raised the number of targets below the stepwise bound from 439 ($57.2\%$) to 548 ($71.4\%$). Of the 109 additional cases, 102 came from graphs other than the star. The largest gain was on the binary tree, from 6 to 51 of 96 targets (Table~\ref{tab:crossings}).

These are numerical comparisons based on floating-point checks of the circuits and bounds (Appendix~\ref{app:numerics}). The 768 targets share just 24 coin assignments, so the percentages describe this benchmark alone.

To assess how close the circuits come to optimal depth, we also compared them with the bound on $U^T$ itself. For $L_{0.01}(U^T)>0$, the median ratio of the best depth to this bound was $2.0$ at one step and $6.5$ at step 32 (Table~\ref{tab:ratios}). The gap could reflect a weak bound, a suboptimal circuit or both. Yet the cycle already shows where to look for savings. At $T=10$ the one-step circuit is optimal, so the four layers saved by the block circuit come entirely from the freedom to skip intermediate states.

\begin{table*}[t]
\caption{Open gaps in worst-case depth, using the notation of Table~\ref{tab:results}. The first row fixes the graph, $W\ge n$ and $0<\eps\le1/4$. The other rows concern exact evolution at a prescribed $T\ge1$ over graphs with at most $M$ edges and maximum degree at most $\Delta$, where $M\ge8$, $3\le\Delta\le M$ and $f=\min\{T\log\Delta,\log M\}$. The final row assumes a common budget $W\ge2M$ and $\log M/\log\Delta<T<M/\Delta$.}
\label{tab:open}
\centering\small\setlength{\tabcolsep}{3pt}
\begin{tabular*}{\textwidth}{@{\extracolsep{\fill}}lllll@{}}
\toprule
Regime & Lower bound $\Omega(\cdot)$ & Source & Constructive upper bound $\mathcal{O}(\cdot)$ & Source\\
\midrule
One step, all unitaries & $s_\Delta+S_2/(W\log(n+1))$ & App.~\ref{app:localnet} & $s_\Delta+S_2/W$ & Thm.~\ref{thm:spaceHi}\\
Static reflections, $A=0$ & $f$ & Thm.~\ref{thm:time} & $\min\{T\log\Delta,M\}$ & App.~\ref{app:sweep}\\
Static unitaries, $A=0$ & $\max\{\Delta,f\}$ & Thm.~\ref{thm:time}, Lem.~\ref{lem:powers} & $\min\{T\Delta,M\}$ & Thm.~\ref{thm:programHi}\\
Programmable unitaries & $\log M+MT\Delta/W$ & App.~\ref{app:midlower} & $\min\{T\log\Delta+MT\Delta/W,\log M+M^2/W\}$ & App.~\ref{app:midupper}\\
\bottomrule
\end{tabular*}
\end{table*}

\section{Discussion}\label{sec:discussion}

In a coined quantum walk, each vertex mixes amplitudes among its outgoing directions. Dubovitskii \textit{et al.}~\cite{Dub} showed how to run all these coins in parallel on arbitrary graphs using one qubit per directed edge. Their implementation of a phase change within each Grover coin makes the step depth linear in the maximum degree~$\Delta$.

Adapting known unary preparation and reflection circuits~\cite{Johri,Tudor}, we implement the complete step in logarithmic depth without ancillas. The controls can also be retained at logarithmic depth~\cite{Silva}. Our lower bound establishes that no implementation can improve the scaling. More generally, each vertex can reflect about a different weighted superposition. Let $r$ be the largest number of nonzero weights at any vertex. For $r\ge3$, our exact circuit needs at most $2\lceil\log_2 r\rceil$ layers, within a factor of two of the best depth achievable with unlimited ancillas (Theorems~\ref{thm:stepHi} and~\ref{thm:step}).

For an exact step, even the smallest nonzero weight counts. If we allow a fixed small error, we can implement the Grover step in constant depth without ancillas. This extends to weights bounded by a constant multiple of the uniform weight at each vertex. More concentrated weights can still force logarithmic depth (Theorems~\ref{thm:biasHi} and~\ref{cor:bias}).

For arbitrary unitary coins, our matching bounds give the optimal worst-case depth of one exact step on every graph and for every ancilla budget $A$ (Theorems~\ref{thm:spaceHi} and~\ref{thm:space})
\[
 D_A^{\rm worst}(0)=\Theta\!\left(\log_2(\Delta+1)+
 \frac{\sum_v d_v^2}{2|E|+A}\right).
\]
A vertex of degree $d_v$ can contribute $d_v^2$ independent parameters. Our circuit temporarily borrows data qubits from other vertices to implement more parameters in parallel. Once the number of parameters per qubit falls below the logarithmic term, the time needed to spread information across a vertex limits further gains.

If only the final transformation matters, we can compile $T$ steps together. With sufficient workspace, the optimal worst-case depth grows as $T\log\Delta$ until it reaches order $\log M$, where $M$ and $\Delta$ bound the edge count and maximum degree. Even fixed weighted reflections can force this scaling (Theorems~\ref{thm:timeHi} and~\ref{thm:time}). For entangled walkers, we can compile each walk separately between interactions~\cite{rohde,childsMulti} (Appendix~\ref{app:interactions}).

An open question is whether reusing the same coins can reduce the worst-case depth without ancillas (Table~\ref{tab:open}). On graphs with at most $M$ edges and maximum degree at most $\Delta$, independently programmable coins can force depth $\Theta(\min\{T\Delta,M\})$ by introducing new parameters at every step. For $U^T$ this argument breaks down. Can a fixed choice of coins still force the same growth with $T$, or can a circuit exploit the repeated structure?

A related challenge for compilers is to recognize when a particular walk admits a shortcut. On a bipartite graph, the two vertex classes reveal independent blocks before we compute a single entry of $U^T$. Finding comparable criteria for other graphs and coins could extend joint compilation to walks for which forming the full matrix is prohibitively expensive.

\begin{acknowledgments}
This work has been supported by the LMU Sustainability Fund (EfOiE), the BMFTR through QuCUN, QuaRDS, Q-NextGrid and IgnisQNC, and the Bavarian StMWi through 6GQT. The authors bear sole responsibility for the contents of this article.
\end{acknowledgments}

\subsection*{DATA AVAILABILITY}
The \href{https://github.com/jonas-stein/Coined-Quantum-Walks}{Coined-Quantum-Walks repository} contains the Lean proofs, circuit generators, input graphs and numerical results. Appendices~\ref{app:numerics} and~\ref{app:proofs} describe how to reproduce the experiments and which claims are formally verified.

\subsection*{USE OF ARTIFICIAL INTELLIGENCE}
ChatGPT (OpenAI, Codex, GPT-6) assisted with the literature review, identified a reversibility issue, proposed constructions and proof arguments, drafted text and figures, and generated and ran numerical tests and Lean proofs.

\begingroup
\linespread{0.925}\selectfont

\endgroup
\onecolumngrid
\vspace{1.3\baselineskip}
\twocolumngrid
\linespread{1}\selectfont
\appendix
\section{Light cones and local circuits}\label{app:exact}

\subsection{Lower bound from the backward light cone}\label{app:cone}

Trace one output wire backwards through the gates. The input wires reached this way form its \emph{backward light cone}. Each layer can at most double their number. An output that needs eight input wires therefore requires at least three layers, even with unlimited ancillas.

Row $j$ of $B$ gives the contribution of each input to output $j$. To allow for error, we count how many entries capture almost all of the row. Start with label $j$, since the wire belongs to its own cone. Add labels in decreasing order of $|B_{ji}|$ until the sum of squared magnitudes reaches $1-4\eps^2$. Call the count $k_j(B,\eps)$. Testing both the walk and its inverse gives
\begin{align}
 k_* &=\max_{H\in\{B,B^\dagger\}}\max_j k_j(H,\eps),\nonumber\\
 L_\eps(B)&=\left\lceil\log_2\min\{n-1,k_*\}\right\rceil .
 \label{eq:cone}
\end{align}

\begin{lemma}[Fixed-label light cone]\label{lem:row}\,\cert{cone}
For every $n$-mode unitary, $n\ge2$, any $A$ and $0\le\eps\le1/4$, we have $D_A(B,\eps)\ge L_\eps(B)$.
\end{lemma}
\begin{proof}
The cone of output $j$ includes wire $j$ and contains at most $2^D$ input wires~\cite{fang}. Let $F$ be the arc labels among them. If fewer than two labels lie outside $F$, then $D\ge\lceil\log_2(n-1)\rceil$. Otherwise, for any unit input supported outside $F$, every qubit in the cone starts in $\ket{0}$. We call this all-zero state the vacuum. The probability of measuring $1$ on wire $j$ is therefore the same for all these inputs.

With at least two labels outside $F$, we can choose a superposition on them whose ideal amplitude at $j$ vanishes. By Eq.~\eqref{eq:error} the square root of the common probability is at most $\eps$. Applying the same error bound to the input that maximizes the ideal amplitude gives
\begin{equation}
 \left(\sum_{i\notin F}|B_{ji}|^2\right)^{1/2}\le2\eps .
 \label{eq:mass}
\end{equation}
Thus $k_j(B,\eps)\le|F|$ and $D\ge\lceil\log_2 k_j(B,\eps)\rceil$. Apply the same argument to the inverse circuit, since $V^\dagger J-JB^\dagger=-V^\dagger(VJ-JB)B^\dagger$.
\end{proof}

The test uses the final matrix, so cancellations across steps count. It need not be tight. For example, it gives one layer for a three-cycle of wire labels, whereas disjoint SWAPs require two layers for this permutation.

\subsection{Local gates and notation}
The balanced reflection tree combines established unary preparation and reflection techniques \cite{Johri,Tudor}. We spell out the schedule because it also supplies the local rotations in our approximation. A two-mode gate acts by a specified $2\times2$ unitary in the ordered basis $\ket{10},\ket{01}$ of the two relevant qubits and fixes $\ket{00},\ket{11}$. A single-mode phase fixes $\ket0$. These gates preserve excitation number. Related optical schemes implement Grover inversion \cite{Tabia}.

In the local proofs $d$ counts ports and $s$ denotes the complex axis. The concentration is $\kappa(s)=d\max_i|s_i|^2$.
\subsection{The balanced reflection tree}\label{sec:tree}
We prove Theorem~\ref{thm:stepHi} and then apply Lemma~\ref{lem:row} to obtain Theorem~\ref{thm:step}.
Fix a row of $d\ge2$ ports and divide it into halves whose sizes differ by at most one. Inside each half reduce the \emph{specified vector} $s$ to one representative. In a layer, pair the current representatives and apply
\begin{equation}
 G(x,y)=\frac{1}{\sqrt{|x|^2+|y|^2}}
 \begin{pmatrix}x^*&y^*\\-y&x\end{pmatrix}
 \label{eq:rot}
\end{equation}
to pairs of target entries $(x,y)$. For two zeros use the identity. Each pair leaves its norm on the first wire. An unpaired representative survives the layer unchanged. These parameters are fixed in advance. The unitary acts on the entire incoming state.

Let $T$ denote both reductions and let $z=Ts$ on its two surviving modes, retaining the complex entry of an unpaired singleton. Apply $2zz^\dagger-\id_2$ on the survivors and phase $-1$ on every other mode, all in one layer. Reverse $T$. Since $T^\dagger(2\proj{Ts}-\id)T=R_s$, the circuit treats every direction orthogonal to $s$ correctly. It also fixes the vacuum. This is the circuit in Fig.~\ref{fig:exact}(b) after combining the two rotations next to the phase gates. In the three-port example, first combine $q_2,q_3$ at angle $\pi/4$, then $q_1,q_2$ at $\arctan\sqrt2$. More generally, for real positive branch weights $a,b$, Eq.~\eqref{eq:rot} takes $(\sqrt a,\sqrt b)$ to $(\sqrt{a+b},0)$ at angle $\arctan\sqrt{b/a}$. Complex phases are included in Eq.~\eqref{eq:rot}.
There are $d-2$ pair reductions. The larger half contains $\lceil d/2\rceil$ entries, so the reductions take $\lceil\log_2 d\rceil-1$ layers. The full schedule has $2d-3$ two-mode gates, $d-2$ single-mode phases, and depth
\begin{equation}
 2\lceil\log_2 d\rceil-1.
 \label{eq:exact}
\end{equation}
For one port the reflection is the identity. Since $\sum_v d_v=2m$, the total number of gates, including the $m$ swaps, is at most $7m$. In parallel across vertices the exact step has depth at most $2\lceil\log_2\Delta\rceil$ for $\Delta\ge2$, including the shift. A graph of disjoint edges requires just the shift.

\paragraph{Zero weights.}
Restrict the reductions above to the $r_v$ nonzero coordinates and perform them on those physical wires, with no relabeling of the input. The original matrix is the direct sum of the supported reflection and $-I$ on the complement. All phases on the complement run in the middle layer. If $r_v=1$, this is just a diagonal sign pattern. For $r_v\ge2$ the local depth is $2\lceil\log_2 r_v\rceil-1$ and the number of two-mode gates is $2r_v-3$. The count of single-mode phases is $d_v-2$, including the inactive coordinates. The total step still uses at most $7m$ gates. For an arbitrary permutation, any supported row has at least $r_v-1$ off-diagonal entries before routing, so Lemma~\ref{lem:row} gives $D\ge\lceil\log_2(r_v-1)\rceil$ for $r_v\ge2$. 
\paragraph{Lower bound for edge reversal.}
For $r\ge3$, pick a supported port $j$ of a vertex attaining $r$ with $p_{vj}\ne1/2$, which exists since the weights sum to one. All $r$ supported entries in that row are nonzero. After reversal its physical output label is distinct from these $r$ inputs. Hence $k_*\ge r+1$ at zero error, and $n-1\ge 2r-1\ge r+1$. Applying Lemma~\ref{lem:row} proves the lower bound. For $r=1,2$ reversal moves a basis input to other vertices, excluding depth zero. The extra input label used in Eq.~\eqref{eq:reflectionstep} is forced by reversal to a different vertex.

\subsection{What can be prescribed independently?}
One extra parallel phase layer implements $e^{i\gamma_v}R_{s_v}$, with a different phase at each vertex. This permits any one prescribed column. For a target unit vector $z$ and input port $j$, let $\gamma=\arg z_j$ (zero if $z_j=0$) and set
\begin{equation}
 s=\frac{e_j+e^{-i\gamma}z}{\sqrt{2+2|z_j|}}.
\end{equation}
Direct substitution gives $e^{i\gamma}R_s e_j=z$. The other columns are fixed by the same reflection. This choice has $|s_j|^2=(1+|z_j|)/2$, hence requires $\kappa\ge d/2$. The degree-independent guarantee at fixed accuracy and bounded bias does not automatically extend to arbitrary prescribed columns. A phased reflection has at most $2d-1$ real parameters, whereas $U(d)$ has $d^2$. Thus an arbitrary unitary coin is a broader class than the biased reflections considered here.

This distinction is essential for reversibility. Mapping every orthogonal input port to the same target vector would require orthogonal records elsewhere. Discarding these records eliminates coherence. Here the direction information remains in the port amplitudes throughout the step.
\subsection{An exact lower bound from both sides of the circuit}
Theorem~\ref{thm:step} allows arbitrary elementary gates. With an additional restriction the same tree attains the exact optimum for an isolated full-support coin of power-of-two degree. A gate preserves the vacuum if it maps its local all-zero state to itself up to a phase. This allows intermediate states with more than one excitation. Recall that the backward light cone of an output wire contains the input wires connected to it through the layers of the circuit. Its size after $\ell$ layers is at most $2^\ell$. We include the wire itself at each layer regardless of the gate matrix.

\begin{prop}[Fixed ports]\label{prop:exact}\,\cert{mid}
Suppose every entry of $s$ is nonzero. Any exact circuit of vacuum-preserving gates implementing $R_s$ on $d$ fixed ports with clean ancillas satisfies
\begin{equation}
 D\ge\min\left\{j\in\mathbb N_0 :
 2^{\lfloor j/2\rfloor}+2^{\lceil j/2\rceil}\ge d+1\right\} .
 \label{eq:mid}
\end{equation}
For $d=2^h$, $h\ge1$, the optimal depth is $2h-1$. For the full walk with such a row of degree $2^h$, the same gate model requires at least $2h-2$ layers.
\end{prop}
\begin{proof}
Write the local circuit as $BA$ and cut it after $k=\lfloor D/2\rfloor$ layers. Identify a port state with its embedding including the clean workspace. For each basis state,
\begin{equation}
 A\ket j+B^\dagger\ket j=2s_j^* B^\dagger\ket s .
 \label{eq:middle}
\end{equation}
The right-hand vector apart from the scalar is orthogonal to the vacuum. Choose a computational string in its support and a midpoint wire $q$ equal to one on this string. Every $j$ contributes to that string through at least one of $A$ and $B^\dagger$. If $j$ were outside the backward cone of $q$ in either circuit, that circuit alone could not excite $q$ on input $\ket j$, since it cannot do so on vacuum. Thus the union of the two cones covers the $d$ input ports. Both contain the physical wire $q$, giving Eq.~\eqref{eq:mid}. For $j=2h-2$ the sum is $2^h$, which is too small when $d=2^h$. Equation~\eqref{eq:exact} supplies the matching circuit.

For the step, replace $B^\dagger$ on the left and right of Eq.~\eqref{eq:middle} by $B^\dagger S$, with $S$ extended by the identity on ancillas. The permutation only renames the corresponding input set of the second cone. The two sets need no longer intersect. Allowing disjoint cones replaces $d+1$ by $d$ in Eq.~\eqref{eq:mid}, giving the stated step bound.
\end{proof}
The fixed-port assumption matters. A free permutation between the input and output descriptions can invalidate the intersection argument. Likewise, a decomposition into native gates that excite the vacuum need not obey Proposition~\ref{prop:exact}. Lemma~\ref{lem:row} has no such restriction.
\subsection{An explicit sweep for arbitrary matrices}\label{app:sweep}

We use the triangular decomposition of Reck \textit{et al.}~\cite{Reck} with the parallel Givens rotations of Sameh and Kuck~\cite{Sameh}. Left-multiply a $d\times d$ unitary by plane rotations until it is upper triangular. Index rows and columns from zero. For $r>c$ use Eq.~\eqref{eq:rot} on rows $r-1,r$ to zero entry $(r,c)$ in round
\begin{equation}
 t(r,c)=2c+d-r .
\end{equation}
Equal times imply that the two row indices $r$ differ by at least two for distinct rotations. Each column clears from bottom to top. For $c'<c$ the entries of column $c'$ on both rows have been cleared by earlier rounds, since $t(r-1,c')<t(r,c)$. A later rotation in an earlier column cannot touch an already cleared entry of a later column because both possible row pairs through that entry are scheduled earlier. Rotations farther to the right mix only zeros in the cleared columns.

An upper triangular unitary is diagonal. Reverse the rotations after applying the diagonal phases. For $d\ge2$ the triangular array uses $2d-3$ rotation layers, compared with $d$ for the rectangular mesh~\cite{clements}. A single layer covers all diagonal phases, giving in particular the conservative bound $2d-1$ for every $d\ge1$. The physical two-mode gates fix the vacuum. This same sweep implements any complete evolution on $2m$ modes in at most $4m-1$ layers. For completeness, the rectangular mesh of Clements \textit{et al.}~\cite{clements} also yields budgets of $\Delta+2$ layers per step and $2m+1$ for the full product in Eq.~\eqref{eq:explicit}, including a diagonal phase layer. For reflections, separate steps cost at most $T\max\{1,2\lceil\log_2\Delta\rceil\}$ layers by Theorem~\ref{thm:stepHi}.

\subsection{General coins at positive error}\label{app:localnet}

Let $0<\eps\le1/4$. For a fixed graph, shift and data embedding, suppose that depth $D$ suffices for all coins with error $\eps$ on $W$ wires. We give the covering argument~\cite{knill} behind the bound
\begin{equation}
 S_2\log\frac1{3\eps}
 \le 34 WD\log\left(1+\frac{4WD}{\eps}\right).
 \label{eq:net}
\end{equation}

The real space of block-Hermitian matrices has dimension $S_2$. In its operator-norm unit ball choose a maximal packing with distances strictly larger than $3\eps$. The $3\eps$-balls around the packing cover the unit ball, so volume gives at least $(3\eps)^{-S_2}$ points. Each Hermitian contraction $H$ lifts to the block unitary $H+i\sqrt{I-H^2}$. Taking the Hermitian part is contractive. Thus these unitaries, and their products with the shift, remain separated.

We may assume $D\ge1$ since the target family has diameter two. Serialize and pad each circuit to $N=WD$ elementary slots. There are at most $W^2$ placements per slot, encoding a single-site choice by a repeated index. In the operator-norm unit ball of a space of real dimension at most 32, the unitaries have a $\delta$-net of unitaries of size at most $(1+2/\delta)^{32}$ by the disjoint-ball argument. Take $\delta=\eps/(2N)$. Telescoping costs at most $\eps/2$ in addition to the original error. A net circuit therefore covers at most one packed target, even on the code. Since $W\le1+4N/\eps$, taking logarithms proves Eq.~\eqref{eq:net}. On a star, $S_2=\Delta^2+\Delta$ and $W=2\Delta$ at $A=0$, giving the stated lower bound by considering $D\le \mathcal{O}(\Delta)$.

For any fixed $c>0$, put $X=WD$ and assume $0<\eps\le\min\{1/4,n^{-c}\}$. If $X\ge S_2$, the desired parameter term follows. Otherwise $X<S_2\le n^2$, and
\begin{align}
 \log(1+4X/\eps)&\le \log 5+2\log n+\log(1/\eps)\nonumber\\
 &\le \log 5+(1+2/c)\log(1/\eps).
\end{align}
Since $\log(1/(3\eps))\ge (1-\log_2(3)/2)\log(1/\eps)$, Eq.~\eqref{eq:net} gives $S_2=\mathcal{O}_c(WD)$. A concentrated reflection supplies the logarithmic lower bound in the worst case on a graph with reversal. Taking the maximum of the two lower bounds and using the exact synthesis upper bound proves the claimed matching order. The two witnesses need not coincide. At fixed error, the same split at $X=S_2$ gives $S_2=\mathcal{O}(WD\log(n+1))$. This gives the first row of Table~\ref{tab:open} together with the hard reflection.

For completeness a fixed static walk family also retains a parameter obstruction at any prescribed $T\ge1$. Orient every edge. If $a_v$ counts outgoing edges of this orientation, some orientation obeys $\sum_v a_v^2\ge S_2/4$, by considering a random orientation and using convexity. At each vertex apply an arbitrary $\lceil T/2\rceil$th unitary root of a target block on its selected ports and the identity on the others. Reversal exchanges the selected and unselected sets. Starting on the selected set, the final matrix contains the target blocks up to reversal. Thus the same packing proves Eq.~\eqref{eq:net} with 136 in place of 34. In the exact model the field argument of Appendix~\ref{app:space} gives $S_2\le32WD$ for a suitable static family.

\subsection{Two exact steps on a star}\label{app:star}

For Lemma~\ref{lem:star}, identify the center and leaf registers with the two sets of arcs in Eq.~\eqref{eq:star}. On the walk space a single step and its square are
\[
 U=\begin{pmatrix}0&I\\ C&0\end{pmatrix},
 \qquad U^2=\begin{pmatrix}C&0\\0&C\end{pmatrix}.
\]
The two registers share one excitation. On each component of the superposition the occupied register undergoes $C$ while the other circuit fixes its vacuum. The two circuits of Eq.~\eqref{eq:exact} thus implement $U^2$ in $2\lceil\log_2 d\rceil-1$ layers without ancillas.

Suppose a stepwise circuit factors as $V_2V_1$ with $V_1J=JU$ and $V_2V_1J=JU^2$ for the encoding $J$ of Sec.~\ref{sec:model}. Then $V_2JU=JU^2$, hence $V_2J=JU$. Both segments satisfy Theorem~\ref{thm:step} with $r=d$. The resulting lower bound exceeds the joint upper bound by one layer when $d$ is not a power of two and by three when it is. This compares two bounds and leaves room for further savings in the joint circuit.

\section{Exact depth at fixed workspace}\label{app:space}

We prove Theorems~\ref{thm:spaceHi} and~\ref{thm:space} for any partition of $n>0$ modes into vertex blocks and any permutation of the modes. We abbreviate $1+\lceil\log_2(x+1)\rceil$ as $s(x)$, and write $S_2=\sum_v d_v^2$. The argument has two parts. A single set of coins must remain hard when the compiler changes its workspace. Conversely, the upper bound must fit the specified $W$ wires even if every wire carries input data.

\subsection{One hard instance for all budgets}

For each nonempty vertex block choose a skew-Hermitian $d_v\times d_v$ matrix $H_v$. Choose the imaginary parts on the diagonal and the real and imaginary parts above the diagonal to give, across all blocks, $S_2$ real numbers algebraically independent over $\mathbb Q(i)$. Take
\begin{equation}
 C_v=(I+H_v)(I-H_v)^{-1},\qquad
 H_v=I-2(C_v+I)^{-1}.
\end{equation}
The inverses exist by skew-Hermiticity and the Cayley transform is unitary. Both entries of each off-diagonal pair of $H_v$ are available, so sums and differences recover the real parameters over $\mathbb Q(i)$. The field generated by the entries of all the $C_v$ has transcendence degree $S_2$. In particular none of the $S_2$ entries can vanish.

We adapt the transcendence-degree argument of Jia and Wolf~\cite{JiaWolf} to the encoded coin blocks. Every computational-basis matrix entry is a polynomial in the elementary gate entries. A two-qubit gate contributes at most 16 generators and a single-qubit gate at most four, for a total of at most $8W$ per layer. Reading the one-excitation submatrix with clean wires and undoing the output permutation retrieves all coin entries. Thus
\begin{equation}
 D\ge \frac{S_2}{8W}. \label{eq:ws-field}
\end{equation}
Changing the data embedding or the permutation only changes which entries we read. This argument imposes no condition on intermediate states.

A row from a largest block has $\Delta$ nonzero entries. Its backward cone contains at most $2^D$ input labels. If it misses two or more labels, every superposition on the missed labels has the same output occupation probability at that port. Some unit vector there annihilates the row, so exactness forces every missed entry to vanish. Consequently $D\ge\lceil\log_2(\Delta-1)\rceil$ for $\Delta\ge2$, even when the block occupies the whole input. Since $S_2>0$ implies $D\ge1$, we have $s(\Delta)\le D+2\le 3D$. Together with Eq.~\eqref{eq:ws-field}, this gives $D\ge R(W)/11$. The field argument uses exact equality and gives no such parameter bound at fixed positive error.

\paragraph{A sufficient condition for a prescribed family.}
In fact the argument only needs that every finite set of complex numbers generating a field over $\mathbb Q$ that contains all coin entries has at least $S_2$ elements. This condition also forces all entries to be nonzero, since omitting a zero never changes the field. The algebraically independent choices above satisfy the condition. Density alone is insufficient, as witnessed by the uniform reflection for $d>2$.

\paragraph{Exact hardness near the identity.}
For each $\eps>0$ the independent parameters can be chosen arbitrarily close to zero. For example, divide each parameter by a sufficiently large positive integer, which preserves algebraic independence. The Cayley map is continuous at zero and takes it to $I$, so every $C_v$ can satisfy $\|C_v-I\|_{\rm op}\le\eps$ simultaneously. The field count and the cone argument are unchanged. By Eq.~\eqref{eq:maximum} and unitary invariance, the shift alone is within $\eps$ of the step. The formal proof uses entrywise radii $\eps/(d_v+1)^2$ to obtain this operator bound.

\subsection{A lower bound for all powers of one assignment}\label{app:persistent}

Fix the graph and its reversal $S$. We prove Lemma~\ref{lem:powers} using the same jointly algebraically independent entries as for one step. Orient each edge out of its endpoint of larger degree, breaking ties by one total order. Let $a_v$ count arcs selected this way at $v$ and $Q=\sum_v a_v^2$. A largest-degree vertex that wins the ties has $a_v=\Delta$. Furthermore
\begin{align}
 \sum_v d_v a_v
   &=\sum_{\{u,v\}\in E}\max\{d_u,d_v\}\ge S_2/2,\nonumber\\
 Q&\ge S_2/4
\end{align}
by Cauchy--Schwarz.

Regard the entries of the coins as independent complex variables. The entries of the $T$th power of $S\bigoplus_v C_v$ are polynomials in them. Select columns on the oriented arcs. For each vertex choose the rows from its own selected ports when $T$ is even and their reversals when $T$ is odd. Keep the $a_v^2$ entries between the chosen ports at that vertex. We claim the $Q$ resulting polynomials are algebraically independent.

To see this, specialize each coin to $X_v\oplus I$ on selected and unselected ports, respectively. Reversal exchanges the two sets. After $T$ steps the chosen entries are precisely those of $X_v^{\,k}$ for $k=\lceil T/2\rceil$, up to the known ordering. The polynomial map $(X_v)_v\mapsto(X_v^k)_v$ on complex matrices has derivative $kI$ at the tuple of identities. Its image therefore contains an open set. A polynomial relation among the original $Q$ entries would vanish on this open set after specialization and hence be the zero polynomial. This specialization tests a polynomial identity only. It places no restriction on the actual coins.

Evaluating at the independent Cayley entries preserves independence over $\mathbb Q(i)$. For every integer $T\ge1$ this gives $D\ge Q/(8W)$, and the largest selected block contains a row with at least $\Delta$ nonzero entries. Thus $D\ge S_2/(32W)$ and $s(\Delta)\le3D$, proving $D\ge R(W)/35$. The input assignment is the same at every time. The argument relies on exactness and on edge reversal.

\subsection{From one unitary to a graph}

Our starting point is a local synthesis bound. On $q$ designated modes an arbitrary unitary can be realized exactly in depth $\mathcal{O}(s(q))$ with $\mathcal{O}(q+q^2/s(q))$ total wires, returning the scratch to zero and fixing the vacuum. We give two derivations below. Vacuum preservation is a condition on the complete local circuit.

Write $R=R(W)$. For a $q$-port vertex with $q>0$ we first show how to achieve depth $\mathcal{O}(R)$ on at most
\begin{equation}
 u(q)=Kq+\left\lfloor \frac{q^2}{64R}\right\rfloor
 \label{eq:ws-demand}
\end{equation}
wires for a universal integer $K$. A sweep of adjacent row rotations suffices for $q\le R$. For larger $q$, pad the matrix by the identity to $h b$ modes with $h=\lceil q/b\rceil$. Use a unitary on two blocks of $b$ rows to eliminate one block in the current column of blocks. Indeed the $2b\times b$ stack has column space of dimension at most $b$ and can be rotated into its top $b$ rows. After clearing a column, normalize its diagonal block by a $b$-mode unitary. Unitarity makes the corresponding row zero elsewhere. Continue on the remaining blocks and invert the resulting circuit. There are at most $h^2$ operations, each on at most $2b$ modes. They can reuse the same scratch because each operation fixes the vacuum and returns that scratch clean.

Put $f(b)=b^2/s(b)$. The cost is at most $C h^2s(b)$ layers on $2q+C[b+f(b)]$ wires for an absolute integer $C\ge1$. Choose the largest $b\le q$ satisfying $C f(b)\le q^2/(64R)$. If none exists, $q>R$ and $q^2<64C f(1)R$ imply $q<64C f(1)$, so a direct sweep suffices. If $b<q$, maximality and $f(b+1)\le4f(b)$ give $f(b)>q^2/(256CR)$. Thus $h^2s(b)\le 4q^2/f(b)=\mathcal{O}(R)$. For $b=q$ the depth follows from $s(q)\le R$. Taking $K\ge 2+C$ gives the integer bound in Eq.~\eqref{eq:ws-demand}.

The sum of the demands is at most $(K+1)W$, since $S_2/R\le W$ by Eq.~\eqref{eq:rate}. If $u(q)>W/16$, then $Kq>3W/64$ because $q^2\le S_2$. Such blocks have $q=\mathcal{O}(q^2/W)=\mathcal{O}(R)$ and can all run direct sweeps in parallel. Greedily group the remaining vertices into batches of demand at most $W/8$. Every closed batch except possibly the last has demand above $W/16$. The number of batches is bounded independently of the graph.

For a batch using $a$ data wires, group the idle data into disjoint triples. On each triple apply
\begin{align}
 x'&=x\oplus z,\qquad y'=y\oplus z,\nonumber\\
 z'&=z\oplus(x'y').
\end{align}
Two controlled-NOT gates and a Toffoli realize this permutation in bounded depth. The last bit vanishes on all four allowed inputs. The first two bits may now both be one and are left untouched. With the clean ancillas this supplies
\begin{equation}
 A+\lfloor(n-a)/3\rfloor\ \ge\ \lfloor(W-a)/3\rfloor
\end{equation}
clean bits, enough for the scratch demand since $a\le W/8$. On a branch with the excitation in the idle data, every active circuit fixes its local vacuum. On all other branches the active circuits implement the required coins. Restoring the triples after each batch thus works on the full superposition. Finally, any shift costs at most two SWAP layers, since each cycle indexed modulo its length factors into the two involutions $j\mapsto-j$ and $j\mapsto 1-j$. This proves the claimed upper bound.

\paragraph{Independent blocks.}\phantomsection\label{app:blocks}
For Lemma~\ref{lem:blocks}, let $I$ and $J$ be the inputs and outputs in a connected component. The $|I|$ columns supported on $J$ are orthonormal, giving $|I|\le |J|$. The corresponding rows give the reverse inequality. Order each pair of sets and implement the square unitary $B_{J,I}$ on the input wires $I$. Treating the components as vertex blocks in the construction above replaces $\Delta$ by $\max_i b_i$ and $S_2$ by $\sum_i b_i^2$. A final permutation sends the ordered wires of each $I$ to those of $J$ in at most two SWAP layers. This gives Eq.~\eqref{eq:split} with the output labels restored.

\paragraph{The integer budget.}
For the trees of Fig.~\ref{fig:degree}, summing the squared degrees yields $S_2^{(a)}=5\Delta^2-7\Delta+4$ and $S_2^{(b)}=\Delta^3+\Delta(\Delta-2)+2$.
For an integer budget, put $s=s(\Delta)$. The condition $R(W)\le2s$ is equivalent to
\begin{equation}
 A\ge A_*=\max\{0,\lfloor S_2/(s+1)\rfloor+1-n\}.
 \label{eq:proxy}
\end{equation}
At $\Delta=64$ both trees have $8066$ data wires. The two values of $A_*$ are zero and $21503$. These are exact cutoffs for $R(W)$, which predicts circuit depth only up to constant factors.

Writing $s=s(\Delta)$, $R(W)\le2s$ holds exactly when $S_2<(s+1)W$. Solving over $W=n+A$ gives Eq.~\eqref{eq:proxy}. At this budget Theorem~\ref{thm:spaceHi} guarantees depth at most $2Ls$ for its universal upper constant $L$. Conversely, if $cs$ layers suffice for every assignment, Eq.~\eqref{eq:ws-field} implies $8(n+A)cs\ge S_2$. These bounds explain why subtracting $n$ from an asymptotic expression for total wires does not give a sharp extra-qubit threshold.

\subsection{A short proof of the local synthesis bound}

A direct derivation uses the binary synthesis theorem of Yuan, Zi, and Zhang~\cite{yuan}. Encode the vacuum and the $q$ positions as the integers $0,\ldots,q$ on $\ell=\lceil\log_2(q+1)\rceil$ bits. To compute the index, build the binary tree of subtree parities on the data, with a zero leaf at index zero and padding to $2^\ell$ leaves. At each level the parity of all right-child flags is one bit of the index. The parity reductions for different levels use disjoint flags and can run together. Copy out the bits and reverse the reductions and tree.

To clear the input, decode the index by a tree of prefix tests. First distribute bit $j$ to the prefixes at its level by a controlled-NOT tree. All these distributions run in parallel and require $\mathcal{O}(2^\ell)$ wires in total. Compute the prefix flags level by level, XOR the nonzero leaf flags into the original data, and reverse the decoder. Both conversions have depth $\mathcal{O}(\ell)$ and use $\mathcal{O}(q)$ extra wires. The procedure is reversible on the promised subspace, including superpositions with the vacuum.

Apply the binary theorem to $1\oplus U$ padded by identity. With $a$ clean scratch bits its depth is $\mathcal{O}(\ell+4^\ell/(\ell+a))$. Taking $a=\lceil q^2/s(q)\rceil$ and reversing the conversion proves the local claim. Any global phase in the binary synthesis can be corrected by a scalar one-qubit gate.

\subsection{An independent construction on unary modes}
\label{app:ws-direct}

The formal proof establishes the local bound without assuming binary synthesis. We describe its construction, adapted from the wavefunction and correction method of Ref.~\cite{yuan}. We first specify the accuracy needed, then explain why the approximation fits the available space.

\paragraph{Exact correction.}
For a target $U$ on $p$ modes let $B$ be the one-excitation submatrix of a unitary circuit and $\alpha$ its vacuum amplitude. It suffices that
\begin{equation}
 |\alpha|\ge \tfrac12,\qquad
 \max_{ij}|U_{ij}-B_{ij}|\le\tfrac1{4p}.
 \label{eq:ws-weak}
\end{equation}
Set $k=\lceil\log_2(p+1)\rceil$, $h=\lceil p/k\rceil$, and pad $E=(U-B)/\alpha$ with zeros to $hk$ modes. Every $k\times k$ tile of $hE$ has entries of modulus at most $1/k$, because $hk\le 2p$. Its Frobenius norm is at most one, so it is the leading block of a $2k$-mode unitary by singular value decomposition. Split each input group equally over its $h$ destinations, perform the $h^2$ dilations in parallel and recombine the contributions to each output group. The two normalization factors cancel the factor $h$. The split and recombination use distinct input and output banks for each dilation, with fixed-label swaps to align their designated ports when necessary. This realizes $E$ as a submatrix of a vacuum-preserving, excitation-conserving circuit in depth $\mathcal{O}(k+\log h)$ on $\mathcal{O}(h^2k)$ wires.

Split each designated input equally between the original and correction registers, apply both circuits and undo the split. Cross terms vanish because the correction circuit preserves excitation number. For the resulting unitary $Y$ the compression $X$ onto the original clean code, with projector $\Pi$, is $(B+\alpha E)/2=U/2$. We apply one round of oblivious amplitude amplification~\cite{BerrySparse,BerryTaylor}. With $Z=I-2\Pi$, the compression of $-YZY^\dagger ZY$ equals
\begin{equation}
 3X-4XX^\dagger X=U.
\end{equation}
Unitarity leaves no amplitude outside the code. Each sign test computes whether exactly one designated wire and no other wire is occupied, using a tree of Boolean flags for zero and one occurrence, then reverses the computation. On $N$ wires this costs $\mathcal{O}(\log N)$ layers and $\mathcal{O}(N)$ clean bits. For a $q$-mode coin take $p=q+1$ and target $1\oplus U_{\rm coin}$. The extra mode flags the vacuum and is set and cleared by reversible parity trees, giving exact vacuum preservation.

\paragraph{Small entries and common encodings.}
Write $U=F^\dagger G$, where $F$ is a normalized Fourier matrix times a diagonal sign matrix and $G=FU$. The signs can be chosen so that for both factors $V$
\begin{equation}
 p^2 |V_{ij}|^8\le105.
\end{equation}
Indeed, for independent random signs and any entry of $G$, only terms with even index multiplicities survive in the eighth moment. Bounding their absolute values by the sum over the $105$ pairings gives at most $105/p^4$, since the squared coefficient norm is $1/p$. Average the sum over all entries and choose a sign vector no worse than its average. The signs are fixed before the circuit is run.

For each factor approximate every encoded output column to vector error $1/(8p)$ using the same output isometry, and map the vacuum within $1/4$ of the same unit vector. Apply the circuit for $G$ followed by the inverse circuit for $F$. Each resulting entry is an inner product of columns, so its error is bounded by the sum of their errors. The same argument for the vacuum gives Eq.~\eqref{eq:ws-weak}, including any leakage.

\paragraph{Three shears.}
For each factor $V$ define an orthogonal matrix $O$ on $2p$ coordinates and a symmetric involution $L$ on $\nu=4p$ coordinates,
\begin{equation}
 O=\begin{pmatrix}\Re V&-\Im V\\\Im V&\Re V\end{pmatrix},
 \qquad L=\begin{pmatrix}0&O^{\mathsf T}\\O&0\end{pmatrix}.
\end{equation}
The complex-linear isometry $x\mapsto(x,-ix)/\sqrt2$ intertwines $V$ and $O$. In oscillator notation let $X,P$ be the canonical quadratures with $[X_j,P_k]=i\delta_{jk}$. Apply the three unit-time pulses with Hamiltonians
\begin{equation}
 \tfrac12 X^{\mathsf T}LX,\qquad
 \tfrac12 P^{\mathsf T}LP,\qquad
 \tfrac12 X^{\mathsf T}LX.
\end{equation}
The first shear takes $P$ to $P-LX$, the second takes $X$ to $X+LP$, and the third repeats the first. Their composition sends $(X,P)$ to $(LP,-LX)$, hence the annihilation operators to $-iL$ times themselves~\cite{gaussian}. The vacuum is invariant up to phase and the one-excitation amplitudes transform by $-iL$ with the same overall phase. The input occupies the first half, the output occupies the second, and $-i$ is part of the common output encoding. A scalar gate removes the common phase for each factor.

\paragraph{Uniform truncation.}
We give a moment argument in the oscillator representation. The formal proof obtains the cutoff by controlling the boundary terms of a large finite reference space. Only finitely many levels enter the actual qubit circuit.

For any prefix of the three pulses, including a partial pulse, let $Y_t$ denote its evolution. Each phase-space shear has norm at most two. Thus $Y_t^\dagger a_j Y_t$ is a sum of an annihilation and a creation operator with coefficient vectors of norms at most eight. On the sector of at most $u$ excitations this sum has norm at most $16\sqrt{u+1}$ and raises the cutoff by at most one. For a unit input $\psi$ on the vacuum and one-excitation sectors,
\begin{equation}
 \|a_j^rY_t\psi\|^2\le 16^{2r}(r+1)! .
\end{equation}
The field identities hold on Schwartz functions, which contain the input states and are preserved by the quadratic phase multiplications and Fourier transforms. Let $P_Q$ keep occupations below $Q$ at each site. A mode with occupation at least $Q$ contributes at least $(Q-r+1)^r$ to the $r$th factorial moment. Taking $Q=1025r+1$ and summing over modes gives
\begin{equation}
 \|(I-P_Q)Y_t\psi\|^2\le \nu(r+1)4^{-r}.
\end{equation}
For each pulse Hamiltonian $H$, $\|HP_Q\|=\mathcal{O}(\nu^2 Q)$ by bounding its quadratic terms individually. Variation of constants for $P_QY_t\psi$ therefore bounds the vector error of the projected evolution by
\begin{equation}
 [1+\mathcal{O}(\nu^2Q)]\sqrt{\nu(r+1)}\,2^{-r}.
\end{equation}
Indeed the driving term is $P_Q H(I-P_Q)Y_t\psi$ and the three intervals have total length three. Choosing $r$ a sufficiently large multiple of $s(\nu)$ gives any fixed inverse-polynomial accuracy. No intermediate state is assumed to have a single excitation.

\paragraph{Compiling the retained phases.}
Use one unary register of $Q$ wires per oscillator. Parallel two-mode rotations implement the paired input encoding. Each resulting mode bit $x$ and one clean bit are sent to $(x,1-x)$, so an empty mode occupies the level-zero wire and an excitation occupies the level-one wire. The zero diagonal of $L$ ensures that projecting each quadratic term amounts to multiplying two separately truncated quadratures on distinct sites. Diagonalize each local quadrature in parallel by a sweep of depth $\mathcal{O}(Q)$. Its eigenvalues have magnitude $\mathcal{O}(\sqrt Q)$ by the ladder-operator norms. With $k=s(\nu)$, group the sites into $\lceil \nu/k\rceil$ sets of size at most $k$. After rescaling the eigenvalues into $[-1,1]$ and padding with zeros, a pair of groups needs a phase $\exp(ix^{\mathsf T}My)$ with
\begin{equation}
 \beta=\max_{ij}|M_{ij}|=\mathcal{O}(k p^{-1/4}),\qquad
 \eta=k^2\beta.
\end{equation}
Skip zero tiles. For a nonzero tile define $z=x^{\mathsf T}My/\eta$. Use the unit vector with entries $(x_j\pm i\sqrt{1-x_j^2})/\sqrt{2k}$ and its counterpart for $y$. Between these vectors the matrix obtained by replacing $M_{ij}$ by a $2\times2$ constant block of entries $M_{ij}/(2k\beta)$ has matrix element $z$. Its Frobenius norm is at most one. A fixed dilation on $4k$ modes between the preparation for $y$ and the inverse preparation for $x$ thus realizes $z$ as a return amplitude. Only the single-mode phases in these preparations depend on the oscillator labels.

Adapting the truncated Taylor method of Berry \textit{et al.}~\cite{BerryTaylor}, we use 31 copies and a constant-size degree register to realize the return amplitude
\begin{equation}
 t(z)=\tfrac12\sum_{j=0}^{31}(i\eta z)^j/j!.
\end{equation}
Prepare degree $j$ with probability $\eta^j/(2j!)$, occupy $j$ copies, apply the signals and the phase $i^j$, then undo the preparation. The probabilities sum to at most one for sufficiently large $p$ since $\eta=o(1)$. Two terms of opposite phase cancel the unused mass. Inactive copies stay in vacuum. One round of the same amplification identity gives $3t-4|t|^2t$, within $\mathcal{O}(\eta^{32})$ of the unit phase. The full vector error including leakage is $\mathcal{O}(\eta^{16})$. Summing over the tiles gives $\mathcal{O}(k^{46}/p^2)=o(1/p)$ per pulse, uniformly over superposed labels. This also controls repeated use of imperfectly restored registers by telescoping against the ideal actions.

Each tile uses $\mathcal{O}(k)$ wires and layers, including the zero tests. Each coordinate controls $\mathcal{O}(\lceil \nu/k\rceil)$ sites. Group those targets in sets of at most $Q$, distribute the $Q$ unary indicator bits to the sets with parallel controlled-NOT trees, and schedule each set's control--target pairs in $Q$ cyclic matchings. Reverse the distribution. This costs $\mathcal{O}(k)$ depth and $\mathcal{O}(Q+\lceil \nu/k\rceil)$ wires per coordinate. The two orientations run successively. Hence all tiles, labels and temporary wires fit in $\mathcal{O}(\nu^2/k)$ space at depth $\mathcal{O}(k)$. The finite set of smaller dimensions can use direct sweeps with a larger universal constant. This construction establishes the asymptotic rate. Its truncation and scheduling constants preclude a practical resource estimate from that rate alone.

For reference, the finite-space proof uses a more conservative cutoff than the moment estimate above. In the notation of the supplied verification report, let $q$ denote the dimension of the unitary entering the approximation stage, $m'=4q$ and $H=8\cdot 66^3$. For the three pulses it takes
\begin{align}
 j&=\left\lceil\log_2(6H(m'+1)^2)\right\rceil
       +\left\lceil\log_2(1024(m')^4)\right\rceil,\nonumber\\
 Q&=16H(j+3)+2(j+2).
\end{align}
At $q=64$ this gives $j=82$ and $Q=3\,127\,956\,648$. This substitution illustrates the constant in an intermediate estimate. It is not a wire count for an implementation at this degree.

\section{A static tree for a prescribed number of steps}
\label{app:transfer}

We prove the lower bound in Theorem~\ref{thm:time}. Fix $M\ge8$, $3\le\Delta\le M$, and $T\ge1$. We construct a tree with positive undirected edge weights for which every circuit of error $\eps\le1/4$ obeys
\begin{equation}
  D\ge\tfrac18\min\{T\lfloor\log_2\Delta\rfloor,
                         \lfloor\log_2 M\rfloor\}.
  \label{eq:transferbudget}
\end{equation}
We choose the tree and its weights before allowing the compiler to choose the workspace or the error tolerance. The weights may depend on $T$ and stay fixed throughout the walk.

\subsection{Propagation to successive levels}

Attach one extra leaf $a$ to the root $r$ of a complete $b$-ary tree of height $h$, where $b\ge2$ and $h\ge1$. Give $a$ level zero, $r$ level one, and the $b^h$ bottom leaves level $h+1$. The resulting simple tree has maximum degree $b+1$ and
\begin{equation}
  m=\sum_{i=0}^h b^i < 2b^h
\end{equation}
edges. Index each arc by its tail followed by its head. We study the row of $U^T$ indexed by the arc $y=\ket{a,r}$ by evolving $y$ under $U^\dagger=CS$.

At first give each edge between levels $i$ and $i+1$ weight $b^{-i}$. At a vertex $v$ normalize the incident weights to sum to one and take their positive square roots as the entries of the reflection axis. At each internal vertex the parent port $\ket{P_v}$ and the normalized sum $\ket{B_v}$ of its child ports have equal coefficients in the axis,
\begin{equation}
  \ket{s_v}=\frac{\ket{P_v}+\ket{B_v}}{\sqrt{2}}.
\end{equation}
The reflection exchanges these two vectors. One reverse step takes $y$ to $\ket{B_r}$. Each subsequent reversal sends the frontier arcs into the parent ports of distinct vertices, where the reflections split the amplitudes equally among the children. By induction, for every $1\le t\le h$, $(U^\dagger)^t y$ is uniform on the $b^t$ arcs from level $t$ to level $t+1$.

For a row with $K$ equal nonzero magnitudes, at least $(1-4\eps^2)K$ entries are needed to carry squared mass $1-4\eps^2$. Here $K\le m\le n-1$, so Eq.~\eqref{eq:cone} gives
\begin{equation}
  D\ge \left\lceil\log_2\!\big((1-4\eps^2)b^t\big)\right\rceil.
  \label{eq:frontiercone}
\end{equation}
In particular, for $b=2^k$ and $\eps\le1/4$, integer depth implies $D\ge kt$. This one static walk works at every time through its height.

\subsection{Transfer at an arbitrarily late time}

When $T>h$, the previous propagation reaches the boundary too soon. We keep the graph and choose a different set of level weights. Our construction uses the inverse spectral method for perfect state transfer~\cite{vinet} and the Chebyshev recurrence for projected walks~\cite{guo}. We give the details to track the parity of the arc orientations and the number of input labels in the final row.

Let $h\ge2$ be even, $L=h+1$, and $T\ge h$. The least odd integer $\tau\ge T$ satisfies $\tau\ge L$. For $j=0,\ldots,L$, put
\begin{equation}
 k_j=\begin{cases}
 j & j<L/2,\\
 \tau-L+j & j>L/2,
 \end{cases}
 \quad
 \lambda_j=\cos(\pi k_j/\tau).
\end{equation}
The nodes decrease strictly from $1$ to $-1$ and satisfy $\lambda_{L-j}=-\lambda_j$. Since $k_j$ has the parity of $j$, the Chebyshev polynomial $\mathcal T_t(\cos u)=\cos(tu)$ satisfies $\mathcal T_\tau(\lambda_j)=(-1)^j$.

\paragraph{Endpoint transfer on a path.}
Choose $c$ so that $\sum_j w_j=1$ in
\begin{equation}
 P(x)=\prod_{j=0}^L(x-\lambda_j),\qquad
 w_j=\frac{c}{|P'(\lambda_j)|}.
\end{equation}
Take orthonormal polynomials $p_0,\ldots,p_L$ with positive leading coefficients for this discrete measure, so $p_0=1$. Let $H$ represent multiplication by $x$ on the nodes in this basis. It is real symmetric. Multiplication raises degree by at most one, so $H$ is tridiagonal. Its adjacent entries are positive by comparison of leading coefficients. Symmetry of the measure gives $p_i(-x)=(-1)^i p_i(x)$, making every diagonal entry zero.

The polynomial $f$ of degree at most $L$ interpolating $(-1)^j$ at $\lambda_j$ has norm one. The sign of $P'(\lambda_j)$ is $(-1)^j$, so Lagrange interpolation gives $f$ leading coefficient $\sum_j1/|P'(\lambda_j)|>0$. For every real polynomial $g$ of degree less than $L$ the same interpolation formula gives
\begin{equation}
 \langle f,g\rangle
   = c\sum_j \frac{g(\lambda_j)}{P'(\lambda_j)}
   = c\,[x^L]g(x)=0.
\end{equation}
Thus $f=p_L$. Acting on the constant polynomial, multiplication by $\mathcal T_\tau$ equals multiplication by $f$ on all the nodes. In coordinates this says
\begin{equation}
  \mathcal T_\tau(H)e_0=e_L.
  \label{eq:pathendpoint}
\end{equation}

\paragraph{Positive weights on the tree.}
The matrix $H$ is irreducible and nonnegative, with largest eigenvalue $\lambda_0=1$. Choose a positive eigenvector $\xi$ for that eigenvalue and put
\begin{equation}
 q_{ij}=H_{ij}\frac{\xi_j}{\xi_i}.
\end{equation}
The rows of $q$ sum to one. Between levels $i$ and $i+1$, assign each of the $b^i$ edges the positive weight
\begin{equation}
 \frac{\xi_i H_{i,i+1}\xi_{i+1}}{b^i}.
\end{equation}
Indeed, the sum of incident weights over the vertices of level $i$ is $\xi_i^2$, distributed equally over the vertices there. At each such vertex, normalizing the weights gives a total fraction $q_{ij}$ toward each adjacent level $j$, divided equally among its neighbors there. Take the positive square roots as before.

\paragraph{The final row in arc coordinates.}
Write $V_i$ for the vertex set at level $i$. Define the isometry $F$ from the path into the arc space by
\begin{equation}
 F e_i=|V_i|^{-1/2}\sum_{v\in V_i}\ket{s_v}.
\end{equation}
The local axes have disjoint support and $F e_0=y$. Between adjacent levels, the two aggregate vectors have components of norms $\sqrt{q_{ij}}$ and $\sqrt{q_{ji}}$ uniform on opposite orientations of the same edges. Therefore
$(F^\dagger S F)_{ij}=\sqrt{q_{ij}q_{ji}}=H_{ij}$.
Both sides vanish on nonadjacent pairs.

Let $\Pi=\sum_v\proj{s_v}$ be the projector onto all local axes. Within any one level, the coefficients of $\Pi S F e_i$ on those axes agree by symmetry. Hence $\Pi S F=F H$, even though $\Pi$ generally has larger rank than $FF^\dagger$. With $Y=U^\dagger=CS$ and $C=2\Pi-I$ this yields
\begin{align}
  Y F&=2F H-S F, &Y S F&=F,\\
  Y^2 F&=2Y F H-F.
\end{align}
The compressed powers start at $F^\dagger F=I$ and $F^\dagger Y F=H$. The recurrence gives $F^\dagger Y^t F=\mathcal T_t(H)$ for all $t\ge0$. Equation~\eqref{eq:pathendpoint} implies that the projection of $Y^\tau y$ onto the range of $F$ already has norm one. Unitarity forces $Y^\tau y=F e_L$.

For even $T$ undo the last reverse step, using $Y^{-1}=SC$ and $CF=F$. In both parities we obtain
\begin{equation}
 (U^\dagger)^T y=
 \begin{cases}
 F e_L & T\ \text{odd},\\
 S F e_L & T\ \text{even}.
 \end{cases}
\end{equation}
Each bottom vertex has a single port. Thus either orientation gives exactly $b^h$ equal nonzero amplitudes and Eq.~\eqref{eq:frontiercone} holds with exponent $h$ at the requested time $T$.

\subsection{Choosing the tree under both caps}

Set $\ell=\lfloor\log_2 M\rfloor$ and $d=\lfloor\log_2\Delta\rfloor$. For $T=1$ use the first construction with $h=1$ and $k=\lfloor\log_2(\Delta-1)\rfloor$. Then $b=2^k$ gives $m=b+1\le\Delta$ and $D\ge k\ge d/2$.

For $T\ge2$ choose
\begin{align}
 k&=\min\left\{\max\{1,d-1\},
                   \left\lfloor\frac{\ell-1}{2}\right\rfloor\right\},
 \qquad b=2^k,\nonumber\\
 h&=2\min\left\{\left\lfloor\frac{T}{2}\right\rfloor,
                 \left\lfloor\frac{\ell-1}{2k}\right\rfloor\right\}.
\end{align}
As $\ell\ge3$ and $1\le d\le\ell$, we have $k\ge1$, $d\le4k$, $b+1\le\Delta$, and $2\le h\le T$. Also $kh\le\ell-1$, so $m<2b^h\le M$. The prescribed transfer gives $D\ge kh$. If the first term determines $h$, then $T\le h+1\le 2h$, giving $Td\le8kh$. Otherwise $\ell-1<k(h+2)$, hence $\ell\le k(h+2)\le2kh$. This proves Eq.~\eqref{eq:transferbudget}.

The construction permits unrestricted weight ratios. For example, at $h=2$ put $\rho=\cos(\pi/\tau)$. The nodes are $1,\rho,-\rho,-1$ and the three off-diagonal entries of $H$ are $\sqrt{\rho},1-\rho,\sqrt{\rho}$. The root therefore puts a fraction $\rho$ of the weight on its parent. This fraction approaches one as $T$ grows. The construction leaves open what can be forced at late times if the allowed weight ratios are bounded.

\section{Independent parameters in a programmed walk}
\label{app:encounters}

We prove Theorem~\ref{thm:program} by identifying parameters that
can be read from the final matrix $B$. Counting the parameters of
all $T$ coin layers separately would allow the same degree of freedom
to be counted many times.

\subsection{From pairs of arcs to entries of the product}

First choose permutation coins at all vertices and times. Let
$P_t$ be the resulting permutation of the arcs after $t$ steps,
with $P_0=I$. Two initial arc labels $x,y$ meet at time $t<T$
if $P_t x$ and $P_t y$ are ports at the same vertex. Select $r$
meetings with distinct unordered pairs, and choose an order
$(x_e,y_e)$ for each pair $e$.

At meeting $e$ insert a real rotation of angle $\theta_e$ on
these two ports immediately before the local permutation. For
meetings at the same vertex and time, take the rotations in a
fixed order. They may share ports since their product followed
by the permutation defines a single allowed coin. Write
$B(\theta)$ for the resulting walk. With $E_{xy}=\ket{x}\bra{y}$,
choose the rotation signs so that
\begin{equation}
 \left.\frac{\partial}{\partial\theta_e}
   \big[P_T^{-1}B(\theta)\big]\right|_{\theta=0}
 = E_{x_e y_e}-E_{y_e x_e}.
\end{equation}
Indeed, all other rotations become identities, the subsequent
permutations cancel, and conjugation by $P_t$ returns the two
ports to their initial labels.

The real map with coordinates
$F_e(\theta)=B(\theta)_{P_T x_e,y_e}$ therefore has
$F(0)=0$ and Jacobian $I_r$ at zero. The inverse function
theorem gives an open neighborhood of zero in its image.
This neighborhood contains an $r$-tuple algebraically independent
over $\mathbb Q$, since one can scale any such tuple by a
sufficiently small positive rational. Fix angles attaining it.
The field bound of Appendix~\ref{app:space} gives
\begin{equation}
 D\ge r/(8W),\qquad W=2m+A,
 \label{eq:encounter-rank}
\end{equation}
for every exact physical circuit for this one target, simultaneously
for all clean workspace budgets. The permutation $P_T$ only
identifies which output entries to inspect.

\subsection{A schedule on a simple bipartite graph}

Let $2\le\Delta\le M$ and $T\ge1$. Put
$a=\lfloor M/\Delta\rfloor$ and $d=\lfloor\Delta/2\rfloor$.
Both are positive. Use $a$ left vertices indexed by
$i\in\mathbb Z/a\mathbb Z$, each with $2d$ ports grouped in
pairs $2j,2j+1$ for $0\le j<d$. Denote the corresponding
left arc labels by $(i,j,+)$ and $(i,j,-)$. We choose the graph
and permutation coins so that two steps send
\begin{equation}
 (i,j,\pm)\longmapsto(i\pm1,j,\pm).
 \label{eq:encounter-route}
\end{equation}

\emph{For $a<2d$,} take the complete bipartite graph $K_{a,2d}$.
Left port $p$ leads to right vertex $p$. Use the identity at
each left vertex. At an even right vertex send the port from
$i$ to the port leading to $i+1$, and at an odd one to $i-1$.
Reversal after each coin gives Eq.~\eqref{eq:encounter-route},
including for $a=1$.

\emph{For $a\ge 2d$,} index the right vertices modulo $a$ as
well. Join left port $p$ at $i$ to right port $p$ at $i+p$.
The $2d$ offsets are distinct modulo $a$, so the graph is
simple. On both sides swap ports $2j$ and $2j+1$ for every $j$.
Starting at $2j$, the two shifts add $2j+1$ and subtract $2j$
from the vertex index. Starting at $2j+1$ reverses the two
offsets. The original port is restored in either case.

Both graphs have $m=2ad\le M$ edges and maximum degree
$2d\le\Delta$. Set
\begin{equation}
 L=\min\{\lceil T/2\rceil,\lceil a/2\rceil\}.
\end{equation}
At each time $2s$ with $0\le s<L$, select all $d^2$ pairs
of opposite signs at every left vertex $i$. Their initial
labels are
\begin{equation}
 (i-s,j,+),\qquad (i+s,k,-),\qquad 0\le j,k<d.
\end{equation}
The signs distinguish the two labels. Subtracting their
initial vertex indices recovers $2s$ modulo $a$ and hence
$s$, since $0\le 2s<a$. The pair then determines $i,j,k$.
Thus $r=La d^2$ distinct pairs meet before time $T$.

\subsection{Finite bounds}

Write $K=\min\{T\Delta,M\}$. Since $\Delta\le 3d$ and
$M<(a+1)\Delta\le 6ad$, we have
$K\le 6d\min\{T,a\}\le 12dL$. Equation~\eqref{eq:encounter-rank}
gives
\begin{equation}
 D\ge\frac{Lad^2}{8W}\ge\frac{MK}{576W}.
\end{equation}
For $A=0$, substituting $W=4ad$ directly into
Eq.~\eqref{eq:encounter-rank} gives $D\ge Ld/32$, hence
$D\ge K/384$. Conversely, any instance admits exact synthesis
without ancillas in at most $\min\{2T\Delta,4m-1\}\le4K$
layers by compiling the local matrices at each step or the
entire product once. The lower bound uses independently
adjustable angles at different times. It leaves the depth of
general static powers open.

\subsection{Intermediate qubit budgets}\label{app:intermediate}

Fix $M\ge8$, $3\le\Delta\le M$ and $T\ge1$. Consider all walks on
graphs with at most $M$ edges and maximum degree at most $\Delta$,
with edge reversal and independently chosen unitary coins at each
vertex and time. A common budget of $W\ge2M$ total qubits leaves
$W-2m$ ancillas on a graph with $m$ edges.

For $\Delta^T\le M$ or $T\Delta\ge M$, the worst-case exact depth
over these walks is
\begin{equation}
 \Theta\!\left(
 \min\{T\log_2\Delta,\log_2 M\}
 +\frac{M\min\{T\Delta,M\}}{W}
 \right).
 \label{eq:intermediate}
\end{equation}

\phantomsection\label{app:midlower}
The lower bound holds for every $T$. The weighted tree in
Theorem~\ref{thm:time} supplies the first term, while the
bipartite construction above supplies the second. These witnesses
may differ, since the worst case is at least the larger of the two
bounds and hence at least half their sum.

\phantomsection\label{app:midupper}
For the upper bound, applying Theorem~\ref{thm:spaceHi} at each step
and using $\sum_v d_v^2\le2M\Delta$ gives depth
$\mathcal{O}(T\log_2\Delta+MT\Delta/W)$. Compiling the product as a single
unitary on at most $2M$ ports gives $\mathcal{O}(\log_2 M+M^2/W)$.
Since $T\Delta\le\Delta^T$, the first circuit attains both minima
in Eq.~\eqref{eq:intermediate} when $\Delta^T\le M$, and the second
does so when $T\Delta\ge M$. For $T\Delta<M<\Delta^T$, the two
minima favor different circuits. Whether both can be attained
simultaneously up to constant factors throughout this range remains open.

\section{Compilation benchmark and reproducibility}\label{app:numerics}

\subsection{What the comparison tests}

The experiments separate two possible sources of savings. Compiling $U^T$ directly removes the requirement to produce each intermediate state. Compiling its independent blocks in parallel tests whether the resulting matrix still contains structure that a circuit for a general unitary would miss. In both comparisons the input can be any encoded state, and the graph, coins, final transformation and number of qubits stay fixed.

The star and the branching tree connect the benchmark to the examples in Sec.~\ref{sec:time}. The path, even cycle and complete bipartite graph also admit two vertex colors. The complete graph, wheel and chorded cycle contain odd cycles, which rule out this particular decomposition. The three coin families let us vary the local mixing while keeping the graph fixed. In particular, random weights break the uniformity of the Grover coin while preserving the two color classes of the cycle in Fig.~\ref{fig:cycle}.

\subsection{Instances and numerical checks}

We use lexicographic arc order and unrestricted connectivity. The graphs comprise a star with 16 leaves, a 16-cycle, a path on 16 vertices, $K_8$, $K_{4,8}$, a complete binary tree with 31 vertices, a wheel with an 11-cycle and a hub, and a 13-cycle with chords $(0,2)$, $(0,3)$, $(0,8)$, $(3,7)$, $(4,7)$, $(9,12)$. The cycle labels run from 0 to 12 in the last case.

\paragraph{Coins and circuits.}
For each graph the uniform axis on $d$ ports has entries $1/\sqrt d$. The weighted axes are normalized vectors of independent complex Gaussian entries with standard normal real and imaginary parts. For general unitary coins we factor a complex Gaussian matrix as $QR$ and multiply the columns of $Q$ by the phases of the diagonal entries of $R$. These choices are independent across vertices and static in time. We used the NumPy default generator with seed 20261230 and the graph order above. Each ensemble contributes 256 targets, with different horizons of the same walk sharing the same draw.

Local reflection circuits pair successive live modes, keep the first in each pair and repeat until two remain. General local matrices use the sweep of Appendix~\ref{app:exact} or the rectangular mesh. We combine equal-index layers from disjoint vertices and append the reversal. For the direct circuit we form $U^T$ by successive multiplication and test whether the matrix is a permutation to entrywise tolerance $10^{-12}$. In that case the two involutions of Appendix~\ref{app:space} suffice. Otherwise we synthesize the matrix by the selected decomposition. The mesh alternates left and right eliminations, commutes the output phases to the end and schedules each gate at the earliest time compatible with its two wires. Both dense routines skip rotations on entries below $10^{-12}$ in magnitude. The choice of order, tolerance and the floating-point library can affect which rotations disappear.

\paragraph{Validation.}
We explicitly verify disjoint supports in every layer and multiply the one- and two-mode matrices on all columns of the identity. Each of these gates preserves the one-excitation subspace, so the resulting spectral norm tests all coherent inputs. The largest error across the repeated and direct QR tests was below $1.18\times10^{-12}$. For the mesh, the largest one-step local discrepancy was below $1.46\times10^{-15}$ and the largest direct discrepancy below $6.70\times10^{-13}$. The error of $T$ repetitions is bounded by $T$ times the one-step error. These are floating-point checks of the compilers.

\paragraph{Component synthesis.}
Construct the bipartite graph of Eq.~\eqref{eq:split} using the threshold $|B_{ji}|>10^{-12}$. For each connected component, put its inputs and outputs separately into increasing label order. Verify that both sets have equal size. On its input wires run a mesh for that square submatrix. For a block $H$ with at least two modes also normalize a largest-norm column of $H+I$ if its norm exceeds $10^{-12}$. This gives a candidate reflection axis $a$. If $\max_{ij}|(R_a-H)_{ij}|<10^{-12}$, try the tree and keep it when shorter. Superpose the local schedules by layer index, then permute each ordered input list to its ordered output list by at most two SWAP layers. This accounts for permutations even when the input and output labels differ.

There were 490 targets with multiple detected components. The component mesh alone improved on the best baseline for 275 targets. Allowing the tree increased this count to 291. The median relative reduction is computed only on the latter 291 targets, dividing the number of layers saved by the baseline depth on each target. Both new schedules were checked against the full matrix for all 768 targets, with maximum spectral discrepancy less than $5.40\times10^{-13}$. Component detection uses floating-point thresholds. The algebraic argument for Eq.~\eqref{eq:split} uses exact zeros.

\paragraph{Lower bounds and comparisons.}
For each row, sum the diagonal weight and the remaining squared magnitudes in descending order. We relax $1-4(0.01)^2$ by $10^{-10}$ to avoid rounding a near tie upward. Apply the same prescription to the adjoint, then use Eq.~\eqref{eq:cone}. The resulting estimate exceeds the original row-only test without a required diagonal label on 185 targets. These calculations are numerical estimates, without interval arithmetic.

For each horizon let $D_{\rm base}$ be the minimum over repeated and direct schedules using either QR or the mesh. Write $D_{\rm best}$ for the minimum after adding component synthesis. Table~\ref{tab:crossings} counts $D_{\rm best}<D_{\rm base}$ and the two strict inequalities $D_{\rm base}<T L_{0.01}(U)$ and $D_{\rm best}<T L_{0.01}(U)$. An exact stepwise implementation must meet this lower bound, even if its own compilation uses additional workspace. An observed crossing is a numerical comparison, since the compiled products approximate the specified matrices. Table~\ref{tab:ratios} instead compares with a bound on the final product.

\par\medskip
\noindent\begin{minipage}{\columnwidth}
\makeatletter\def\@captype{table}\makeatother
\centering
\caption{Depth divided by the positive fixed-label lower bound on $U^T$. The medians for the baseline and the augmented set of schedules use the same targets. The last column gives the maximum after adding component synthesis.}
\label{tab:ratios}
\small
\begin{tabular*}{\columnwidth}{@{\extracolsep{\fill}}lrrrr@{}}
\toprule
$T$ & Positive & Base median & Best median & Best max.\\
\midrule
1 & 24/24 & 2.00 & 2.00 & 3.60\\
8 & 21/24 & 6.50 & 6.50 & 9.50\\
32 & 20/24 & 7.50 & 6.50 & 9.50\\
All & 740/768 & 6.60 & 5.67 & 18.67\\
\bottomrule
\end{tabular*}
\end{minipage}\par\medskip

\subsection{Reproducing Figure~\ref{fig:cycle} and the benchmark}\label{app:reproduce}

The \href{https://github.com/jonas-stein/Coined-Quantum-Walks/tree/\proofcommit}{repository} includes both the original records and the scripts needed to regenerate them. From the repository root, run \texttt{python3 paper\_tables.py} to recompute Tables~\ref{tab:crossings} and~\ref{tab:ratios} from the stored records. Run \texttt{python3 figure6.py} to print all five curves in Fig.~\ref{fig:cycle} as a CSV table. Both commands use only the Python standard library.

The \walkcode{figure6.py}{figure script} selects the weighted walk on \texttt{cycle16} and joins the records by $T$. The \walkcode{mesh.csv}{mesh data} supply repetition, direct QR and the direct mesh. The \walkcode{components.csv}{component data} supply the parallel circuit and the bound on $U^T$. At $T=10$ these five values are $20,59,33,16,4$, respectively. The dashed curve thus concerns the final transformation, while the comparison with 20 layers in Sec.~\ref{sec:empirical} concerns implementations required to realize each step.

To regenerate the data, start in a fresh checkout with the packages listed in \texttt{requirements.txt}. We used Python 3.12 and one OpenBLAS thread. Run
\begin{verbatim}
python3 reproduce.py --build build
cd build/Benchmarks
export OPENBLAS_NUM_THREADS=1
python3 bench.py
python3 mesh.py
python3 components.py
python3 paper_tables.py
python3 figure6.py
\end{verbatim}
The \walkcode{README.md}{repository instructions} also describe the checks for the other experiments.

Of the 480 targets on bipartite graphs, 291 improved after splitting. Across the full sample, 63 improvements used Grover coins, 115 used weighted reflections and 113 used general unitaries. On the three other graphs the direct mesh strategy beat its repeated counterpart in 234 of 288 cases. Thus the two-color structure explains why the cycle can be split even after changing its coins, while savings from compiling the product extend beyond that example. The sample uses one draw per graph and random coin family. These counts describe the specified schedules on those instances, and do not establish how often a randomly chosen walk will benefit.

The comparisons concern logical layers with unrestricted connectivity. They exclude the classical work of forming the product and the cost of routing on a device. Appendix~\ref{app:application} studies routing for a fixed walk and, separately, the freedom to change coins for a specified measurement task. Additional scripts check 110 finite-tree transfer cases, 28 block constructions and 341 cases of the distinct-pair schedules in Appendix~\ref{app:encounters}.

\section{The effect of a cap on the axis weights}\label{app:bias}

We prove the lower bound of Theorem~\ref{cor:bias} and reduce the construction of Theorem~\ref{thm:biasHi} to the single-vertex case. The local problem is useful because the approximation preserves the vacuum and the one-excitation subspace. This ensures that Eq.~\eqref{eq:maximum} applies when we run the vertex circuits concurrently.

Write $\HH_1^{(d)}=\operatorname{span}\{\ket{e_j}:1\le j\le d\}$. A position in this basis will also be called a mode or port. For a normalized vector $s\in\C^d$, let
\begin{align}
 \ket s&=\sum_{j=1}^d s_j\ket{e_j},\qquad p_j=|s_j|^2,\nonumber\\
 R_s&=2\proj s-\id_{\HH_1^{(d)}},\qquad
 \kappa(s)=d\max_j p_j .\label{eq:reflection}
\end{align}
The concentration $\kappa(s)$ is the largest probability in units of the mean. It lies between 1 and $d$. The cap
\begin{equation}
 p_j\le\kappa/d\quad(1\le j\le d)
 \label{eq:cap}
\end{equation}
permits zeros and arbitrary relative phases. For $\kappa=1$ the probabilities are uniform.

Let $J$ now embed this $d$-mode space with all other wires clean. The local error criterion for a physical unitary $V$ is
\begin{equation}
 \norm{VJ-JR_s}_{\rm op}\le\eps .
 \label{eq:norm}
\end{equation}
\begin{theorem}[Depth of a single-excitation reflection]\label{th:main}\,\cert{singleHi}
For $d\ge2$ and $1\le\kappa\le d$, let $D_*(d,\kappa,\eps)$ be the worst case over axes satisfying Eq.~\eqref{eq:cap} of the minimum depth in Eq.~\eqref{eq:norm}. For $0<\eps\le1/4$,
\begin{equation}
 \boxed{D_*=\Theta\!\left(1+\log_2\min\{d,\kappa/\eps^2\}\right).}
 \label{eq:depth}
\end{equation}
At zero error $D_*=\Theta(1+\log_2 d)$. The upper bounds use no ancillas and $\mathcal{O}(d)$ gates. Both the depth lower bound and an $\Omega(d)$ worst-case gate lower bound allow arbitrarily many clean ancillas.
\end{theorem}

The constants in the depth bounds are universal. The theorem concerns a family of permitted axes. A particular axis with a large maximum entry can still be easy. For example, an axis supported on one port gives a diagonal reflection. Uniform weights attain the lower bound for $\kappa=1$. The case $d=1$ is the identity.

The calculation below gives a hard axis for which
\begin{equation}
 D\ge\left\lceil\log_2\!\left(\frac{\min\{d,\kappa/\eps^2\}}{20}\right)\right\rceil.
 \label{eq:lower}
\end{equation}
For the walk use the common cap $1\le\kappa\le\Delta$ and replace it locally by $\min\{\kappa,d_v\}$. The upper bound follows by maximizing the local depth and adding one SWAP layer. The lower bound tests the arcs leaving a vertex of degree $\Delta$ after they have been reversed.

\subsection{A test for arbitrary two-qubit circuits}
For an output measurement on $m$ wires, trace each gate touching one of these wires backward through the circuit. Each layer can at most double the number of wires reached. The output statistics depend only on the reduced input state on these at most $m2^D$ wires. This remains true with extra clean qubits and with intermediate states outside the code.

In this test $m$ denotes a number of output ports. Fix $d\ge2$ in Theorem~\ref{th:main}. Single-port measurements may have little sensitivity to a small coherent error. Instead we test whether any one of a selected set of output ports is occupied. Consider
\begin{equation}
 m=\left\lceil 4\eps^2 d/\kappa\right\rceil,\qquad
 a=\min\{m\kappa/d,1/2\}.
\end{equation}
Choose a set $H$ of $m$ ports. Let $s$ be real and nonnegative with mass $a$ uniformly on $H$ and $1-a$ uniformly on its complement. Since $m\le\lceil d/4\rceil\le d/2$, we have $a\ge m/d$. Both groups satisfy Eq.~\eqref{eq:cap} and $a\ge4\eps^2$.

Let $\Pi$ test for an excitation in $H$. This is a mathematical test of the output. Its cost is external to the circuit. If $m2^D<d/4$, more than half of the $d$ input ports lie both outside $H$ and outside the joint backward cone of the test. Indeed, $m\le m2^D<d/4$, so the set $L$ of such ports has size $|L|\ge d-m-m2^D>d/2$. Let $b$ be their weight in $s$. Then $b>(1-a)/2\ge1/4$. Let $x$ be uniform on $L$, and let $y$ be any orthogonal unit vector supported there. Such a vector exists since $|L|>d/2$.

The two inputs have identical reduced states on the cone. The actual output probabilities for $\Pi$ coincide, so their projected norms also coincide. The ideal projected norms are
\begin{equation}
 \norm{\Pi JR_s x}=2\sqrt{ab}>2\eps,\qquad
 \norm{\Pi JR_s y}=0 .
\end{equation}
Indeed, $x$ overlaps with $s$ by $\sqrt b$, and the entries of $y$ sum to zero. Equation~\eqref{eq:norm} changes each projected norm by at most $\eps$, a contradiction. Consequently
$D\ge\lceil\log_2(d/(4m))\rceil$. Since $m\le 1+4\eps^2d/\kappa$, this gives Eq.~\eqref{eq:lower}.
For $\kappa=1$ the chosen $s$ is uniform for every $\eps$. This same uniform choice belongs to every allowed class. Taking $\eps$ arbitrarily small on that fixed instance gives the exact logarithmic lower bound. These arguments use neither particle conservation nor any restriction on the circuit's use of other vertices as workspace.

Depth zero gives the identity, at distance two from the reflection on any orthogonal input. To bound the gate count, let $l$ data wires remain completely untouched. If $l\ge2$, take the uniform state on them and any orthogonal state on the same wires. Both diagonal matrix elements of the physical circuit on these inputs equal its vacuum matrix element on all other wires. For the uniform axis the ideal diagonal elements are $2l/d-1$ and $-1$. Thus $l\le\eps d$. Each gate touches at most two wires, so for all $l$ the gate count is at least $(d-\max\{1,\eps d\})/2\ge d/4$. This proves the lower bounds of Theorem~\ref{th:main}.

\begin{figure}[!htbp]
\centering
\begin{tikzpicture}[x=1cm,y=1cm,font=\footnotesize,line cap=round]
\foreach \p/\kind/\lab/\dep in {0/Uniform/1/{bounded in $d$},1/Biased/{3/2}/{bounded in $d$},2/Focused/{d/2}/{logarithmic in $d$}}{
 \begin{scope}[shift={({2.84*\p},0)}]
 \node[font=\footnotesize\bfseries] at (0,1.30) {\kind};
 \foreach \a in {0,...,7}{
   \pgfmathsetmacro{\phi}{22.5+45*\a}
   \ifnum\p=0 \def\shade{ink}\def\thickn{1.35}\fi
   \ifnum\p=1
     \ifnum\a<4 \def\shade{sea}\def\thickn{2.025}
     \else \def\shade{ink}\def\thickn{.675}\fi
   \fi
   \ifnum\p=2
     \ifnum\a=1 \def\shade{rust}\def\thickn{5.4}
     \else \def\shade{ink}\def\thickn{.7714}\fi
   \fi
   \draw[\shade,line width=\thickn pt] (0,0)--(\phi:.94);
   \filldraw[fill=white,draw=\shade, line width=1.05pt] (\phi:.94) circle (2.5pt);
 }
 \filldraw[fill=black!85,draw=white,line width=.65pt] (0,0) circle (4.6pt);
 \node at (0,-1.23) {$\kappa=\lab$};
 \node[font=\scriptsize\bfseries] at (0,-1.66) {\dep};
 \end{scope}
}
\end{tikzpicture}
\caption{One hub and three families of reflection axes at fixed positive error. The line thickness indicates axis weight. The first two families have bounded concentration. The last puts half of the mass on one port and forces logarithmic depth.}
\label{fig:star}
\end{figure}
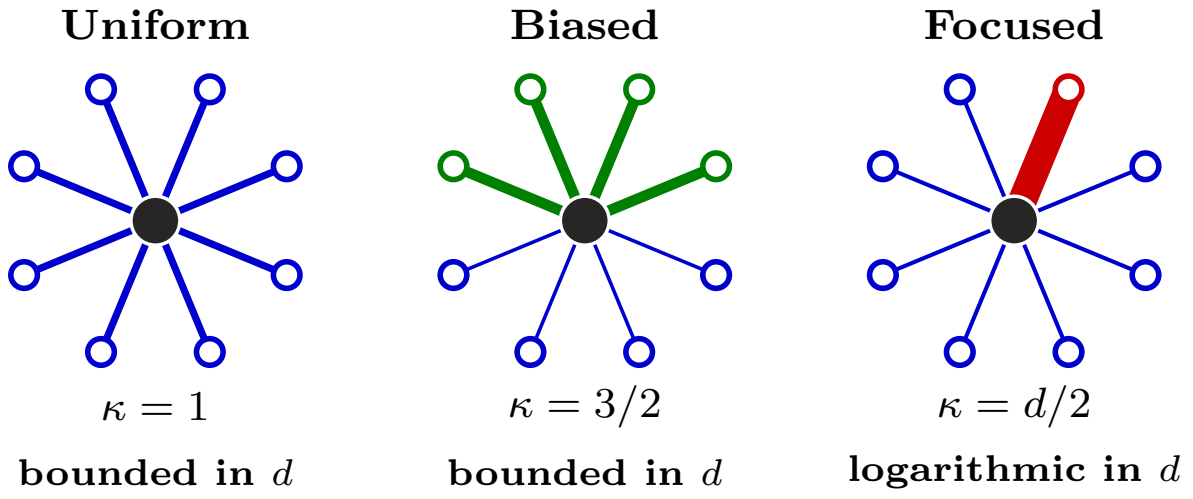

\subsection{Transfer to a walk}
For a degree-$d$ vertex with $d=\Delta\ge2$, restrict the inputs to this vertex and test the $m$ output arcs obtained by reversing those in $H$. The same proof applies to $SC$, even if the remaining arc wires are used as workspace.

The same test explains the focused example in Fig.~\ref{fig:star}. On the missed spokes $L$ outside the focused port, the uniform input has ideal probability $|L|/(d-1)$ of reaching that port. A superposition on $L$ whose amplitudes sum to zero has probability zero. If $|L|>(d-1)/2$ and $d\ge3$, the difference of the projected norms exceeds $2\eps$. Hence the focus wire's cone must reach at least half the other spokes.

Every fixed-label step needs at least one gate per undirected edge in total at this accuracy. A completely untouched input arc would remain occupied on its basis input, while the ideal step moves its current vertex to a neighbor and leaves that arc unoccupied. Each gate touches at most two arcs. This argument also provides the constant lower bound for small $\Delta$. This covers $\Delta=1$ as well.
\section{The repeated-filter approximation}\label{sec:approx}
This appendix proves the upper bound in Theorem~\ref{th:main}. The construction approximates a reflection about a known vector while allowing the entire port space as input. Approximate reflections based on spectral filtering have been studied in quantum walk search and related settings \cite{MNRS,Chowdhury,Claudon}. Here we construct the mixing operation ourselves and count the elementary gates that implement it.

\subsection{A filter built from permutations}
Write $u_r=r^{-1/2}(1,\ldots,1)^{\mathsf T}$ and consider a real symmetric average of $q$ permutation matrices
\begin{equation}
 P=\frac1q\sum_{\ell=1}^q P_\ell,\qquad
 \norm{P-\proj{u_r}}_{\rm op}\le\rho<1 .
 \label{eq:mix}
\end{equation}
We will use fixed $q$ and $\rho$. A group $X$ contains $r$ modes. Introduce $q-1$ further groups of the same size, all drawn from this vertex's data ports. For each index across these groups, transform its primary mode into the equal superposition of the $q$ copies using the inverse of a norm-reduction tree. Apply $P_\ell$ on copy $\ell$ and invert the split. The block from $X$ to $X$ equals $P$. The whole operation is unitary. For $q=9$ a binary tree of four layers first splits one amplitude into parts of squared magnitudes $8/9$ and $1/9$. Three layers of equal splittings on the first branch give eight further amplitudes of magnitude $1/3$. The tree uses eight two-mode gates per coordinate. Each permutation takes at most two SWAP layers. Within each cycle labeled modulo its length, compose the involutions $i\mapsto-i$ and $i\mapsto1-i$.

Repeat this operation $t$ times, using a distinct set of $(q-1)r$ other modes in each round. The resulting unitary $W_X$ on $X\oplus A$, where $A$ contains $(q-1)tr$ modes, has $X$-to-$X$ block $P^t$. For input supported on $X$, any amplitude sent out of $X$ by one round is untouched in later rounds. This establishes the block identity without any condition on the inputs for which the eventual circuit must work.

Let $\Pi_X$ be the single-particle projection onto $X$, and define
\begin{align}
 F_X(\theta)&=W_X^\dagger[\id+(e^{i\theta}-1)\Pi_X]W_X,\\
 R(\theta)&=\id_r+(e^{i\theta}-1)\proj{u_r}.
 \label{eq:modephase}
\end{align}
The central phase acts on all $X$ sites in one layer. $W_X$ preserves the uniform state on $X$ exactly, since $P^tu_r=u_r$ already has norm one. A unit vector in $X$ orthogonal to $u_r$ returns to $X$ under $W_X$ with projected norm at most $\rho^t$. Hence, for the inclusion $J_X$,
\begin{equation}
 \norm{F_X(\theta)J_X-J_XR(\theta)}_{\rm op}
 \le\delta,\qquad \delta=2\rho^t .
 \label{eq:partial}
\end{equation}
The same statement holds for $-\theta$. The estimate alone says little about the action on $A$.

\subsection{Canceling the action on the other modes}
\begin{lemma}[Paired phases]\label{lem:pair}\,\cert{pair}
Let $X,Y$ be disjoint groups of $r$ modes. Use identical ordered circuits and the same set $A$ for $F_X(\theta)$ and $F_Y(\theta)$. Extend each by the identity on the unused group. On $X\oplus Y\oplus A$,
\begin{equation}
 \norm{F_X F_Y^\dagger-
 (R\oplus R^\dagger\oplus\id_A)}_{\rm op}\le4\delta,
 \label{eq:paired}
\end{equation}
where the argument $\theta$ is suppressed.
\end{lemma}
\begin{proof}
In the indicated order, the matrices are
\begin{equation}
 F_X=\begin{pmatrix} B&0&E\\0&\id&0\\ C&0&H\end{pmatrix},
 \qquad
 F_Y=\begin{pmatrix}\id&0&0\\0&B&E\\0&C&H\end{pmatrix}.
\end{equation}
By Eq.~\eqref{eq:partial} and its adjoint version,
$\norm{B-R},\norm C,\norm E\le\delta$, using operator norms. Set $T=R\oplus R^\dagger\oplus\id_A$. Compare $F_X$ directly with $TF_Y$. The $A$-to-$A$ block $H$ cancels. The remaining block diagonal has norm at most $\delta$, each off-diagonal block row or column linking $A$ to $X\oplus Y$ has norm at most $\sqrt{2}\delta$, and the matrix consisting of both links has norm at most $\sqrt{2}\delta$. Thus $\norm{F_X-TF_Y}\le(1+\sqrt2)\delta$. Right multiplication by $F_Y^\dagger$ preserves the norm.
\end{proof}
The block $H$ need not be unitary. Exchanging $X$ and $Y$ in the second filter means relabeling its gates at compilation time. No physical swaps are needed for this relabeling. It holds for arbitrary superpositions across all three groups. These groups form a direct sum in the one-particle sector. The result gives no general-purpose procedure for borrowing an arbitrary tensor factor in an unknown state.

\begin{figure}[!htbp]
\centering
\begin{tikzpicture}[x=1.195cm,y=0.66cm,font=\footnotesize]
\foreach \i in {1,...,5}{
 \draw[black!45] (\i,2.52) -- (\i,-.44);
 \node at (\i,2.91) {$X_{\i}$};}
\foreach \i/\j/\y/\n/\c in {1/2/1.94/4/ink,3/4/1.94/2/ink,2/3/.62/3/sea,4/5/.62/1/sea}{
 \draw[fill=\c!7,draw=\c,rounded corners=2pt] ({\i-.25},{\y-.48}) rectangle ({\j+.25},{\y+.48});
 \node[text=\c] at (\i,\y) {$+\n$};
 \node[text=\c] at (\j,\y) {$-\n$};
 \draw[\c,<-] ({\i+.24},\y)--({\j-.24},\y);}
\node[anchor=east] at (.52,1.94) {Odd};
\node[anchor=east] at (.52,.62) {Even};
\node[anchor=east] at (.52,-.9) {Sum};
\node[text=rust] at (1,-.9) {$+4$};
\foreach \i in {2,3,4,5} \node at (\i,-.9) {$-1$};
\node[anchor=center,font=\scriptsize] at (2.8,-1.69) {Phase angles in units of $\pi/5$};
\end{tikzpicture}
\caption{Isolating one mode using opposite phases. Each box applies opposite phase angles to the uniform modes of two groups, using a common set of other data ports. Boxes in a row run in parallel. For five groups the first mode receives $4\pi/5$ and the remaining four each receive $-\pi/5$. Increasing the number of groups brings the first phase closer to $\pi$ and all the others closer to zero, still in two rows.}
\label{fig:phase}
\end{figure}
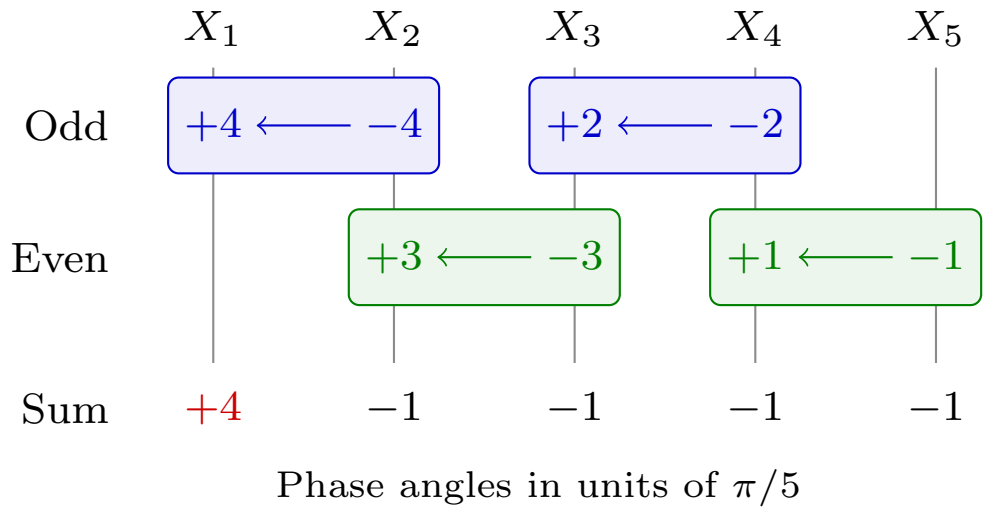

\subsection{Isolating a single mode}

Use $K_{\rm F}$ disjoint groups $X_1,\ldots,X_{K_{\rm F}}$, each of size $r$. On pair $(X_j,X_{j+1})$ implement Lemma~\ref{lem:pair} with
\begin{equation}
 \theta_j=\pi(K_{\rm F}-j)/K_{\rm F},\qquad 1\le j<K_{\rm F}.
\end{equation}
Schedule odd $j$ together and even $j$ together (Fig.~\ref{fig:phase}). Within one matching the errors combine by a maximum, because the operations act on disjoint mode sets. Between matchings they add, for a total of at most $8\delta$. A set $A$ used in the first matching may be reused in the second.

The ideal operations commute. The first uniform mode acquires phase angle $\pi-\pi/K_{\rm F}$. Each other uniform mode acquires $-\pi/K_{\rm F}$ by subtraction, and all orthogonal modes are fixed. The resulting operator differs from a sign flip on the first uniform mode by at most $\pi/K_{\rm F}$. The implementation of $\id-2\proj{u_{X_1}}$ therefore has error at most $16\rho^t+\pi/K_{\rm F}$ on the entire local code. With $\rho=9/10$ the error is bounded by
\begin{equation}
 \eps_{\rm coin}\le16(9/10)^t+\pi/K_{\rm F} .
 \label{eq:filtererr}
\end{equation}
 A sufficient port budget is $K_{\rm F}r[1+(q-1)t]$, which reserves more auxiliary modes than either matching alone needs.

\subsection{Changing basis for weighted coins}\label{sec:balance}
We must transform the prescribed axis $s$ to $u_{X_1}$ in shallow depth. A single root would reintroduce a depth cost logarithmic in $d$. Instead we use $r$ roots, with $4r\kappa\le d$.

\begin{lemma}[Equal-mass intervals]\label{lem:balance}\,\cert{balance}
Let $\norm{s}=1$, $p_i=|s_i|^2\le\kappa/d$, and $1\le r\le d/(4\kappa)$. Then there is a two-mode circuit $V$ mapping $s$ exactly to $u_{X_1}$ with $\mathcal{O}(d)$ gates and depth $\mathcal{O}(1+\log(d/r))$.
\end{lemma}
\begin{proof}
Choose an order of the ports with prefix weights $S_i$ satisfying $|S_i-i/d|\le\kappa/d$. When the discrepancy is positive, take a remaining weight at most $1/d$, and when negative take one at least $1/d$. Such an entry exists by the remaining total. Either choice is allowed at zero discrepancy. This rule preserves the bound by induction. The order specifies which wires the gates use.

For $1\le j<r$ take $b_j$ to be the first index with $S_{b_j}\ge j/r$, and set $b_0=0$, $b_r=d$. At boundary $b_j$ move the excess weight $e_j=S_{b_j}-j/r$ from $b_j$ to $b_j+1$. The excess is between zero and $p_{b_j}$. A two-mode rotation maps the two target amplitudes to nonnegative entries of squared magnitudes $p_{b_j}-e_j$ and $p_{b_j+1}+e_j$. It can be obtained by reducing the old pair and inverting a reduction of the desired pair. Consecutive thresholds are separated by at least four times the maximum allowed weight, so all boundary gates are disjoint.

Each interval now has weight $1/r$. The prefix bound and the overshoot give $|b_j-jd/r|\le2\kappa$. Thus every interval has length at most $d/r+4\kappa\le2d/r$. Reduce all intervals in parallel by Eq.~\eqref{eq:rot}, correcting any remaining singleton phases. Their representatives form $X_1$. The ordering and the choice of representatives only specify the gate labels. Every other mode remains part of the input space.
\end{proof}

\subsection{Explicit parameters and resource bounds}\label{sec:cost}
To implement Eq.~\eqref{eq:mix} deterministically, let $r=n^2$ with $n\ge2$ and label the modes by $(x,y)\in\mathbb Z_n^2$. For $b\in\{0,1\}$ use the four permutations
\begin{equation}
 (x,y)\mapsto(x+2y+b,y),\quad (x,y)\mapsto(x,y+2x+b)
 ,
 \label{eq:gg}
\end{equation}
their inverses, and the identity. All arithmetic is modulo $n$. The four maps and their inverses, counted with multiplicity, give the Margulis--Gabber--Galil adjacency matrix $A_8$ \cite{HLW}. The largest eigenvalue on the orthogonal complement of the uniform mode is at most $5\sqrt2$ and the least is at least $-8$. Thus $P=(\id+A_8)/9$ satisfies Eq.~\eqref{eq:mix} with $q=9$ and $\rho=9/10$, since $(1+5\sqrt2)/9<0.9$ and $7/9<0.9$.

For a vertex of degree $d$ choose
\begin{align}
 K_{\rm F}&=\lceil 2\pi/\eps\rceil,\qquad
 t=\left\lceil\frac{\log(32/\eps)}{\log(10/9)}\right\rceil,\nonumber\\
 B&=\max\{K_{\rm F}(1+8t),4\kappa\},\quad
 n=\left\lfloor\sqrt{d/B}\right\rfloor .
 \label{eq:choose}
\end{align}
If $n<2$ use the balanced reflection tree. Otherwise $r=n^2$ lies between $d/(4B)$ and $d/B$, so both the port budget and the hypothesis of Lemma~\ref{lem:balance} hold. Apply $V$, the two matchings, and $V^\dagger$. Apply a minus sign on every port to obtain the convention of Eq.~\eqref{eq:reflection}. The sign acts trivially on vacuum. Equation~\eqref{eq:filtererr} is at most $\eps$.

One round has depth at most $4+2+4=10$. We charge $8r$ gates to each splitter and at most $18r$ to the two permutation layers, a conservative budget of $34r$ gates. A phase filter therefore costs at most $20t+1$ layers and $(68t+1)r$ gates. There are two successive filters in each of two matchings. A change of basis costs at most $2+\lceil\log_2(2d/r)\rceil$ layers, allowing one layer each for boundary corrections and singleton phases. Including the inverse basis change and the final signs, we find
\begin{align}
 D_{\rm coin}&\le D_{\rm F}=80t+9+2\lceil\log_2(8B)\rceil,\label{eq:capdepth}\\
 G_{\rm coin}&\le 6d+2(K_{\rm F}-1)(68t+1)r+d\le24d .
 \label{eq:capgates}
\end{align}
Here $d/r\le4B$ and $K_{\rm F}r(1+8t)\le d$. For the size estimate, the boundary matching, the reductions and any singleton phases together cost at most $3d$ gates per change of basis. Moreover, $2(68t+1)\le17(1+8t)$. The exact branch obeys both bounds since $d<4B$. Summing over vertices and adding the shift gives at most $49m$ gates on an $m$-edge graph. The step depth is at most the maximum coin budget plus one.

In the approximate branch $d\ge4B$. Since $B\ge K_{\rm F}$ and $t=\mathcal{O}(1+\log K_{\rm F})$, both branches cost $\mathcal{O}(1+\log d)$ and $\mathcal{O}(1+\log B)$ in depth. The bound $B=\mathcal{O}(\kappa/\eps^2)$ gives the upper half of Eq.~\eqref{eq:depth}. For a superposition across vertices, the squared local errors add with weights equal to the squared norms of the local input components. The resulting operator error is bounded by the maximum over vertices. The same proof works after tensoring with a reference, or directly by invariance of the operator norm under tensoring with an identity. For $T$ successive steps, a telescoping sum gives total error at most $T\eps$.

\subsection{Finite parameters for the two constructions}
For the two-partition circuit of Appendix~\ref{app:short} the budget above its crossover is
\begin{align}
 D_{\rm 2P}(\kappa,\eps)
 &=16\log_2(1/\eps)\nonumber\\
 &\quad+2\log_2\max\{\kappa,1/\eps\}+\mathcal{O}(1).
 \label{eq:expansion}
\end{align}
For $\eps=2^{-b}$ with integer $b\ge2$ and $\kappa\le2$ the formula simplifies exactly to
\begin{equation}
 D_{\rm 2P}=42+18b .
 \label{eq:dyadic}
\end{equation}

To compare finite circuits we use a uniform axis and a complex axis at $d=40\,000$,
\begin{equation}
 s_j=\e^{i\alpha_j}\sqrt{\frac{1+0.9\cos\alpha_j}{d}},
 \quad \alpha_j=\frac{2\pi j}{d},\quad 0\le j<d .
 \label{eq:biascase}
\end{equation}

The second axis is normalized because the cosines sum to zero. Its largest squared amplitude is $1.9/d$. Both axes are covered by $\kappa=2$.

\section{The two-partition approximation}\label{app:short}

We derive a second implementation of Theorem~\ref{th:main} and a finite crossover with the balanced reflection tree. Appendix~\ref{sec:approx} uses repeated mixing on a fixed grid. Here two partitions of the data ports suffice. In this appendix $m$ and $n$ are local group and truncation sizes. The auxiliary graph that defines them may depend on the requested error. The graph on which the walker moves is still arbitrary.

\subsection{The depth budget}

For $0<\eps\le1/4$ take
\begin{align}
 K&=\lceil\pi/\eps\rceil,\quad h=\lceil\log_2(32/\eps^2)\rceil,\quad q=2^h,\nonumber\\
 a&=\lfloor\kappa-1\rfloor,\qquad L=\max\{K,a+2\},\nonumber\\
 c&=\begin{cases}
 \lceil\log_2 K\rceil,&\kappa=1,\\
 \lceil\log_2(L+a+2)\rceil,&\kappa>1.
 \end{cases}
 \label{eq:shortpars}
\end{align}
For every axis satisfying Eq.~\eqref{eq:cap}, the hybrid construction on $d\ge2$ ports has the logical coin budget for $H=\lceil\log_2d\rceil$
\begin{equation}
 D_{\rm hyb}=\min\{2H-1,D_{\rm 2P}\},
 \quad D_{\rm 2P}=8h-2+2c .
 \label{eq:shortbudget}
\end{equation}
A single port costs zero layers. A walk step adds one swap layer. We count arbitrary continuous one- and two-qubit gates and use no ancillary qubits. The first integer degree at which the second budget strictly beats the first is
\begin{equation}
 d_*=2^{4h-1+c}+1 .
 \label{eq:cross}
\end{equation}
Indeed, the comparison is $H>4h-1+c$. This compares two stated schedules. Earlier wins for a different circuit or an easy axis are possible.

\emph{Dependence on bias and accuracy.}
Equation~\eqref{eq:shortpars} gives $h=5+2\log_2(1/\eps)+\mathcal{O}(1)$ and $c=\log_2\max\{\kappa,1/\eps\}+\mathcal{O}(1)$. Substituting these into Eq.~\eqref{eq:shortbudget} gives Eq.~\eqref{eq:expansion}. For $\eps=2^{-b}$ and integer $b\ge2$ we have $h=5+2b$. Since $(4-\pi)2^b\ge3$,
\[
 2^{b+1}<K=\lceil\pi\,2^b\rceil\le 2^{b+2}-3 .
\]
When $1<\kappa\le2$, $L=K$ and $a+2\le3$. Hence $c=b+2$ throughout $1\le\kappa\le2$, including the uniform case. This gives Eq.~\eqref{eq:dyadic}.

\par\medskip
\noindent\begin{minipage}{\columnwidth}
\makeatletter\def\@captype{figure}\makeatother
\centering
\begin{tikzpicture}[x=1cm,y=1cm,font=\scriptsize,line cap=round]
\foreach \x/\lab/\colour in {0/Rows/ink,3.05/Columns/sea,6.1/Shared mode/rust}{
 \begin{scope}[shift={(\x,0)}]
 \node[font=\footnotesize\bfseries] at (1.01,2.14) {\lab};
 \foreach \k in {0,...,3}{
  \ifdim\x pt=0pt
    \filldraw[fill=ink!6,draw=ink!64,rounded corners=2pt] (.05,{.45*\k-.17}) rectangle (1.97,{.45*\k+.17});
  \else\ifdim\x pt<5pt
    \filldraw[fill=sea!7,draw=sea!65,rounded corners=2pt] ({.32+.46*\k-.18},-.23) rectangle ({.32+.46*\k+.18},1.58);
  \fi\fi}
 \ifdim\x pt>5pt
   \filldraw[fill=rust!6,draw=rust!60,rounded corners=2pt] (.05,-.23) rectangle (1.97,1.58);
 \fi
 \foreach \i in {0,...,3}\foreach \j in {0,...,3}{
    \fill[\colour] ({.32+.46*\j},.45*\i) circle(1.7pt);}
 \end{scope}}
\node at (2.53,.68) {$\cap$};
\node at (5.58,.68) {$=$};
\end{tikzpicture}
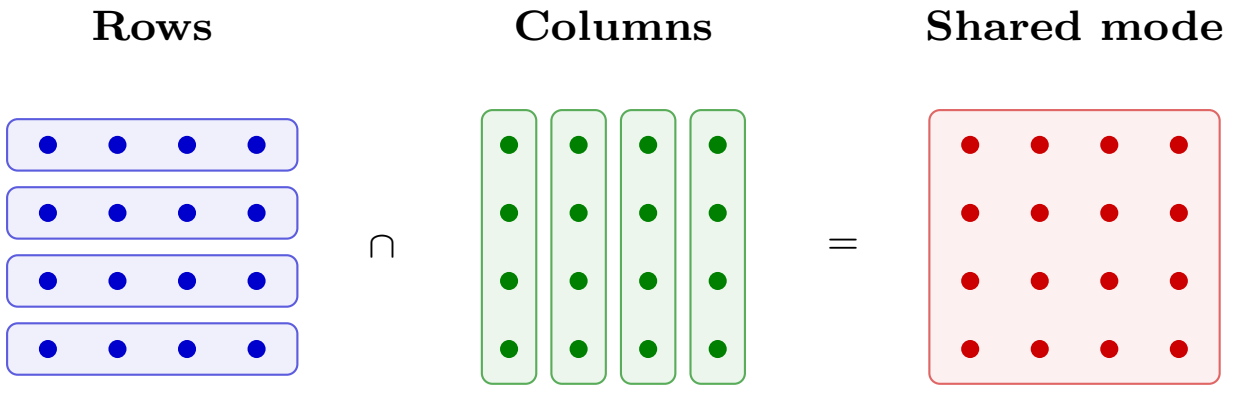
\caption{Two partitions of sixteen ports. Only a uniform amplitude vector belongs to both the row-constant and column-constant subspaces. In the general construction a sparse regular graph controls their overlap away from the uniform mode.}
\label{fig:partitions}
\end{minipage}\par\medskip

\subsection{An auxiliary graph and a commutator}

Figure~\ref{fig:partitions} illustrates the two subspaces in a complete grid. We next define them for the auxiliary graph used in the circuit.

\par\medskip
\noindent\begin{minipage}{\columnwidth}
\makeatletter\def\@captype{table}\makeatother
\caption{First strict depth advantage of the two-partition approximation over the balanced reflection tree, using Eqs.~\eqref{eq:shortpars}--\eqref{eq:cross}. Each entry gives the coin depth and the first degree. Both constructions incur the same shift. The $\kappa=2$ column also covers the complex example of Eq.~\eqref{eq:biascase}.}
\label{tab:cross}
\centering\small
\begin{tabular*}{\columnwidth}{@{\extracolsep{\fill}}rccc@{}}
\toprule
$\eps$ & Uniform & $\kappa=2$ & $\kappa=10$\\
\midrule
$1/4$   & $78,\ 2^{39}+1$ & $78,\ 2^{39}+1$ & $80,\ 2^{40}+1$\\
$1/8$   & $96,\ 2^{48}+1$ & $96,\ 2^{48}+1$ & $98,\ 2^{49}+1$\\
$1/10$  & $104,\ 2^{52}+1$ & $106,\ 2^{53}+1$ & $106,\ 2^{53}+1$\\
$1/100$ & $168,\ 2^{84}+1$ & $168,\ 2^{84}+1$ & $168,\ 2^{84}+1$\\
\bottomrule
\end{tabular*}
\end{minipage}\par\medskip

Suppose $d\ge d_*$. Choose $r=\lfloor d/(Lq)\rfloor$ and $m=qr$. As $2^c\ge L$, this gives $r\ge1$ and $Km\le Lm\le d$. By Marcus, Spielman and Srivastava \cite{MSS}, there is a $q$-regular bipartite multigraph on $r$ vertices per side whose normalized biadjacency matrix has second singular value at most
\begin{equation}
 \rho=2\sqrt{q-1}/q .
 \label{eq:radius}
\end{equation}
Cohen gives a deterministic polynomial-time construction \cite{Cohen}. This is classical preprocessing. The depth analysis assumes that the edges have been specified. The graph's parallel edges label distinct qubits.

Make $K$ disjoint groups of $m$ data ports each. Within each group, label the ports by the auxiliary edges. For each vertex on the left take the normalized uniform vector on its $q$ incident edges. These $r$ vectors are orthonormal. Their span is the row space $P$. The right vertices likewise specify the column space $Q$. The overlap matrix of the two bases is exactly the normalized biadjacency matrix. The uniform vector $u$ on all $m$ edges belongs to both spaces. After removing $u$, the norm of the projection from either space onto the other is at most $\rho$.

Index groups by $j=0,\ldots,K-1$. Define $S_0$ to cycle the copies of each row vector, $j\mapsto j+1\bmod K$, and to fix the row complement. Define $F$ to multiply the entire column space of group $j$ by
\begin{equation}
 z_j=\exp\!\left[\frac{i\pi(K-1-2j)}{2K}\right]
\end{equation}
and to fix its complement. Both operators fix unused modes. We implement
\begin{equation}
 A=F S_0 F^\dagger S_0^\dagger .
 \label{eq:comm}
\end{equation}
On the uniform group modes $u_j$, $A$ acts by $z_j/z_{j-1}$. The phase ratios are $-\exp(-i\pi/K)$ for $j=0$ and $\exp(-i\pi/K)$ otherwise. On their span the difference from $\id-2\proj{u_0}$ therefore has norm $2\sin(\pi/(2K))$.

On the orthogonal complement, work separately inside each group after deleting its uniform mode. Denote the remaining row and column projectors by $P'$ and $Q'$. Project the range of $Q'$ orthogonally onto $\ker P'$ and call the projector onto the resulting subspace $Q''$. The projection is injective on the original range since $\rho<1$. Moreover,
\begin{equation}
 \norm{Q'-Q''}_{\rm op}\le\rho .
\end{equation}
To see this, choose an orthonormal basis $y_i$ of the original range diagonalizing $Q'P'Q'$, with eigenvalues $\sigma_i^2\le\rho^2$. The vectors $(\id-P')y_i/\sqrt{1-\sigma_i^2}$ form an orthonormal basis of the new range. The corresponding pairs span mutually orthogonal planes or lines. The two line projectors in each plane differ in norm by $\sigma_i$.

Replacing $Q'$ with $Q''$ in $F$ gives an operator $F_0$ commuting with $S_0$ on this complement. The replacement costs at most $\max_j|z_j-1|\rho\le\sqrt2\rho$ in norm. Hence
\begin{align}
 \norm{A-\id}_{\rm op}
 &=\norm{F S_0-S_0 F}_{\rm op}\nonumber\\
 &\le2\norm{F-F_0}_{\rm op}\le2\sqrt2\rho .
 \label{eq:ortherror}
\end{align}
Both spaces are invariant. The overall error relative to the sign flip is the maximum of the two bounds. In particular this controls coherent inputs occupying all groups simultaneously.

\subsection{Loading the axis and accounting for the remainder}

Retain the $n=Lm$ largest weights of $s$ and normalize the restriction to obtain $s'$. The omitted mass $\mu$ obeys $\mu\le(d-n)/d<Lq/d$. The projector distance between $s$ and $s'$ is $\sqrt\mu$, by diagonalizing on their span. The lost accuracy for the reflection is thus at most $2\sqrt\mu$. The omitted qubits are still present and must receive the correct signs. Since $1-\mu\ge n/d$, each retained weight after normalization is at most $\kappa/n$.

For $\kappa=1$, parallel trees on $m$ sets of $K$ ports map $s'$ to $u_0$ in depth $c$, absorbing any phases. For general $\kappa$, order the retained weights as in Lemma~\ref{lem:balance} and let $P_i$ be the prefix sum in units of $1/n$. When the discrepancy $P_i-i$ is positive, take a next entry of size at most one, otherwise take one of size at least one. Induction now gives $-1\le P_i-i\le\kappa-1$. For each threshold $jL$, $1\le j<m$, let $b_j$ be the first index with $P_{b_j}\ge jL$ and take $k_j=\min(b_j,jL)$. Then
\begin{align}
 jL-a&\le k_j\le jL,\\
 P_{k_j-1}&\le jL\le P_{k_j+1}.
\end{align}
The second inequality uses $P_{jL+1}\ge jL$. With $k_0=0$ and $k_m=n$, each interval has between $L-a\ge2$ and $L+a$ ports. One disjoint layer of pair rotations on $(k_j,k_j+1)$ can therefore enforce every threshold exactly, transferring weight in either direction.

In this same layer reduce disjoint pairs strictly inside each interval by Eq.~\eqref{eq:rot}. An interval of length $b$ now has at most $2+\lceil(b-2)/2\rceil\le 2^{c-1}$ representatives of the prescribed vector. Reduce them to one in the remaining $c-1$ layers. This gives a unitary $V$ mapping $s'$ to $u_0$. Assign the auxiliary edge labels of group zero to these representatives when compiling the circuit. This choice changes no physical output labels. These reductions only describe what happens to the specified vector. The physical unitary retains all orthogonal inputs.

Since $d>q^4 2^c/2$ and $L\le2^c$,
\begin{equation}
 2\sqrt\mu< 2\sqrt2/q^{3/2}\le\eps^3/64 .
\end{equation}
The phase error is at most $2\sin(\eps/2)\le\eps-\eps^3/25$ by the alternating Taylor bound. For the other invariant subspace,
\begin{equation}
 2\sqrt2\rho\le\eps\sqrt{1-1/q}
 \le\eps-\eps/(2q).
\end{equation}
Since $2\sqrt2/q^{3/2}\le\eps/(2q)$, both margins cover the omission. Thus $-V^\dagger A V$ has operator error at most $\eps$ on the whole one-excitation subspace.

\subsection{Physical layers and gates}

A phase on the uniform mode of $q$ ports uses the balanced reflection tree of Appendix~\ref{app:exact}, replacing the center by $\id_2+(z_j-1)\proj{u_2}$ and omitting the other signs. All columns run in parallel. Thus $F$ has depth $2h-1$ and uses $Kr(2q-3)$ two-mode gates.

Let $T$ reduce all row vectors to their individual representatives in $h$ layers, using $Kr(q-1)$ two-mode gates. Write $C$ for the cyclic permutation of the corresponding representatives across groups. Then $S_0=T^\dagger C T$. Crucially,
\begin{equation}
 A=F T^\dagger\big[C(T F^\dagger T^\dagger) C^\dagger\big] T.
 \label{eq:relabel}
\end{equation}
For the bracketed unitary, replace each gate label $i$ inside the parentheses by $C(i)$. This realizes the entire conjugation with fixed input and output labels. No uncompensated wire permutation is free. The four copies of $T$ or its inverse and two copies of $F$ or its inverse have depth $4h+2(2h-1)=8h-2$. Both basis changes together add $2c$. The final minus sign on every mode can be folded into the last layer by multiplying its two-mode matrices by $-1$ and adding one-qubit signs on any idle wires. This fixes the vacuum.

The middle circuit uses fewer than $8Km$ gates. Each basis change has $n-m$ reductions and at most $m-1$ boundary corrections. Even allowing $d$ separate signs, the total is at most $11d$ gates, hence at most 23 gates per undirected edge on average including swaps. For $d<d_*$ use the balanced reflection tree. This proves Eq.~\eqref{eq:shortbudget} for all degrees. Since $h=\mathcal{O}(1+\log(1/\eps))$ and $c=\mathcal{O}(1+\log\max\{\kappa,1/\eps\})$, it also gives the upper bound in Theorem~\ref{th:main}.

\subsection{A finite test and the scope of verification}

To test the two-partition approximation below the crossover, keep $K=13$, $q=512$, $r=6$, $m=3072$ and $d=40\,000$. Use the explicit multiplicity matrix $78J_6+44\id_6$, with $J_6$ the all-ones matrix. Its row and column sums are $512$ and its normalized second singular value is $44/512$. For this test use all $40\,000$ weights in the basis change. A search over cuts satisfying the adjacent-pair constraint at thresholds $jd/m$ found intervals of length at most fourteen and at least two for both axes. Hence four layers suffice in each direction without truncation. This is a separate finite example. At this degree the hybrid construction selects the balanced reflection tree.

The gate lists for the uniform axis and Eq.~\eqref{eq:biascase} each have depth $78$ and $398\,706$ two-qubit gates. The final layer uses $3010$ and $1702$ additional one-qubit signs, respectively. Within each group the row and column spaces have a one-dimensional intersection. On the orthogonal complement of their sum the commutator is the identity. Thus $K(2r-1)=143$ input directions suffice for a full norm test. We orthonormalized these directions, applied $V^\dagger$ to each and compared all $40\,000$ output amplitudes of the physical schedule with the exact reflection. The largest singular value of the error was $0.24107336$ in both runs. An independent calculation on the singular planes gave error $0.21324540$ off the uniform modes. The dominant contribution was the phase chord $2\sin(\pi/26)$.

The Lean proofs for the repeated-filter approximation in Appendix~\ref{sec:approx} remain separate. For the two-partition approximation, the additional Lean files check the integer crossover formula and, for $K=13$, $q=512$, the cyclic phases and an error bound on the direct sum given the projection overlap and support hypotheses. They use a block estimate on the complement. The auxiliary graph theorem, the reduction to these hypotheses, truncation and the compilation of Eq.~\eqref{eq:relabel} are justified here analytically. The full two-partition depth bound has no end-to-end Lean certificate.

\section{The role of the one-excitation promise}\label{app:promise}

A walk starts in the single-particle sector. If it is initialized at a specified vertex in a superposition of that vertex's ports, a preparation cost is paid once. A depth bound for the repeated reflection need not describe this initialization. Here we compare the costs for the same axis $s$. Our lower bounds concern disjoint layers of gates on at most two qubits. Global interactions change the preparation model~\cite{Joshi}.

It is convenient to write $P_s=\proj s$. The selective sign $\id-2P_s$ equals $-R_s$ on $\HH_1^{(d)}$. A parallel layer of $Z$ gates changes the sign on that subspace and fixes the vacuum. This distinction matters when several blocks act coherently. For the full register we specify $F_s=\id_{2^d}-2P_s$, including the identity on all other excitation sectors.

\begin{prop}[Preparation]\label{prop:separation}\,\cert{prep}
Let $\tau=\max_j |s_j|^2$. From a product input, preparation of a state $\rho$ satisfying $\bra s\rho\ket s\ge0.9$ requires depth $D\ge\frac18\log_2(1/(50\,000\tau))$, allowing arbitrary discarded workspace.
\end{prop}
\begin{prop}[Full-register reflection]\label{prop:full}\,\cert{full}
With the same $\tau$ and $d\ge2$, an implementation of $F_s$ on the entire data register with error at most $\eps\le1/4$ and clean workspace requires
\begin{equation}
 D\ge \big\lceil\log_2\min\{d-1,(1-2\eps)/\tau\}\big\rceil.
 \label{eq:full}
\end{equation}
\end{prop}
For $\kappa(s)=\mathcal{O}(1)$ both tasks therefore require depth $\Omega(\log d)$.

The logarithmic upper bound for the full-register operation allows linear clean workspace. For example, the uniform axis in a degree-$d$ coin has $\tau=1/d$. Its reflection within the code has bounded depth at fixed positive error by Theorem~\ref{th:main}, even with zero ancillas.

\subsection{High-fidelity preparation}

We prove the preparation bound of Proposition~\ref{prop:separation} using only measurement statistics and the causal structure of the physical circuit. The constant $0.9$ is a convenient sufficient fidelity. The argument does not seek the optimal threshold.

Measure the $d$ output qubits in the computational basis. Let $X_i$ indicate occupation at $i$, $w_i=\mathbb E X_i$, $N_1=\sum_iX_i$ and $\mu=\mathbb E N_1$. Connect two distinct sites if their backward light cones intersect. Every closed neighborhood has size at most $B=4^D$, since a backward cone reaches at most $2^D$ inputs and each such input can affect at most $2^D$ output sites. Families with no edge between them have independent outcomes. Indeed, the corresponding measurement projectors pulled back to a product input have disjoint support. Unmeasured workspace is allowed.

Only neighboring pairs can contribute covariance, and each entry in row $i$ of the covariance matrix is at most $w_i$. Thus $\operatorname{Var}N_1\le B\mu$. The fidelity implies $\Pr(N_1=1)\ge0.9$. If $\mu>5B$, Chebyshev's inequality gives $\Pr(N_1=1)\le B\mu/(\mu-1)^2\le5/16$. Hence $\mu\le5B$.

Keep the set $S$ of sites with $w_i\le w_*=2000B\tau$. The target weight removed is at most $\tau\mu/w_*\le1/400$. Put $Z=\sum_{i\in S}X_i$ and $p=\Pr(Z=1)$. The restriction of $\ket s$ to the retained sites lies in the $Z=1$ event. By projecting a purification of the output onto the target and applying the triangle inequality to the retained and removed components,
\begin{equation}
 \sqrt{0.9}\le\sqrt{\bra s\rho\ket s}\le\sqrt p+1/20 .
\end{equation}
In particular $p>0.8$.

Work in the induced graph on $S$. Let $A_i$ be the event that $i$ is occupied and none of its neighbors is occupied. Let $R_i$ count occupied sites at distance greater than two from $i$, including disconnected sites. The event $A_i$ is independent of $R_i$. A radius-two ball contains at most $B^2$ sites, so $\Pr(R_i=1)\ge p-B^2w_*$. On $Z=1$ there is exactly one isolated occupation. Therefore
\begin{equation}
 \sum_{i\in S}\Pr(A_i,R_i=1)\ge p(p-B^2w_*) .
\end{equation}
This holds trivially if the right-hand side is negative. An outcome counted on the left has either exactly two occupied sites or an additional occupied site at distance two from $i$. The former contributes at most $2(1-p)$ to the sum. The latter contributes at most $\sum_i w_i B^2w_*$, since sites at distance two have disjoint cones. Combining the estimates gives
\begin{align}
 0.24 &< p^2-2(1-p)\nonumber\\
 &\le B^2 w_*(p+\mu)\le12\,000 B^4\tau .
\end{align}
This proves the claimed finite inequality. A tree of pair rotations starting with one excited site supplies the logarithmic upper bound.

\subsection{Action on the full register}

For $F_s=\id_{2^d}-2P_s$ fix any output wire $j$ and trace its backward cone. The cone contains $j$ itself in the fixed-label convention. Let $L$ be the missed data wires and $b=\sum_{i\in L}|s_i|^2\ge1-2^D\tau$. If $|L|<2$ or $b=0$, Eq.~\eqref{eq:full} follows directly. Otherwise choose $x$ to be the normalized restriction of $s$ to $L$ and $y$ a unit vector orthogonal to it on $L$. Use input $\ket+_j\ket x$ or $\ket+_j\ket y$, with remaining qubits zero. The two inputs have identical reduced states on the cone. The actual probability of observing $\ket-_j$ must agree.

The ideal output on the second input has no minus component. On the first input
\begin{equation}
 \bra-_j\bra x F_s\ket+_j\ket x=-b .
\end{equation}
Only the branch with $j$ empty contributes to $P_s$. Comparing the two projected norms gives $b\le2\eps$ and proves Eq.~\eqref{eq:full}. An exact upper bound follows by undoing a preparation tree, marking one computational string by a balanced conjunction tree with $\mathcal{O}(d)$ clean ancillary qubits, uncomputing and restoring the preparation \cite{Barenco}.

\section{From published circuits to hardware costs}\label{app:hardware}

We compare three implementations of the same local reflection. Throughout this appendix a logical layer permits arbitrary one- and two-qubit gates. A CZ layer counts only disjoint entangling gates after decomposition, with arbitrary one-qubit rotations available. Neither depth measures execution time. All new schedules below are circuit calculations without a hardware run.

\subsection{Multicontrolled reflection with independent weights}

The preparation in Ref.~\cite{Dub}, Eqs.~(5)--(7), acts on a separate register for each vertex. Write $w(B)=\sum_{j\in B}p_j$ for the mass in a branch of the binary preparation tree. The splitter of Ref.~\cite{Cruz}, Fig.~3, has a free parameter. For children $L,R$ of a branch with positive mass, set
\begin{equation}
 x=\frac{w(L)}{w(L)+w(R)},\qquad
 \ket{10}\longmapsto\sqrt{x}\ket{10}+\sqrt{1-x}\ket{01}.
 \label{eq:splitweighted}
\end{equation}
The ratio of leaf counts is recovered for uniform weights. If the denominator vanishes, use any fixed splitter. Final parallel one-qubit phases supply the phases in Sec.~\ref{sec:exactstep}. Conjugating a reflection about the initial string by this preparation works for every input. For the small-degree implementation in Eq.~(8) of Ref.~\cite{Dub}, one can instead insert the desired $d\times d$ reflection in the same embedding. A new compilation may change the gate count at fixed $d$.

The following derivation makes the conventions for empty registers and controlled gates explicit. A full local reflection $2\proj{s}-I$ assigns a minus sign to the vacuum. This sign is common on the walk space if all blocks have the same convention. To combine different implementations we require the vacuum to be fixed in each block. One can use $I-2\proj{s}$ followed by a $Z$ on every port. This implements $R_s$ on the local one-excitation subspace and fixes the vacuum.

For the weighted multicontrolled reflection let $H=\lceil\log_2 d\rceil$ and use a number-preserving loader $B$ with $B\ket{e_1}=\ket{s}$, where $\ket{e_j}$ excites port $j$. There are $d-1$ splitters in $H$ layers, each costing two CZ gates \cite{Johri,Tudor}. After $B^\dagger$, choose a target $j\ne1$ and apply $-I_2$ to it conditioned on port 1 being occupied and every other nontarget port being empty. Among the vacuum and the one-excitation states, only $\ket{e_1}$ acquires a minus sign. Restore $B$ and apply all local $Z$ gates.

This controlled operation belongs to $\mathrm{SU}(2)$ on its target. This detail permits use of Theorem~1 of Ref.~\cite{ZB} with $d-1\ge6$ controls, without assuming the same cost for a general multicontrolled $X$. Adding both trees to the controlled gate gives the following all-to-all CZ depth and count for $d\ge7$.
\begin{align}
 D_{\rm MC}^{\rm CZ}&\le 4H+8d-16,\nonumber\\
 G_{\rm MC}^{\rm CZ}&\le 4(d-1)+12(d-1)-32=16d-48.
 \label{eq:linearcz}
\end{align}
On a line, a sequential loader and Theorem~4 of Ref.~\cite{ZB} give $D_{\rm MC}^{\rm CZ}\le17d-13$ and $G_{\rm MC}^{\rm CZ}\le26d-66$. These depth expressions agree with those reported in Ref.~\cite{Dub}, which lists them from $d=5$. We use the cited large-control formulas only for $d\ge7$. Open controls only need local bit flips. The same controlled special unitary admits an exact polylogarithmic-depth circuit by Claudon \textit{et al.}~\cite{ClaudonMC} and an exact logarithmic-depth circuit by Theorem~3 of Ref.~\cite{Silva}. The latter paper treats general unitaries approximately, but its special-unitary construction here is exact.

\par\medskip
\noindent\begin{minipage}{\columnwidth}
\makeatletter\def\@captype{table}\makeatother
\caption{Entangling layers per coin with unrestricted connectivity. The first column of costs uses the published uniform budgets \cite{Dub}. Equation~\eqref{eq:linearcz} recovers that budget for independently weighted coins at $d\ge7$. The last two columns give our accounting for the balanced reflection tree and the two-partition approximation. At $d=40\,000$ the latter is the explicit test at $\eps=1/4$. The hybrid construction selects the tree at all listed degrees.}
\label{tab:coinCZ}
\centering\footnotesize
\begin{tabular*}{\columnwidth}{@{\extracolsep{\fill}}rrrr@{}}
\toprule
Degree & Ref.~\cite{Dub} & Balanced tree & Two-partition\\
\midrule
$3$ & $11$ & $6$ & ---\\
$8$ & $60$ & $10$ & ---\\
$64$ & $520$ & $22$ & ---\\
$1024$ & $8216$ & $38$ & ---\\
$40\,000$ & $320\,048$ & $62$ & $\le156$\\
\bottomrule
\end{tabular*}
\end{minipage}\par\medskip

\paragraph{Logical step budgets in Sec.~\ref{sec:step}.}
Consider a $d$-regular graph or a star with $d$ leaves, $d\ge7$, with Grover coins and full reversal. On the regular graph all vertices run the same circuit on disjoint registers. On the star only the center needs this circuit, since the leaf coins are identities. Both graphs therefore incur the depth of one $d$-port coin followed by a single reversal layer. To compare two fixed schedules in the logical gate model, retain $B^\dagger$, the controlled $-I_2$ above and $B$ as separate stages. Each splitter is a single two-qubit gate, giving $H$ layers for each tree. Use the CNOT layers of Ref.~\cite{ZB}, Theorem~1, for the middle stage. Arbitrary single-qubit gates between consecutive CNOTs on a wire can be folded into one of the adjacent two-qubit gates. Initial and final single-qubit gates, including the open controls and final signs, can be absorbed in the same way. All ports participate. This gives a budget of $8(d-1)-8$ logical layers for the central stage. One common SWAP layer completes the step. Substituting either alternative decomposition changes only the middle stage. The two basis changes and the shift together contribute logarithmic depth. Table~\ref{tab:coincomparison} gives asymptotic bounds for these alternatives because the cited bounds do not specify total logical layers for each degree. Ref.~\cite{Dub} reports entangling depths and uses a separate design for low-degree experiments.

\subsection{Counting the balanced reflection tree}

On the promised inputs the control on port 1 already certifies that every other port is empty. Dropping the redundant tests leaves a $Z$ on port 1. Commuting the all-port sign through $B$ gives
\begin{equation}
 R_s=B\left(\prod_{j=2}^{d}Z_j\right) B^\dagger
 \quad\text{on the one-excitation space}.
 \label{eq:unaryreflection}
\end{equation}
The physical expression on the right fixes the vacuum. Before combining gates it costs $2H+1$ logical layers when the splitter matrices absorb the phases. It matters here that $B$ preserves the one-excitation space on \emph{all} inputs in that space. Specifying a single column of a general preparation unitary would not justify dropping the controls.

Combining the two rotations next to the phase layer with the phases on their two ports gives the central pair in Eq.~\eqref{eq:exact}. The earlier unary reflection optimization in Ref.~\cite{Tudor} uses the same principle. The explicit two-mode matrix, counts at every degree and lower bounds let us compare with the approximate construction.

For clarity about the native gates, any $U\in U(2)$ on two modes is a real rotation surrounded by diagonal phases. For example, take $a,b$ to be the phases of $U_{11},-U_{21}$ (use 1 at zero) and choose $\cos\theta=|U_{11}|$, $\sin\theta=|U_{21}|$. Then
\begin{align}
 U&=\mathrm{diag}(a,b)
 \begin{pmatrix}\cos\theta&\sin\theta\\-\sin\theta&\cos\theta\end{pmatrix}
 \mathrm{diag}\left(1,\frac{\det U}{ab}\right).
\end{align}
The two sides have the same first column and determinant. The middle rotation uses two CZ gates \cite{Tudor}. Port phases are single-qubit gates. The resulting block acts as $1\oplus U\oplus\det U$ on the vacuum, one-excitation and two-excitation sectors of this pair. The walk promise allows this change on $\ket{11}$. It agrees exactly with Appendix~\ref{app:exact} on the vacuum and walk space. An additional CZ cancels the last sign when $\det U=-1$ if that extension is required.

For $d\ge2$ the balanced reflection tree therefore uses
\begin{align}
 D_{\rm tree}^{\rm CZ}&=4H-2,&
 G_{\rm tree}^{\rm CZ}&=4d-6 .
 \label{eq:treecz}
\end{align}
A single port costs zero gates. On a linear array reduce both halves from the outer ends to the middle, reflect on adjacent ports and undo. This uses the same gate count with CZ depth $4\lceil d/2\rceil-2$. These expressions are schedule costs. Particular matrices can admit cancellations.

The difference between two extensions is visible at degree three. Six CZ gates suffice on a line for the walk. To realize the \emph{entire} eight-dimensional matrix in Eq.~(8) of Ref.~\cite{Dub}, strip the phases and rotate the axis to $\ket{010}$ with two adjacent real splitters. Apply $Z_1 Z_3\,{\rm CZ}_{12}\,{\rm CZ}_{23}$ and undo. This diagonal flips just $\ket{100}$ and $\ket{001}$. The circuit costs $4\cdot2+2=10$ CZ gates. We checked all eight columns on 1007 axes, including vanishing weights. The largest numerical operator error was below $3.2\times10^{-15}$. Ref.~\cite{Dub} reports 11 and 19 entangling layers for its degree-three uniform coin with unrestricted and heavy-hex connectivity, respectively.

\subsection{Entangling depth of the two-partition approximation}

At $\eps=1/4$ and $\kappa\le2$, Eq.~\eqref{eq:shortpars} gives $K=13$, $q=512$, $h=9$ and $c=4$. The two changes of basis contribute eight layers, the four row trees contribute 36 and the two column phases contribute 34. Only the first contribution depends on the weight loading. Replacing the multicontrolled gate in a different circuit cannot reduce the cost of the row and column operations.

Every two-mode layer, including the swaps in the repeated-filter approximation, costs at most two CZ layers on the walk subspace. Single-qubit phases add no entangling depth. Thus $D_{\rm 2P}^{\rm CZ}\le 16h-4+4c$, $D_{\rm F}^{\rm CZ}\le 2D_{\rm F}$ and the hybrid construction uses at most $2D_{\rm hyb}$ CZ layers per coin. Table~\ref{tab:coinCZ} uses this convention. In the $40\,000$-port example, the balanced reflection tree has $159\,994$ CZ gates in 62 CZ layers. Applying the same accounting to the $398\,706$ pair gates in Appendix~\ref{app:short} gives at most $797\,412$ CZ gates in at most 156 CZ layers. These are counts before routing. Multiplying both logical depth budgets by two leaves their strict crossover unchanged. At the first winning degree even a star needs $2(2^{39}+1)$ work qubits. There is no inference of a near-term advantage from the asymptotic separation.

\begin{table*}[tb]
\caption{Circuits for the three biological graphs in Figs.~2--4 of Ref.~\cite{Dub}. All groups use its order $CS_{1/2}$ and uniform coin for the comparison. The first group reports the transpiled IBM circuits of their Table~1. $D_1,D_7$ are total entangling depths for one and seven steps. Every $G$ is a CZ count per step. The remaining groups give our derived schedules, with $D$ counting CZ layers per repeated step excluding preparation. For the line we also give total depth budgets including four layers to prepare the seed. Different compilers, placements and extensions outside the walk space preclude a direct performance ratio.}
\label{tab:devices}
\centering\begingroup\small
\setlength{\tabcolsep}{2.4pt}
\begin{tabular*}{\textwidth}{@{\extracolsep{\fill}}rrr@{\quad}rrr@{\quad}rr@{\quad}rrrr@{\quad}rr@{}}
\toprule
\multicolumn{3}{c}{Graph} & \multicolumn{3}{c}{IBM, Ref.~\cite{Dub}} &
\multicolumn{2}{c}{All-to-all} & \multicolumn{4}{c}{Line} &
\multicolumn{2}{c}{Synthetic heavy-hex}\\
\cmidrule(lr){1-3}\cmidrule(lr){4-6}\cmidrule(lr){7-8}\cmidrule(lr){9-12}\cmidrule(lr){13-14}
$|V|$ & $m$ & Qubits & $D_1$ & $D_7$ & $G$ & $D$ & $G$ & $D$ & $G$ & $D_1$ & $D_7$ & $D$ & $G$\\
\midrule
11&12&24&36&223&165&8&62&16&106&20&116&20&100\\
15&18&36&52&264&286&8&96&20&184&24&144&26&216\\
17&20&40&45&287&322&8&108&24&256&28&172&32&204\\
\bottomrule
\end{tabular*}
\endgroup\end{table*}

\subsection{Routing the three experimental graphs}

We compile the partial shift $CS_{1/2}$ of Eq.~\eqref{eq:shiftpartial} for comparison with Ref.~\cite{Dub}, as well as $S_1C$. Each shift uses two CZ layers with direct connectivity on the walk space. For $\Delta\ge2$ a balanced reflection tree step including either shift therefore costs $2\lceil\log_2\Delta\rceil$ logical layers or $4\lceil\log_2\Delta\rceil$ CZ layers. An exact SWAP on the full two-qubit register would cost three. A step on a graph of maximum degree three therefore costs at most eight CZ layers and $2n_2+6n_3+2m$ CZ gates before routing, where $n_j$ counts degree-$j$ vertices.

We transcribed the three edge sets from Ref.~\cite{Dub}. Their degree counts $(n_1,n_2,n_3)$ are $(4,1,6)$, $(3,3,9)$ and $(5,1,11)$. The path layouts in the Supplemental Material place the ports of each vertex consecutively. Route opposite directions next to one another in $b=2,3,4$ layers of disjoint nearest-neighbor exchanges, respectively, shift, then reverse the routing. Each one-way route uses $s=11,22,37$ exchanges. This costs $8+4b$ CZ layers and $4s$ additional CZ gates per step. The three seeds have degree three. Preparing one excitation and two successive splits adds at most four CZ layers once. This gives the line columns in Table~\ref{tab:devices}.

We also routed on three synthetic heavy-hex patches with exactly $2m$ sites. A seeded search assigns arcs to sites. We use shortest paths and pair fusion as described in Appendix~\ref{app:empirical}. The patches, placements and search are supplied with the code. Routing differs between the two step conventions. For $S_1 C$ the three synthetic patches give depths $18,26,34$ and counts $100,222,202$. The path schedules apply to either order without changing their budgets. The path and patch heuristics prioritize different operations. We claim no optimal routing.

For each graph and topology we compared both orders with directly assembled matrices on the vacuum and every one-excitation input. The tests included uniform, complex, sparse and single-port axes. All numerical discrepancies were below $6\times10^{-15}$ in operator norm. We kept the same general schedules for all weights. Ref.~\cite{Dub} used symmetry postselection on IBM devices. The unitary comparisons in this appendix omit calibration, noise, readout and postselection. Appendix~\ref{app:application} treats vertex readout and a separate phase-flip model.

\section{Routing and phase discrimination}\label{app:application}
We separate the routing of a fixed unitary from the choice of axes for a particular decision task. Both experiments concern the exact tree on small graphs.
We use the graphs in Figs.~2--4 of Dubovitskii \textit{et al.} \cite{Dub}. They have $11$, $15$ and $17$ vertices, respectively, and maximum degree three. We follow their step convention in this section,
\begin{equation}
 U_\alpha=C S_\alpha,\qquad
 S_\alpha\big|_{\{u,v\}}=\sqrt{\alpha}\,X+i\sqrt{1-\alpha}\,\id_2 ,
 \label{eq:shiftpartial}
\end{equation}
where $X$ exchanges the two directions of an edge. In Eq.~\eqref{eq:walk} the coin acts first. Here the shift acts first. The device executions were reported in Ref.~\cite{Dub}. Our comparisons use circuit schedules and numerical simulations.

\subsection{Compiling the same walk}

At degree three the balanced tree couples two ports, reflects on a second pair and undoes the first rotation. Three choices of the shared port and two choices of the repeated neighbor give six decompositions of the same coin. This freedom costs no extra layers on a fully connected device, but changes the distances traversed on a sparse device.

We place the $2m$ arc qubits on synthetic heavy-hex patches with exactly $2m$ sites. We count controlled-$Z$ (CZ) layers, allowing local rotations between them. Each two-mode block uses two CZ gates on the walk subspace (Appendix~\ref{app:hardware}). All three methods optimize placement. The first fixes a canonical tree order. A stronger control draws an independent order per vertex at the start of each trial and holds it fixed during placement. The joint search also changes orders during placement. All share the router and iteration limits. Appendix~\ref{app:empirical} gives the protocol and independent checks.

\begin{table}[!htbp]
\caption{Seven complete steps with $\alpha=1/2$ and uniform axes, including seed preparation and the final coin. Entries give minimum CZ depth over 24 trials per method and graph. The last column gives the fractional reduction from random to joint. The published IBM circuits in Table~\ref{tab:devices} use different compilation conditions.}
\label{tab:joint}
\centering\small
\begin{tabular*}{\columnwidth}{@{\extracolsep{\fill}}rrrrr@{}}
\toprule
Qubits & Fixed & Random & Joint & Reduction\\
\midrule
24&132&116&98&15.5\%\\
36&160&148&144&2.7\%\\
40&166&144&142&1.4\%\\
\bottomrule
\end{tabular*}
\end{table}

The median depths of the random and joint searches are $(137,122)$, $(206,182)$ and $(208,186)$, in order of increasing graph size. Their best depths differ by as few as two layers (Table~\ref{tab:joint}). For the depth-selected schedules, CZ counts fall from $694$ to $560$, $1240$ to $1100$ and $1390$ to $1104$. The search optimized a combination of depth and gate count before final fusion. The search is heuristic.

\subsection{A phase visible through interference}

At each published seed $s$, two neighbors $a,b$ are joined by an edge. A controller chooses a sign with equal probability and multiplies the component of the reflection axis at $a$ pointing toward $b$ by $+i$ or $-i$. All other amplitudes in the axes and launch are real and nonnegative. The sign is fixed throughout a trial. The decoder knows the graph, the marked port and both models, and receives only the final vertex from each independent run. The task is to infer the sign. We introduce this diagnostic on the published topologies. It does not test a biological hypothesis.

Let $\lambda_{su}$ be the launch probability on the port pointing from $s$ toward $u$, independent of the coin weights. At half shift, after the first step, the amplitudes on the two directions of the closing edge are $\pm i r_a$ and $r_b$, where
\begin{equation}
 r_a^2=2\lambda_{sa}p_{as}p_{ab},\qquad
 r_b^2=2\lambda_{sb}p_{bs}p_{ba}.
\end{equation}
The second shift gives probabilities $(r_b\mp r_a)^2/2$ and $(r_b\pm r_a)^2/2$ on the two ports. No other port probability depends on the sign at this stage. The last coin preserves the total at each vertex. Hence the total variation distance between the two vertex laws is
\begin{align}
 {\rm TV}(P_+,P_-)&=\tfrac12\sum_v|P_+(v)-P_-(v)|\nonumber\\
 &=4\sqrt{\lambda_{sa}\lambda_{sb}p_{as}p_{ab}p_{bs}p_{ba}} .
 \label{eq:visibility}
\end{align}

\par\medskip
\noindent\begin{minipage}{\columnwidth}
\makeatletter\def\@captype{figure}\makeatother
\centering
\begin{tikzpicture}[x=1cm,y=1cm,font=\scriptsize,line cap=round]
\foreach \x/\y/\a/\b in {.28/.44/.02/.10,2.4/.44/2.68/.10,1.34/2.10/1.34/2.51}{
  \draw[black!35,thick] (\x,\y)--(\a,\b);
  \fill[black!35] (\a,\b) circle(1.7pt);}
\draw[sea,very thick,->] (1.34,2.1)--(.37,.58);
\draw[sea,very thick,->] (1.34,2.1)--(2.31,.58);
\draw[rust,thick,->] (.38,.52)--(2.22,.52);
\draw[ink,thick,->] (2.28,.36)--(.46,.36);
\node[rust] at (1.34,.83) {$\pm i r_a$};
\node[ink] at (1.34,.11) {$r_b$};
\foreach \x/\y/\lbl in {.28/.44/a,2.4/.44/b,1.34/2.10/s}{
 \fill[black!85] (\x,\y) circle(5.5pt);
 \node[white] at (\x,\y) {$\lbl$};}
\foreach \i/\q/\a/\b in {0/24/0.222/0.395,1/36/0.148/0.351,2/40/0.148/0.351}{
 \pgfmathsetmacro{\yy}{1.90-.74*\i}
 \node[anchor=east] at (3.64,\yy) {\q};
 \fill[ink!76] (3.68,{\yy+.025}) rectangle ({3.68+9.1*\a},{\yy+.24});
 \fill[sea] (3.68,{\yy-.24}) rectangle ({3.68+9.1*\b},{\yy-.025});
 \node[anchor=west,text=ink] at ({3.68+9.1*\a},{\yy+.14}) {\a};
 \node[anchor=west,text=sea] at ({3.68+9.1*\b},{\yy-.13}) {\b};}
\fill[ink!76] (3.49,2.39) rectangle (3.69,2.56);
\node[anchor=west] at (3.72,2.475) {Uniform};
\fill[sea] (5.33,2.39) rectangle (5.53,2.56);
\node[anchor=west] at (5.56,2.475) {Weighted};
\end{tikzpicture}
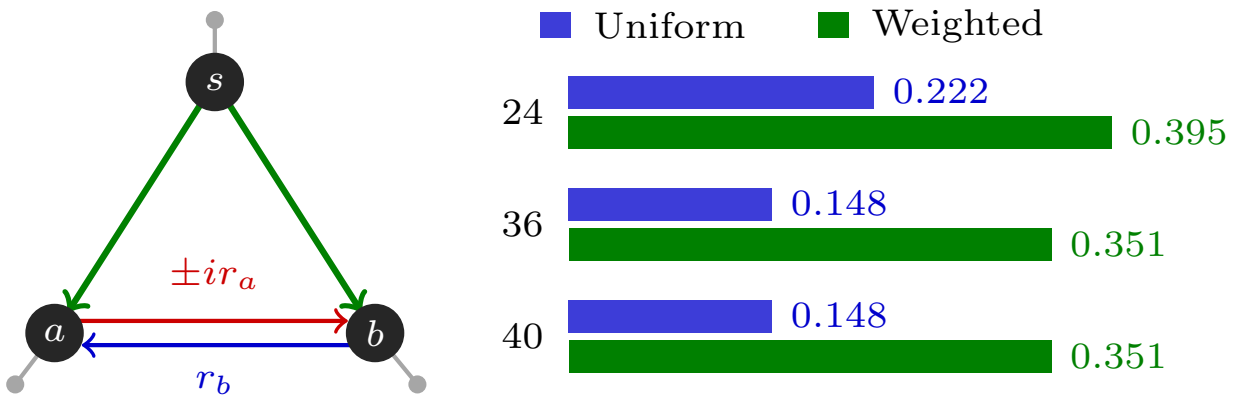
\caption{The two paths meet on the closing edge. The sign is applied to only one directed component of the coin at $a$. The bars give the two-step sign contrast at $\alpha=1/2$ for the three topologies, labeled by qubit count. For each graph the two circuits use the same entangling layout.}
\label{fig:phaseprobe}
\end{minipage}\par\medskip

Equation~\eqref{eq:visibility} gives an analytic choice of weights. At a vertex of degree $d_v$ the product of two designated probabilities under cap $\kappa$ is at most $\min\{1/2,\kappa/d_v\}^2$. Both probabilities can reach that common value because the remaining mass fits on the other ports. With $\kappa=4/3$, a three-port vertex thus uses $(4/9,4/9,1/9)$ and a two-port vertex uses $(1/2,1/2)$. Give each triangle edge score four and every other edge score one, then normalize separately at each vertex. This rule simultaneously attains all three maxima, including the launch under the same cap. It maximizes the two-step contrast for this protocol. We make no such optimality assumption for later times or for the shot count.

The contrast rises from $0.222$ to $0.395$ on the smallest graph and from $0.148$ to $0.351$ on the other two (Fig.~\ref{fig:phaseprobe}). A process that dephases all arcs after each shift and each coin retains the arrival direction. Its transition matrices are the entrywise squared moduli of the two operators, which are identical for the two signs. Its contrast is therefore zero at every time. We checked this control for every seed and one marked direction per edge, a total of 742 cases.

\subsection{Cost at fixed decision error}

Write $D_{\rm CZ}$ for the compiled entangling depth of one run, including launch. Let $n_{.05}$ be the fewest independent runs giving at most $5\%$ mean error under the optimal equal-prior decision rule. We minimize the product
\begin{equation}
 \mathcal C=D_{\rm CZ}\,n_{.05}.
 \label{eq:taskcost}
\end{equation}
This counts sequential entangling layers across shots. It excludes readout, reset, classical processing and calibration. For every choice of weights we search the same eight step counts $T=2,\ldots,9$ and 19 values $\alpha=0.05,0.10,\ldots,0.95$. For each graph and $T$ we reuse the same routed layout across all settings. As only the vertex is measured, we omit the final coin and remove gates whose inputs must be empty. Table~\ref{tab:joint} requires a complete walk state.

\begin{table}[!htbp]
\caption{Minimum total CZ depth $\mathcal C$ at $5\%$ mean error. Launch and coins independently use the uniform or score-four distribution. A label names what is weighted. Each column has its own optimized time and shift. The last column expands the product $D_{\rm CZ}\times n_{.05}$.}
\label{tab:ablation}
\centering\small
\begin{tabular*}{\columnwidth}{@{\extracolsep{\fill}}rrrrr@{}}
\toprule
Qubits& Uniform&Launch only&Coins only&Both\\
\midrule
24&174&174&116&$46\times2=92$\\
36&420&336&198&$84\times2=168$\\
40&336&384&168&$64\times2=128$\\
\bottomrule
\end{tabular*}
\end{table}

Weighting only the coins lowers $\mathcal C$ by $33.3\%$, $52.9\%$ and $50.0\%$ at fixed uniform launch (Table~\ref{tab:ablation}). The mechanism differs across graphs. On the 40-qubit graph the minimizing uniform and coin-weighted settings both use five steps and depth $84$. The reduction comes entirely from needing two shots instead of four. On the 36-qubit graph the depth falls from $84$ to $66$ and the shot count from five to three.

Allowing both coin families to optimize over the same two launches yields ratios of $1.89$, $2.00$ and $2.63$ in favor of the weighted coins. On the middle graph a weighted launch alone already reduces the uniform-coin cost from $420$ to $336$. The ratio $420/168=2.50$ includes this effect.

\subsection{Sensitivity and scope}

We tested one ideal minimizer per setting under independent phase flips after each routed pair block, keeping the schedule fixed and updating the likelihoods for the known noise model. At flip probability $0.005$ per participating qubit, the uniform costs become $348$, $840$ and $756$. Weighting both launch and coins gives $230$, $504$ and $320$. Weighting the coins alone now ties the uniform setting on the smallest graph. This model isolates dephasing and omits leakage, readout, idle errors and errors internal to a pair block.

A constructed family illustrates why stronger bias can help. In this example $m$ denotes an axis probability. Attach six private leaves to each of $a$ and $b$ and leave the seed with degree two. Each hub gives probability $m$ to the seed and $m$ to the other hub. The remaining mass is spread uniformly over its leaves. The launch is balanced. Equation~\eqref{eq:visibility} gives $\mathrm{TV}=2m^2$. At two steps and half shift, $m=1/8,1/4,4/9$ require $386,52,10$ shots, respectively. If every setting optimizes $T$ and $\alpha$ on the same grid, the minima of $Tn_{.05}$ are $111,27,8$ walk steps. These figures exclude routing. The last setting uses eight steps and one shot with ideal error $0.04988$, close to the threshold. This family rewards concentrating amplitude on a known triangle. Direct access to the marked phase would change the inference problem.

\section{Numerical methods for the walk experiments}\label{app:empirical}

\subsection{Scheduling and circuit checks}

We used the edge lists from Appendix~\ref{app:hardware} and the ordered triples $(s,a,b)=(7,1,6),(4,9,13),(11,1,7)$ in the vertex numbering of Figs.~2--4 of Ref.~\cite{Dub}. The 24, 36 and 40 sites respectively form patches of a subdivided honeycomb lattice. Each remote two-mode interaction moves its endpoints along a shortest path until adjacent and reverses the routing afterwards. We schedule longer paths first within each logical layer. After restoring the labels we combine consecutive operations on the same pair whenever no intervening operation on either wire prevents fusion. We assign the resulting gates to the earliest compatible CZ layers. The two-CZ convention applies even to a routed exchange. This preserves the vacuum and one-excitation subspace. Arbitrary permutations at readout and device-specific pulse cancellations could change the costs.

The optimization in Table~\ref{tab:joint} extends the fixed placements of Table~\ref{tab:devices}. The earlier table reports budgets for individual steps. The new comparison optimizes a repeated step and compiles the full sequence including initialization, allowing fusion across steps. A simulated annealing search starts from the same reference placement for each method and also tries shuffled placements. It uses a sum of squared interaction distances as a preliminary cost. The retained score before fusion is 40 times the pair depth plus the number of pair gates. The joint search replaces one fifth of proposed placement moves in expectation by tree-order proposals. Equal iteration budgets need not give equal search times.

For each of 216 candidates we checked the unfused step, the seven-step operator, the complete initialized circuit at seven steps and the vertex readout at seven and nine steps. The operator tests use every arc input. For each selected schedule we also verified the pair decompositions using their full four-dimensional matrices, then tested the circuit on the specified sector with uniform axes, both phase settings with weighted axes and five additional complex axes per graph. The maximum discrepancies were below $10^{-11}$. For the readout experiment, at each $T$ we choose the lowest depth across all 72 saved candidates for that graph, breaking ties first by CZ count. The phase and weight settings change angles only. We test the minimizing schedules against direct evolution including initialization for each sign. All these comparisons are in double precision.

\begin{table}[tb]
\caption{One minimizing schedule for each setting of Table~\ref{tab:ablation}. The first score specifies the launch and the second specifies every coin. Scores refer to the triangle edges relative to score one outside. Error is the directly enumerated $E_n$ in percent. Some shifts tie.}
\label{tab:decision}
\centering\small
\begin{tabular*}{\columnwidth}{@{\extracolsep{\fill}}rcrrrrr@{}}
\toprule
Qubits&Scores&$\alpha$&$T$&$D_{\rm CZ}$&$n$&Error (\%)\\
\midrule
24&$1,1$&0.45&5&58&3&4.16\\
  &$4,1$&0.40&5&58&3&4.16\\
  &$1,4$&0.25&5&58&2&4.94\\
  &$4,4$&0.30&4&46&2&4.96\\
\midrule
36&$1,1$&0.50&5&84&5&4.14\\
  &$4,1$&0.55&5&84&4&4.24\\
  &$1,4$&0.35&4&66&3&3.85\\
  &$4,4$&0.25&5&84&2&4.40\\
\midrule
40&$1,1$&0.40&5&84&4&4.97\\
  &$4,1$&0.35&4&64&6&4.74\\
  &$1,4$&0.25&5&84&2&4.96\\
  &$4,4$&0.35&4&64&2&4.83\\
\bottomrule
\end{tabular*}
\end{table}

\subsection{Decision rule and independent check}

Let $P,Q$ denote the two possible node distributions. For $n$ independent repetitions with a common hidden sign, the minimum average error is
\begin{equation}
 E_n=\frac12\sum_{\mathbf v\in V^n}
 \min\left\{\prod_{i=1}^nP(v_i),\prod_{i=1}^n Q(v_i)\right\}.
 \label{eq:bayes}
\end{equation}
This follows by choosing the larger likelihood for each outcome string. The required shot count is the smallest $n$ with $E_n\le0.05$. It is a property of the specified models. Estimating an experimental success probability with a confidence interval would require repeated trials.

For $A=\sum_v\sqrt{P(v)Q(v)}$, Cauchy--Schwarz on the difference of the two product laws gives $\mathrm{TV}\le\sqrt{1-A^{2n}}$. Also $E_n\le A^n/2$. These bounds allow us to skip settings that cannot improve the current score. For the other settings, each summand in Eq.~\eqref{eq:bayes} before the factor $1/2$ can be written as
\begin{equation}
 \prod_i\sqrt{P(v_i)Q(v_i)}
 \exp\left(-\tfrac12\left|\sum_i\log\frac{P(v_i)}{Q(v_i)}\right|\right)
\end{equation}
on the common support. Rounding each log ratio to a grid of spacing $h'$ introduces at most $nh'/2$ uncertainty in the sum. We convolve the rounded distributions, bound the two sides of the threshold and refine the grid as needed. Terms with absolute log ratio above the numerical cutoff are bounded by a union bound. Numerical roundoff is separate from the grid bound.

We directly enumerated the outcome strings for all twelve selected settings at $n$ and $n-1$ (Table~\ref{tab:decision}). A second implementation recomputed the two vertex laws using arc-indexed amplitudes and evaluated Eq.~\eqref{eq:bayes} by sorting likelihood ratios of half strings. Given a reported minimum $\mathcal C_*$, it tested $\lfloor(\mathcal C_*-1)/D_{\rm CZ}\rfloor$ shots at each of the $3\times4\times8\times19=1824$ grid points. All such errors exceeded $5\%$. Since $E_n$ cannot increase when another observation is available, this independently rules out every strictly cheaper point within the saved layouts and grid.

With $\alpha=1/2$ fixed and only $T$ tuned, the minima for uniform launch and coins are $174,420,384$ and those with both weighted are $136,240,230$. For the noise study we update a one-excitation density matrix. After each compiled pair block, including routing exchanges, each participating qubit independently undergoes $Z$ with probability $r$ in $\{0,0.001,0.005,0.01\}$. The decoder uses the resulting laws at the selected settings, without postselection.

\subsection{Two hubs with private leaves}

With $d-2$ private leaves at each hub there are $4d-2$ arc qubits. At $T=2$ and $\alpha=1/2$ the two hub probabilities are $m(1-m)/2$ and $m(1+3m)/2$, interchanged by the sign. Conditional on $k$ hub hits, the brighter hub appears with probability $(1+3m)/(2+2m)$ per hit. We average the binomial majority-vote error, with random ties, over $k\sim\mathrm{Binomial}(n,m(1+m))$.

For later times symmetry exchanges the two hubs and their respective leaf groups. Each group has a uniform conditional distribution. The difference of the two hub counts and the difference of the two leaf-group counts are sufficient statistics. We convolve their joint law on an integer lattice and compare it with its sign reversal. At $d=8$ the settings minimizing the number of walk steps for $m=1/8,1/4,4/9$ have $(\alpha,T,n)=(0.95,3,37),(0.85,3,9),(0.30,8,1)$, respectively. Their caps are $1,2,32/9$. Keeping $m=4/9$ as $d$ increases would make the cap grow with $d$.

\section{Coupling distinct walk registers}\label{app:interactions}

This example specifies which part of the one-walker analysis survives an interaction. Give each of $k$ distinguishable walkers a separate two-edge star, with one excitation on its four arc qubits. Encode $\ket{0}_L$ and $\ket{1}_L$ by the two outgoing hub arcs. The leaf coins are identities. Equation~\eqref{eq:star} returns the excitation to this pair after two steps and applies its central coin. Thus a single register takes four data qubits, and two steps implement one reflection on the logical qubit. A separate register can remain entangled with it throughout.

\paragraph{Single-qubit gates.}
Write $q=1/\sqrt2$, and, for $|a|=1$, define
\begin{equation}
 R(a)=2\bigl(q(1,a)^{\mathsf T}\bigr)
           \bigl(q(1,a)^{\mathsf T}\bigr)^\dagger-I
     =\begin{pmatrix}0&\bar a\\a&0\end{pmatrix}.
\end{equation}
For $s=(\cos(\pi/8),-\sin(\pi/8))^{\mathsf T}$ the identities
\begin{align}
 R(i)R_s&=iH,\\
 R(a)R(1)&=\bar a\,\mathrm{diag}(1,a^2)
\end{align}
implement a Hadamard and, for $a=\exp(i\pi/8)$, a $T$ gate up to global phases. Repeating the same reflection twice gives an idle operation. Four synchronous walk steps therefore suffice for any layer of these single-qubit gates. Here $T$ denotes the phase gate only in this appendix. The identities follow by multiplying two-by-two matrices.

\paragraph{An additional interaction.}
Apply a physical controlled-$Z$ to the two logical-one ports of distinct registers when the walkers have returned to their hubs. Its phase is $-1$ precisely when both logical bits equal one. This action preserves the tensor product of the codes.
Conjugation on the target by $H$ gives a controlled-NOT. The usual universality theorem for $H$, $T$ and controlled-NOT~\cite{boykin} gives a universal gate set on $4k$ arc qubits with constant depth overhead per logical gate layer. No additional qubits are required by the encoding beyond the four per star. The construction permits independently programmed axes and interactions between any selected disjoint pairs of registers.

The distinction between the two spaces is essential. One excitation shared among $4k$ arcs spans $4k$ states. One excitation in each of $k$ separate stars gives $2^k$ logical basis states at the hubs. Without the additional interactions, a product input would remain a product across registers. With interactions the encoding can reproduce an arbitrary quantum circuit. For instance, an efficient classical sampler for all such ideal joint outputs within total variation distance $1/10$ would put BQP in BPP by amplifying a decision circuit before encoding it and sampling its answer bit. This is a conditional consequence for the extended family. It gives no speedup for our single-walker experiments, nor does it imply optimal depth for an interacting evolution.

\section{Formal statements and reproducibility}\label{app:proofs}

Each numbered result links to one Lean 4.19.0 declaration at a fixed revision of the \href{https://github.com/jonas-stein/Coined-Quantum-Walks/tree/\proofcommit}{replication repository}. The link identifies the finite statement used in the proof. We explain below which steps combine several results or require an analytic argument. Table~\ref{tab:auxiliary} lists the auxiliary lemmas separately. Some existence proofs use noncomputable choices and give no bound on classical compilation time.

\begin{table*}[tbp]
\caption{Auxiliary lemmas used in the proofs. Each name links to the stated finite result. The hypotheses and notation are those of the indicated appendix.}
\label{tab:auxiliary}
\centering\small
\renewcommand{\sourceproof}[2]{\href{https://github.com/jonas-stein/Coined-Quantum-Walks/blob/\proofcommit/#1}{\texttt{#2}}}
\begin{tabular*}{\textwidth}{@{\extracolsep{\fill}}lll@{}}
\toprule
Appendix & Lean declaration & Statement\\
\midrule
A & \cert{exact} & For $d=2^h$, $h\ge1$, the fixed-port optimum with vacuum-preserving gates is $2h-1$.\\
A & \cert{net} & The covering bound in Eq.~\eqref{eq:net} holds for one step.\\
A & \cert{netStatic} & The same estimate holds for a fixed positive time with $136$ in place of $34$.\\
A & \cert{entr} & For $S_2\le(1/\eps)^k$, the covering estimate gives $S_2\le170(k+3)WD$.\\
A & \cert{star} & On a $2^k$-leaf Grover star, $k\ge3$, $D_0(U^2,0)\le2k-1$ and $D_A(U,0)\ge k+1$.\\
A & \cert{starRev} & For reflection coins on a star, $U^{4k}=I$ for every $k\ge0$.\\
B & \cert{trade} & Universal constants exist for the local depth and workspace trade-off.\\
B & \cert{rate} & The condition $R(W)\le2s(\Delta)$ holds exactly for the budgets in Eq.~\eqref{eq:proxy}.\\
D & \cert{budget} & The two outer time regimes in Eq.~\eqref{eq:intermediate} have matching depth bounds.\\
F & \cert{singleLo} & Some capped axis forces the approximate depth bound in Eq.~\eqref{eq:lower}.\\
F & \cert{singleEx} & Exact uniform reflection on $d>2$ modes requires $D\ge\lceil\log_2(d-2)\rceil$.\\
H & \cert{cross} & The two-partition depth budget beats the tree exactly when $d>2^{4h-1+c}$.\\
H & \cert{phases} & The cyclic phases for $K=13$ have error at most $1/4$.\\
H & \cert{short} & Under the overlap and support assumptions the combined error is at most $1/4$.\\
I & \cert{prepGeneral} & The overlap $F$ obeys $\sqrt F\le\sqrt{e^{-1}+50\tau\,4^{4D}/u}+\sqrt u$ for $u>0$.\\
M & \cert{hadamard} & The selected reflection pair implements $iH$.\\
M & \cert{phasepair} & Two equatorial reflections implement $\bar a\,\mathrm{diag}(1,a^2)$ for $|a|=1$.\\
M & \cert{railcz} & A controlled phase on the two logical-one ports acts as logical CZ.\\
\bottomrule
\end{tabular*}
\end{table*}

\paragraph{One step.}
The light-cone certificate bounds the mass missed by a set that includes the output wire. Applying it to the adjoint and sorting gives Lemma~\ref{lem:row}. For Theorem~\ref{thm:step} the selected vertex has $r_v\ge3$ and $n\ge d_v+2$. Reversal takes every selected arc out of the vertex. The lower bound charges that extra wire. Theorem~\ref{thm:stepHi} implements all supported blocks and the permutation. Gate counts follow by counting the rotations and signs. Proposition~\ref{prop:exact} uses the stronger vacuum-preserving hypothesis for its midpoint argument.

\paragraph{Approximation.}
Theorem~\ref{thm:biasHi} applies to every admissible axis, and Theorem~\ref{cor:bias} supplies a hard instance. Theorem~\ref{th:main} links to the construction using the repeated filter of Appendix~\ref{sec:approx}. Table~\ref{tab:auxiliary} identifies the separate depth lower bounds. The shorter construction in Appendix~\ref{app:short} has a separate proof. Its formal checks cover the phase identities, a conditional error bound and crossover arithmetic. The existence and use of the auxiliary graph and the complete schedule there remain analytical.

\paragraph{Arbitrary workspace.}
Theorem~\ref{thm:space} chooses a hard coin family before the embedding, permutation and wire budget. The construction in Theorem~\ref{thm:spaceHi} works for every coin family under that same budget. The proof combines a finite-dimensional approximation, exact correction and parallel packing. The integer threshold is exact for $R(W)\le2s(\Delta)$. The covering arguments have separate one-step and static certificates. For Eq.~\eqref{eq:net}, choosing an integer $k\ge2/c$ gives $S_2\le n^2\le(1/\eps)^k$. The finite estimate is then $S_2\le170(k+3)WD$. The asymptotic comparisons in the text also use the independent propagation lower bound.

\paragraph{Final evolutions.}
Lemma~\ref{lem:star} links to the two-step construction for any normalized central axis. With the uniform axis, applying Theorem~\ref{thm:step} twice gives the stepwise lower bound as in Appendix~\ref{app:star}. Lemma~\ref{lem:blocks} includes physical routing to the prescribed outputs. The composition bound in Theorem~\ref{thm:timeHi} assumes the synthesis estimate \texttt{trade} used by Theorem~\ref{thm:spaceHi}. Substituting the qubit budget gives Eq.~\eqref{eq:saturation}. Theorem~\ref{thm:time} uses a static tree with weights chosen for a prescribed time. Theorem~\ref{thm:programHi} uses the sweep, and Theorem~\ref{thm:program} counts independent parameters. For Lemma~\ref{lem:powers}, the formal proof specializes the generic entries at unitary roots, an alternative to the differential argument in Appendix~\ref{app:persistent}. For Eq.~\eqref{eq:intermediate} the finite comparison multiplies depth by $W$ and uses integer logarithms. Its lower bound allows different witnesses for the two terms.

\paragraph{Scope of the encoding.}
The preparation certificate specializes a finite overlap estimate to fidelity $0.9$ with all input qubits initialized to zero. It quantifies over the environment vector. Maximizing over that vector gives the marginal fidelity by projecting a purification onto the target. Appendix~\ref{app:promise} gives the argument directly for arbitrary product inputs. The full-register certificate uses a different test for the same missed mass. For a missed unit vector $x$, locality makes the real part of $\bra x V^\dagger X_j V X_j\ket x$ independent of $x$ for the physical circuit $V$. Since $F_s$ fixes $X_j\ket x$, the test is within $2\eps$ of $1-2|\langle s|x\rangle|^2$. Comparing the two vectors in Appendix~\ref{app:promise} gives $b\le 2\eps$. For Appendix~\ref{app:interactions}, Table~\ref{tab:auxiliary} covers the logical matrix identities and the action of the controlled phase on occupied ports. The universality implication invokes Ref.~\cite{boykin}.

\paragraph{Reproduction.}
The verification script builds a fresh import graph and audits transitive theorem dependencies against \texttt{propext}, \texttt{Classical.choice} and \texttt{Quot.sound}. Separate scripts check the shorter approximation. The benchmark scripts regenerate the matrices, disjoint gate schedules and numerical tables. They use floating-point tolerances, whereas the block lemma uses exact zeros. No device data enter these tests.


\begin{thebibliography}{99}
\rightskip=0pt plus 2em\relax
\bibitem{Kempe} J. Kempe, Quantum random walks: An introductory overview, \paperdoi{10.1080/00107151031000110776}{Contemp. Phys. \textbf{44}, 307 (2003)}.
\bibitem{ChildsUniversal} A. M. Childs, Universal computation by quantum walk, \paperdoi{10.1103/PhysRevLett.102.180501}{Phys. Rev. Lett. \textbf{102}, 180501 (2009)}, \arx{0806.1972}.
\bibitem{Lovett} N. B. Lovett, S. Cooper, M. Everitt, M. Trevers, and V. Kendon, Universal quantum computation using the discrete-time quantum walk, \paperdoi{10.1103/PhysRevA.81.042330}{Phys. Rev. A \textbf{81}, 042330 (2010)}, \arx{0910.1024}.
\bibitem{lin} J.-Y. Lin, X.-Y. Li, Y.-H. Shao, W. Wang, and S. Wu, Implementing arbitrary quantum operations via quantum walks on a cycle graph, \paperdoi{10.1103/PhysRevA.107.042405}{Phys. Rev. A \textbf{107}, 042405 (2023)}, \arx{2210.14450}.
\bibitem{welded} A. M. Childs, R. Cleve, E. Deotto, E. Farhi, S. Gutmann, and D. A. Spielman, Exponential algorithmic speedup by quantum walk, Proc. STOC (2003), pp. 59--68, \arx{quant-ph/0209131}.
\bibitem{LiWelded} G. Li, L. Li, and J. Luo, Recovering the original simplicity: Succinct and exact quantum algorithm for the welded tree problem, \paperdoi{10.1007/s00453-024-01273-w}{Algorithmica \textbf{86}, 3719 (2024)}, \arx{2304.08395}.
\bibitem{MNRS} F. Magniez, A. Nayak, J. Roland, and M. Santha, Search via quantum walk, SIAM J. Comput. \textbf{40}, 142 (2011), \arx{quant-ph/0608026}.
\bibitem{apers} S. Apers and A. Sarlette, Quantum fast-forwarding: Markov chains and graph property testing, \paperdoi{10.26421/QIC19.3-4-1}{Quantum Inf. Comput. \textbf{19}, 181 (2019)}, \arx{1804.02321}.
\bibitem{Douglas} B. L. Douglas and J. B. Wang, Efficient quantum circuit implementation of quantum walks, \paperdoi{10.1103/PhysRevA.79.052335}{Phys. Rev. A \textbf{79}, 052335 (2009)}.
\bibitem{Loke} T. Loke and J. B. Wang, Efficient circuit implementation of quantum walks on non-degree-regular graphs, \paperdoi{10.1103/PhysRevA.86.042338}{Phys. Rev. A \textbf{86}, 042338 (2012)}.
\bibitem{Nzongani} U. Nzongani, J. Zylberman, C.-E. Doncecchi, A. P\'erez, F. Debbasch, and P. Arnault, Quantum circuits for discrete-time quantum walks with position-dependent coin operator, Quantum Inf. Process. \textbf{22}, 270 (2023), \arx{2211.05271}.
\bibitem{NzDepth} U. Nzongani and P. Arnault, Adjustable-depth quantum circuit for position-dependent coin operators of discrete-time quantum walks, \paperdoi{10.1007/s11128-024-04400-2}{Quantum Inf. Process. \textbf{23}, 193 (2024)}, \arx{2304.10460}.
\bibitem{SS} R. Sato and K. Saito, Circuit implementation of discrete-time quantum walks on complex networks, in \emph{2024 IEEE International Conference on Quantum Computing and Engineering (QCE)}, Vol. 2 (IEEE, 2024), pp. 376--377, \arx{2408.15653}.
\bibitem{Sato} R. Sato, Coined quantum walks on complex networks for quantum computers, \paperdoi{10.1007/s11128-026-05203-3}{Quantum Inf. Process. \textbf{25}, 179 (2026)}, \arx{2512.16400}.
\bibitem{Dub} V. Dubovitskii, F. Utro, A. Bose, L. Parida, S. Maniscalco, and S. N. Filippov, Experimental implementation of a discrete-time quantum walk on biological networks, \paperdoi{10.1038/s41534-026-01332-w}{npj Quantum Inf. \textbf{12}, 186 (2026)}, \arx{2602.24053v2}.
\bibitem{Costa} P. C. S. Costa, R. Portugal, and F. de Melo, Quantum walks via quantum cellular automata, \paperdoi{10.1007/s11128-018-1983-x}{Quantum Inf. Process. \textbf{17}, 226 (2018)}.
\bibitem{Roget} M. Roget and G. Di Molfetta, A quantum walk inspired model for distributed computing on arbitrary graphs, \paperdoi{10.1007/s11047-026-10078-5}{Nat. Comput. \textbf{25}, 24 (2026)}, \arx{2502.21232}.
\bibitem{Silva} J. D. S. Silva and A. J. da Silva, Logarithmic depth decomposition of approximate multi-controlled single-qubit gates without ancilla qubits, \arx{2507.00400} (2025).
\bibitem{Johri} S. Johri, S. Debnath, A. Mocherla, A. Singh, A. Prakash, J. Kim, and I. Kerenidis, Nearest centroid classification on a trapped ion quantum computer, \paperdoi{10.1038/s41534-021-00456-5}{npj Quantum Inf. \textbf{7}, 122 (2021)}, \arx{2012.04145}.
\bibitem{Tudor} T. Giurgica-Tiron, S. Johri, I. Kerenidis, J. Nguyen, N. Pisenti, A. Prakash, K. Sosnova, K. Wright, and W. Zeng, Low-depth amplitude estimation on a trapped-ion quantum computer, \paperdoi{10.1103/PhysRevResearch.4.033034}{Phys. Rev. Research \textbf{4}, 033034 (2022)}, \arx{2109.09685}.
\bibitem{Cruz} D. Cruz \textit{et al.}, Efficient quantum algorithms for GHZ and W states, and implementation on the IBM quantum computer, \paperdoi{10.1002/qute.201900015}{Adv. Quantum Technol. \textbf{2}, 1900015 (2019)}, \arx{1807.05572}.
\bibitem{KP} I. Kerenidis and A. Prakash, Quantum machine learning with subspace states, \arx{2202.00054} (2022).
\bibitem{Wong} T. G. Wong, Coined quantum walks on weighted graphs, \paperdoi{10.1088/1751-8121/aa8c17}{J. Phys. A: Math. Theor. \textbf{50}, 475301 (2017)}.
\bibitem{Portugal} R. Portugal and E. Segawa, Connecting coined quantum walks with Szegedy's model, \paperdoi{10.4036/iis.2017.A.15}{Interdiscip. Inf. Sci. \textbf{23}, 119 (2017)}.
\bibitem{Ortega} S. A. Ortega and M. A. Martin-Delgado, Complex-phase extensions of the Szegedy quantum walk on graphs, \paperdoi{10.1103/PhysRevA.111.032216}{Phys. Rev. A \textbf{111}, 032216 (2025)}.
\bibitem{clements} W. R. Clements, P. C. Humphreys, B. J. Metcalf, W. S. Kolthammer, and I. A. Walmsley, Optimal design for universal multiport interferometers, \paperdoi{10.1364/OPTICA.3.001460}{Optica \textbf{3}, 1460 (2016)}, \arx{1603.08788}.
\bibitem{neh} B. Nehoran, J. Slote, and H. Yuen, All unitaries have constant depth quantum circuits, \arx{2609.40351} (2026), Corollary 7.2.
\bibitem{yuan} P. Yuan, W. Zi, and S. Zhang, Exact unitary synthesis: Simultaneously optimal in size and depth-ancilla tradeoff, \arx{2610.07010} (2026).
\bibitem{sun} F. Sun, Unitary synthesis with a unary tracker, \arx{2611.34740} (2026).
\bibitem{Razzoli} L. Razzoli, G. Cenedese, M. Bondani, and G. Benenti, Efficient implementation of discrete-time quantum walks on quantum computers, \paperdoi{10.3390/e26040313}{Entropy \textbf{26}, 313 (2024)}, \arx{2402.01854}.
\bibitem{LeeStar} J. Lee, H.-W. Lee, and M. Hillery, Searches on star graphs and equivalent oracle problems, \paperdoi{10.1103/PhysRevA.83.022318}{Phys. Rev. A \textbf{83}, 022318 (2011)}, \arx{1102.5480}.
\bibitem{Yoshie} Y. Yoshie, Characterizations of graphs to induce periodic Grover walk, Yokohama Math. J. \textbf{63}, 9 (2017), \arx{1703.06286}.
\bibitem{Hines} A. P. Hines and P. C. E. Stamp, Quantum walks, quantum gates, and quantum computers, \paperdoi{10.1103/PhysRevA.75.062321}{Phys. Rev. A \textbf{75}, 062321 (2007)}, \arx{quant-ph/0701088}.
\bibitem{Geller} M. R. Geller, J. M. Martinis, A. T. Sornborger, P. C. Stancil, E. J. Pritchett, H. You, and A. Galiautdinov, Universal quantum simulation with prethreshold superconducting qubits: Single-excitation subspace method, \paperdoi{10.1103/PhysRevA.91.062309}{Phys. Rev. A \textbf{91}, 062309 (2015)}, \arx{1505.04990}.
\bibitem{ZB} B. Zindorf and S. Bose, Efficient implementation of multicontrolled quantum gates, \paperdoi{10.1103/8blx-nfcr}{Phys. Rev. Applied \textbf{24}, 044030 (2025)}, \arx{2404.02279}.
\bibitem{ClaudonMC} B. Claudon, J. Zylberman, C. Feniou, F. Debbasch, A. Peruzzo, and J.-P. Piquemal, Polylogarithmic-depth controlled-NOT gates without ancilla qubits, \paperdoi{10.1038/s41467-024-50065-x}{Nat. Commun. \textbf{15}, 5886 (2024)}, \arx{2312.13206}.
\bibitem{fang} M. Fang, S. Fenner, F. Green, S. Homer, and Y. Zhang, Quantum lower bounds for fanout, \paperdoi{10.26421/QIC6.1-3}{Quantum Inf. Comput. \textbf{6}, 46 (2006)}, \arx{quant-ph/0312208}.
\bibitem{Chowdhury} A. N. Chowdhury, Y. Suba\c{s}{\i}, and R. D. Somma, Improved implementation of reflection operators, \arx{1803.02466} (2018).
\bibitem{Claudon} B. Claudon, A simple algorithm to reflect through eigenspaces of unitaries, \arx{2412.09320} (2024).
\bibitem{HLW} S. Hoory, N. Linial, and A. Wigderson, Expander graphs and their applications, Bull. Am. Math. Soc. \textbf{43}, 439 (2006), Sec.~8.
\bibitem{Shende} V. V. Shende, I. L. Markov, and S. S. Bullock, Minimal universal two-qubit controlled-NOT-based circuits, \paperdoi{10.1103/PhysRevA.69.062321}{Phys. Rev. A \textbf{69}, 062321 (2004)}, \arx{quant-ph/0308033}.
\bibitem{JiaWolf} Y. Jia and M. M. Wolf, Hay from the haystack: Explicit examples of exponential quantum circuit complexity, \paperdoi{10.1007/s00220-023-04720-x}{Commun. Math. Phys. \textbf{402}, 141 (2023)}, \arx{2205.06977}.
\bibitem{knill} E. Knill, Approximation by quantum circuits, \arx{quant-ph/9508006} (1995).
\bibitem{vinet} L. Vinet and A. Zhedanov, How to construct spin chains with perfect state transfer, \paperdoi{10.1103/PhysRevA.85.012323}{Phys. Rev. A \textbf{85}, 012323 (2012)}.
\bibitem{guo} K. Guo and V. Schmeits, State transfer in discrete-time quantum walks via projected transition matrices, \paperdoi{10.37236/13764}{Electron. J. Combin. \textbf{33}, P4.4 (2026)}, \arx{2411.05560}.
\bibitem{Reck} M. Reck, A. Zeilinger, H. J. Bernstein, and P. Bertani, Experimental realization of any discrete unitary operator, \paperdoi{10.1103/PhysRevLett.73.58}{Phys. Rev. Lett. \textbf{73}, 58 (1994)}.
\bibitem{Sameh} A. H. Sameh and D. J. Kuck, On stable parallel linear system solvers, \paperdoi{10.1145/322047.322054}{J. ACM \textbf{25}, 81 (1978)}.
\bibitem{rohde} P. P. Rohde, A. Schreiber, M. \v{S}tefa\v{n}\'ak, I. Jex, A. Gilchrist, and C. Silberhorn, Increasing the dimensionality of quantum walks using multiple walkers, \paperdoi{10.1166/jctn.2013.3104}{J. Comput. Theor. Nanosci. \textbf{10}, 1644 (2013)}, \arx{1205.1850}.
\bibitem{childsMulti} A. M. Childs, D. Gosset, and Z. Webb, Universal computation by multiparticle quantum walk, \paperdoi{10.1126/science.1229957}{Science \textbf{339}, 791 (2013)}, \arx{1205.3782}.
\bibitem{Tabia} G. N. M. Tabia, Recursive multiport schemes for implementing quantum algorithms with photonic integrated circuits, \paperdoi{10.1103/PhysRevA.93.012323}{Phys. Rev. A \textbf{93}, 012323 (2016)}.
\bibitem{BerrySparse} D. W. Berry, A. M. Childs, R. Cleve, R. Kothari, and R. D. Somma, Exponential improvement in precision for simulating sparse Hamiltonians, \paperdoi{10.1145/2591796.2591854}{Proc. STOC (2014), pp. 283--292}, \arx{1312.1414}.
\bibitem{BerryTaylor} D. W. Berry, A. M. Childs, R. Cleve, R. Kothari, and R. D. Somma, Simulating Hamiltonian dynamics with a truncated Taylor series, \paperdoi{10.1103/PhysRevLett.114.090502}{Phys. Rev. Lett. \textbf{114}, 090502 (2015)}, \arx{1412.4687}.
\bibitem{gaussian} C. Weedbrook, S. Pirandola, R. Garc\'ia-Patr\'on, N. J. Cerf, T. C. Ralph, J. H. Shapiro, and S. Lloyd, Gaussian quantum information, \paperdoi{10.1103/RevModPhys.84.621}{Rev. Mod. Phys. \textbf{84}, 621 (2012)}.
\bibitem{MSS} A. W. Marcus, D. A. Spielman, and N. Srivastava, Interlacing families IV: Bipartite Ramanujan graphs of all sizes, \paperdoi{10.1137/16M106176X}{SIAM J. Comput. \textbf{47}, 2488 (2018)}, \arx{1505.08010}.
\bibitem{Cohen} M. B. Cohen, Ramanujan graphs in polynomial time, \paperdoi{10.1109/FOCS.2016.37}{Proc. 57th IEEE Symp. Foundations of Computer Science (FOCS), 276--281 (2016)}, \arx{1604.03544}.
\bibitem{Joshi} M. R. Joshi and F. Vasconcelos, Constant-depth unitary preparation of Dicke states, \arx{2601.10693} (2026).
\bibitem{Barenco} A. Barenco, C. H. Bennett, R. Cleve, D. P. DiVincenzo, N. Margolus, P. Shor, T. Sleator, J. A. Smolin, and H. Weinfurter, Elementary gates for quantum computation, \paperdoi{10.1103/PhysRevA.52.3457}{Phys. Rev. A \textbf{52}, 3457 (1995)}.
\bibitem{boykin} P. O. Boykin, T. Mor, M. Pulver, V. Roychowdhury, and F. Vatan, On universal and fault-tolerant quantum computing, \arx{quant-ph/9906054} (1999).
\end{thebibliography}
\end{document}